\documentclass[twocolumn,trackchanges]{aastex701}
\usepackage{amsmath}
\usepackage{booktabs}
\usepackage{enumitem}

\newcommand{\mjup}{\mbox{$M_{\rm{Jup}}$}}
\newcommand{\teff}{\mbox{$T_{\mathrm{eff}}$}}

\newcommand{\lbol}{$L_\mathrm{bol}$}

\newcommand{\mic}{\mbox{$\mu$m}}

\newcommand{\Mbol}{\mbox{$M_{\rm{bol}}$}}

\graphicspath{{./figures}{/}}

\begin{document}

\title{Using New Accurate JWST Luminosities to Improve Constraints on the Local Substellar Mass and Age Functions and Update Evolutionary Models}

\author[0000-0002-6721-1844]{Samuel A. Beiler}
\affiliation{School of Physics, Trinity College Dublin, University of Dublin, College Green, Dublin 2, Ireland}
\affiliation{Ritter Astrophysical Research Center, Department of Physics \& Astronomy,
University of Toledo, 2801 W. Bancroft St.,
Toledo, OH 43606, USA}
\email{beilers@tcd.ie}

\author[0000-0001-7780-3352]{Michael C. Cushing}
\affiliation{Ritter Astrophysical Research Center, Department of Physics \& Astronomy,
University of Toledo, 2801 W. Bancroft St.,
Toledo, OH 43606, USA}
\email{}

\author[0009-0005-3386-6091]{C. Evan Davis}
\affiliation{Department of Astronomy and Astrophysics, University of California Santa Cruz, 1156 High Street, Santa Cruz, California 95064, USA}
\email{c.evan.davis@ucsc.edu}

\author[0000-0003-4269-260X]{J. Davy Kirkpatrick}
\affiliation{IPAC, Mail Code 100-22, Caltech, 1200 E. California Boulevard, Pasadena, CA 91125, USA}
\email{}

\author[0000-0002-6294-5937]{Adam C. Schneider}
\affiliation{United States Naval Observatory, Flagstaff Station, 10391 West Naval Observatory Road, Flagstaff, AZ 86005, USA}
\email{}

\author[0000-0003-0489-1528]{Johanna M. Vos}
\affiliation{School of Physics, Trinity College Dublin, University of Dublin, College Green, Dublin 2, Ireland}
\email{}

\author[0000-0001-5864-9599]{James Mang}
\altaffiliation{NSF Graduate Research Fellow.}
\affiliation{Department of Astronomy, University of Texas at Austin, Austin, TX 78712, USA}
\email{j\_mang@utexas.edu}

\author[0000-0002-4404-0456]{Caroline V. Morley}
\affiliation{Department of Astronomy, University of Texas at Austin, Austin, TX 78712, USA}
\email{}

\author[0000-0003-1622-1302]{Sagnick Mukherjee}
\affiliation{School of Earth and Space Exploration, Arizona State University, Tempe, AZ, USA}
\email{smukhe50@asu.edu}

\begin{abstract}
We present the most precise luminosity function of the local substellar neighborhood, with 593 objects composing our 20 pc volume-limited sample. We place novel constraints on the local mass and age functions by performing MCMC fits on this luminosity function, assuming a power-law mass distribution ($dN/dM\propto M^{-\alpha}$). We find a uniform age distribution results in $\alpha=0.50^{+0.17}_{-0.15}$, while a free exponential age distribution ($dN/dt\propto e^{-\beta t}$) results in a slightly young distribution ($\beta=0.09^{+0.16}_{-0.11}$) and $\alpha=0.67^{+0.32}_{-0.26}$. The fits do not give strong statistical evidence to distinguish between these models. A more detailed and thorough accounting of the faintest, coldest, lowest-mass members of the 20 pc sample is needed to place stronger constraints on these models, which will likely be enabled by future surveys. Our fits are able to empirically constrain the effective temperature where the cloudy-to-clear transition occurs in evolutionary models, finding a temperature hotter than assumed by the most recent hybrid evolutionary models (1350 K versus 1300 K). We update these models with this hotter transition, as the change is required to fit the L/T transition peak location in the luminosity distribution. Our exponential age distribution fit is discrepant with the $\beta$=0.44 reported by \citet{best_volume-limited_2024} and our analysis refutes the extremely young age distribution they present. For the first time we test for the bias caused how the luminosity function is binned, finding fitting different bin sizes can significantly alter fit parameters. We account for this bias by fitting multiple binnings and combining their posteriors.
\end{abstract}

\keywords{\uat{Brown dwarfs}{185}, \uat{Initial mass function}{796}, \uat{Luminosity function}{942}, \uat{Stellar luminosities}{1609}, \uat{Stellar evolutionary models}{2046}}

\section{Introduction}
There are significant gaps in our understanding of the formation of free-floating planetary mass objects and the coldest brown dwarfs. While observations of stellar clusters and young star forming regions have shown higher mass brown dwarfs form via the same mechanisms as stars, the minimum mass limit of stellar formation is unknown \citep{phan-bao_first_2008,gennaro_hst_2020,luhman_initial_2025}. This means that while a portion of low-mass brown dwarfs form by direct collapse of molecular clouds \citep{luhman_formation_2012}, some may instead be ejected planets formed via direct collapse of the protoplanetary disks \citep{boss_giant_1997} or young embryos ejected from multiple systems before they completed their mass accretion \citep{reipurth_formation_2001}. Currently we have no way of discerning the formation mechanism for individual solivagant objects, but there have been several attempts to probe formation mechanisms by placing constraints on the substellar mass function.

Studies of the substellar mass function via volume-limited samples of the solar neighborhood must be done indirectly, as brown dwarfs do not obey a simple mass-luminosity relationship like stars \citep[e.g.][]{miller_initial_1979}, but instead follow a mass-luminosity-age relationship \citep{burrows_near-infrared_2000}. To infer the mass function, effective temperature and luminosity functions are built and compared against synthetic brown dwarf populations made with evolutionary models assuming different input mass and age functions to identify the best fitting inputs. \citep[e.g.][]{burgasser_t_2004,allen_cradle_2005}. The two most recent works on the local solar neighborhood have shown a preference for a power-law mass function ($dN/dM\propto M^{-\alpha}$, where $M$ is mass) with $\alpha\sim0.6$ \citep{kirkpatrick_initial_2024,best_volume-limited_2024}. However, these studies find radically discrepant age functions, with \citet{kirkpatrick_initial_2024} preferring a constant age distribution and \citet{best_volume-limited_2024} preferring a predominantly young population. Since age and mass functions are strongly correlated the results are irreconcilable. In either case, these works were unable to determine the minimum mass of the star formation process. One of the main reasons for this is the large uncertainties on the space density of the coldest and faintest objects, as these densities are most sensitive to changes in the initial mass function and mass cutoff.

Lowering the space-density uncertainties for the faintest objects of the solar neighborhood requires solving three major problems: 1) imprecise distances make it difficult to determine if objects should be included in a volume-limited sample, 2) objects are most likely missing from the sample due to insufficient sensitivity of broad sky surveys (such as SDSS, 2MASS, PS1, and WISE), and 3) there are large uncertainties on many of the individual temperatures/luminosities. Extensive effort and telescope time has been devoted to solving the first two problems. We now have precise parallaxes for the majority of known cold objects within 20 pc \citep[e.g.][]{dupuy_distances_2013,martin_y_2018,kirkpatrick_field_2021,fontanive_y_2025}, and citizen scientists of Backyard Worlds: Planet 9 are pushing the WISE surveys to their limits to find missing nearby objects \citep[e.g.][]{kota_discovery_2022,humphreys_spectroscopic_2023,robbins_cwise_2023,brooks_discovery_2024,schneider_three_2026}. \footnote{There is still work to be done in these areas, as the decommissioning \textit{Spitzer} has made astrometric follow-up of the faintest objects (as well as newly discovered cold objects) difficult, and we are reaching the limits of the WISE survey. }

The last problem, the large individual luminosity and temperature uncertainties for the faintest objects, was not solvable until the launch of JWST. With observations making use of JWST's combination of mid-infrared sensitivity and spectral coverage, we finally have precise and accurate luminosities for a large sample of objects with effective temperatures below 1000 K \citep[e.g.][]{beiler_precise_2024,rowland_protosolar_2024}, improving the temperature precision by a factor of 5 in some cases. In this paper, we use these new measurements to create luminosity relations for the faintest objects, and leverage that into a more accurate local luminosity function. By fitting a synthetic population to this observed function, we are also able to place novel constraints on the underlying mass and age function, and benchmark how we model evolution across the L/T transition. 

In $\S$\ref{sec:LumoSample} we detail how we built our volume-limited sample, including new luminosity relations. We discuss in $\S$\ref{sec:LumoVmax} the completeness of our sample and the methods required to generate the luminosity function, using one magnitude wide bins as an example, before noting how binning impacts the function in $\S$\ref{sec:binnings}. In $\S$\ref{sec:LbolSim} we lay out the input parameters and method for simulating the local luminosity function, and the process by which we fit our observed function. The results from these fits are presented in $\S$\ref{sec:MassFunc}, and we demonstrate the necessity of generating new evolutionary models for this work. Finally, we discuss the new constraints that these fits provide, interesting features within the luminosity function, and how they compare to previous works in $\S$\ref{sec:Discussion}.

\section{Defining the Volume-Limited Sample}\label{sec:LumoSample}
For this work, we present a volume-limited sample of known L, T, and Y dwarfs. We rely heavily on the work of \citet{kirkpatrick_initial_2024} which built a volume limited sample of all stars and brown dwarfs within 20 parsecs. We adopt their limit of 20 pc since it has been shown that for spectral types later than T8 we are already incomplete within 20 pc due to the lack of all-sky survey sensitivity \citep{kirkpatrick_field_2021,best_volume-limited_2024}, so extending past 20 pc will not improve our spatial density uncertainties for the coldest population of objects. We start with the sample from \citet{kirkpatrick_initial_2024}, and isolate only the L, T, and Y dwarfs by removing all objects with red optical or near-infrared spectral types earlier than L0 and masses above 0.08 $M_\odot$ \citep[using the adopted masses from][]{kirkpatrick_initial_2024}. 

To update this sample, we searched the literature for new parallaxes, spectral follow-up, and discoveries. Five objects which previously only had photometric differences now have published spectral types, allowing us to determine more precise spectroscopic distances. To do this, we first convert $m_\mathrm{W2}$ to $m_{[4.5]}$ using the relation from \citet{kirkpatrick_field_2021}, with uncertainties propagated by adding the photometric uncertainty and rms of the relation in quadrature. This allows us to estimate the distance using the spectral type versus $M_{[4.5]}$ relation, with uncertainties determined using Monte Carlo draws. These new estimates, along with the newly collated literature values can be found in Table \ref{tbl:AddSubSamp} or \ref{tbl:TotalSamp}.

Due to the previous thorough efforts of astronomers and citizen scientists, there are only a handful of objects within 20 pc discovered since \citet{kirkpatrick_initial_2024}. Additionally, due to the difficulty of ground-based follow-up and parallax monitoring for these cold objects, the decommissioning of \textit{Spitzer}, and a lack of attention in the first cycles of JWST, there are few objects whose updated parallaxes shift them in or out of our volume-limited sample. Our search resulted in the addition of 21 objects to the sample, which we list in Table \ref{tbl:AddSubSamp}. Of these new additions, 8 ``new" objects originate from the decomposition of 4 brown dwarf binaries into their individual components. This includes what we list as WISEPA J182831.08+265037.8 AB and WISE J053516.80-750024.9 AB, which have not been confirmed as binaries, but new JWST data have given further evidence that these are likely binary systems \citep{barrado_15nh3_2023,bardalez_gagliuffi_diversity_2025,kothari_comprehensive_2026}. Of the remaining 13 added objects, 5 are new discoveries, 6 are now considered within the 20 pc sample from new distance measures or estimates, and 1 is a single object that was newly identified as a wide companion. This leaves G 200-58 B, which was in the original sample as a stellar companion but \citet{uyama_direct_2025} shows it is definitively a brown dwarf.

\begin{deluxetable*}{llr}
\tabletypesize{\small}
\caption{Additions and Subtractions to the 20 pc Sample\label{tbl:AddSubSamp}}
\tablehead{
\colhead{Object Name}&
\colhead{Reason for Change}&
\colhead{Reference}
}
\startdata
\multicolumn{3}{c}{\textit{Additions (Single)}} \\
\hline
CWISE J024049.29+300057.2                  & New Discovery            & \citet{brooks_discovery_2024}       \\
CWISE J072720.65-763349.9                  & Updated Distance         & This Work        \\
CWISE J072832.39+795015.9                  & Updated Distance         & This Work        \\
CWISE J075648.34-600130.9                  & Updated Distance         & This Work        \\
CWISE J080008.17+161026.2                  & New Discovery            & \citet{brooks_discovery_2024}       \\
SDSS J115553.86+055957.5                   & Updated Distance         & \citet{vrba_parallaxes_2026}       \\
CWISE J145100.98+562513.7                  & New Discovery            & \citet{brooks_discovery_2024}        \\
CWISE J162535.19+830635.6                  & New Discovery            & \citet{brooks_discovery_2024}        \\
CWISE J185316.77-540658.0                  & Updated Distance         & This Work        \\
SMDET-1                                    & New Discovery            & \citet{meisner_smdet-1_2026}        \\
CWISEP J235547.99+380438.9                 & Updated Distance         & \citet{marocco_spitzer_2026}       \\
\hline
\multicolumn{3}{c}{\textit{Additions (Multiples)}} \\
\hline
WISE J053516.80-750024.9 AB                 & Assumed Binary          & \citet{bardalez_gagliuffi_diversity_2025}     \\
Gl 229 Bab                                  & Resolved Components     & \citet{xuan_cool_2024}        \\
CWISE J085938.91+534908.4                   & Identified as Co-Moving & \citet{rothermich_89_2024} \\
G 200-58 B                                  & New Mass (Substellar)   & \citet{uyama_direct_2025}        \\
WISEPA J182831.08+265037.8 AB               & Assumed Binary          & \citet{barrado_15nh3_2023}     \\
CWISEP J193518.59-154620.3 AB               & Resolved Components     & \citet{furio_discovery_2025}        \\
\hline
\multicolumn{3}{c}{\textit{Subtractions}} \\
\hline
LP 349-25 B                                & M Dwarf SpT              & \citet{dupuy_individual_2017}                \\
CWISE J015349.89+613746.3                  & Updated Distance         & This Work (27.5$\pm$4.2 pc)   \\
CWISE J041102.41+471422.6                  & Updated Distance         & \citet{burgasser_new_2025} \\
AB Dor Ca                                  & M Dwarf SpT              & \citet{climent_evidence_2019}                \\
DENIS J063001.4-184014 A                   & M Dwarf SpT              & \citet{sahlmann_individual_2021}                   \\
CWISE J101014.45-040650.0                  & Updated Distance         & \citet{vrba_parallaxes_2026}                    \\
2MASS J10430758+2225236                    & Updated Distance         & \citet{vrba_parallaxes_2026}                   \\
BD+16 2708 Bab                             & New Masses               & \citet{gonzalez-payo_characterisation_2026}          \\
2MASS J15461461+4932114                    & Updated Distance         & \citet{vrba_parallaxes_2026}                    \\
SCR J1546-5534 AB                          & M Dwarf SpT              & \citet{gonzalez-payo_characterisation_2026}        \\
DENIS-P J170548.38-051645.7 AB             & Reclassified as Single   & \citet{liu_hawaii_2016}                  \\
Gaia EDR3 4206320171755704320              & M Dwarf SpT              & \citet{ravinet_near-infrared_2024}\tablenotemark{a}\\
G 208-44 Ab                                & M Dwarf SpT              & \citet{gonzalez-payo_characterisation_2026}        \\
\enddata
\tablenotetext{a}{Weak evidence of a T dwarf companion, but we do not find it strong enough to include this object.}

\end{deluxetable*}

Similarly, there are handful of objects that have new parallax measurements or distance estimates that place them outside the 20 pc volume, or new spectral types that place them above our spectral type cutoff. These are also listed in Table \ref{tbl:AddSubSamp}. With these additions and subtractions, we arrive at the volume-limited sample listed in Table \ref{tbl:TotalSamp}, totaling 593 objects with 461 single objects and 132 multiple or companion objects. 


\subsection{Collating and Calculating Luminosities}
While \citet{kirkpatrick_initial_2024} fit the observed effective temperature function to determine the mass function of the 20 pc brown dwarf sample, we instead choose to work in luminosity space. Both effective temperature and luminosity are fundamental properties that are easier to measure than mass, making them excellent intermediaries for probing the mass function. The primary complication that arises when using temperature is that the majority of empirically measured effective temperatures are reliant on radii estimated from an evolutionary model and assumed age. The individual temperatures measured this way are the backbone of effective temperature relations used to determine the temperatures of large samples, and therefore the age assumptions are baked into these temperature estimates. By using luminosities instead of temperatures, we are able to eliminate these age assumptions and keep them from biasing our determination of the underlying mass function and age distribution.

To determine the luminosities for the objects in our sample, we start by collating those with empirical measurements. At this point, a significant fraction of local brown dwarfs have both sufficient spectral coverage and precise parallaxes to allow for proper luminosity measurements. This has been done for a large fraction of our L and T dwarfs down to $\sim$T6 by \citet{filippazzo_fundamental_2015} and \citet{sanghi_hawaii_2023}. \citet{sanghi_hawaii_2023} demonstrated the veracity of these two samples, showing they are broadly in agreement where they overlap despite their different methodologies. Our sample has 13 of 48 overlapping objects that are not within 2$\sigma$ of agreement, but the disagreements are largely either due to the improved parallaxes used by \citet{sanghi_hawaii_2023} (10 objects) or the broader spectral coverage used by \citet{filippazzo_fundamental_2015} (2 objects with Spitzer IRS data). As such, when there is overlap between the two samples we select the measurement with the lowest uncertainty. 

While these studies are effective for objects earlier than T6, they lack the mid-infrared spectral coverage required for accurate measurements for later types that emit much of their flux past 3 \mic{}. As such, we do not include luminosities reported by \citet{filippazzo_fundamental_2015} and \citet{sanghi_hawaii_2023} where log$(L_\mathrm{bol}/L_\odot)<-6$ to limit the introduction of potential systematics for the fainter objects. Luckily, in the last couple of years JWST has allowed for the measurement of accurate luminosities for a sample of these late type objects. This includes the survey of \citet{beiler_precise_2024}, which measured 23 precise luminosities of late-T and Y dwarfs, as well as several smaller studies \citep[e.g.][]{hood_high-precision_2024,vasist_panchromatic_2025}. This large sample of precise luminosity measurements constrains the faint end of the luminosity function in a way that was previously impossible. 

In total, we adopted directly measured luminosities for 220 of our 593 objects. The rest of our sample either does not have significant enough spectral coverage or good enough astrometry to directly measure their luminosities to the required precision. As such, we use various luminosity relations that are built off the sample of empirical luminosities. We rely on four luminosity relations: $M_\mathrm{W2}$, $M_\mathrm{H}$, spectral type, and $M_{[4.5]}$ vs. [3.6]$-$[4.5] color. The $M_{[4.5]}$ vs. [3.6]$-$[4.5], $M_\mathrm{H}$, and spectral type relations are polynomial fits, with the $M_{[4.5]}$ vs. [3.6]$-$[4.5] fitting in 3D parameter space. We will discuss the $M_\mathrm{W2}$ relation later in this section, as special attention was required due to difficulties with the fit. In all cases, we calculate our fits using \texttt{scipy curve\_fit}, with the luminosity uncertainties included as part of the fitting process.

The sample that we fit to generate the $M_\mathrm{H}$ and spectral type relations include the directly measured objects from Table \ref{tbl:TotalSamp} as well as objects beyond 20 pc from \citet{sanghi_hawaii_2023} that they did not flag for low reliability, have $\sigma_{\mathrm{log}(L_\mathrm{bol}/L_\odot)}<0.3$, and are later than M8. For the $M_\mathrm{H}$ fit we also exclude objects with $M_\mathrm{H}>19.5$ mag, as the collapse of the Wien tail renders $M_\mathrm{H}$ a poor approximation for luminosity at these magnitudes. As such, we only consider adopting luminosities based on the $M_\mathrm{H}$ relation for objects with $M_\mathrm{H}<19.5$ mag. The order of the polynomial fit selected for each relation was the first order for which the residuals appear random by eye. We feel confident in our order selection, as the orders are similar to those found in \citet{sanghi_hawaii_2023} and \citet{kirkpatrick_field_2021}. The exception is the $M_\mathrm{H}$ relation, where \citet{sanghi_hawaii_2023} uses a 1st order polynomial compared to our 4th order, as we now have more precise data points in the fainter regime and attempt to reduce the residuals for $M_\mathrm{H}>16$. The coefficients for these polynomial fits can be found in Table \ref{tbl:lumotrends}.

Since the $M_\mathrm{H}$ relation is not predictive for the coldest objects and the spectral type relation results in significant uncertainties, we fit for the \textit{Spitzer} color-magnitude relations to estimate the luminosities of the fainter sources. Given the importance of these faint objects to the determination of the luminosity and mass function, we want to limit the potential for systematic errors and therefore exclude luminosities from \citet{filippazzo_fundamental_2015} and \citet{sanghi_hawaii_2023}, which lack spectral coverage for these coldest objects. We also require $\sigma_{M_{[4.5]}}<$ 0.2 mag, as this requires objects to have both precise photometry and parallaxes. We exclude The Accident \citep{kirkpatrick_enigmatic_2021,faherty_silicate_2025}, Wolf 1130 C \citep{mace_study_2013,burgasser_t_2004}, and WISEA J181006.18$-$101000.5 \citep{schneider_wisea_2020} from the fits, as their low metallicities result in markedly different \textit{Spitzer} photometry than solar metallicity brown dwarfs of similar luminosities. All of these requirements limit the number of brighter objects in this sample, so we only fit and apply the fit to objects with $M_{[4.5]}>=12.5$ mag.

\subsubsection{Difficulties with the W2 relation}\label{subsec:W2}
\begin{figure*}
\includegraphics[width=\textwidth]{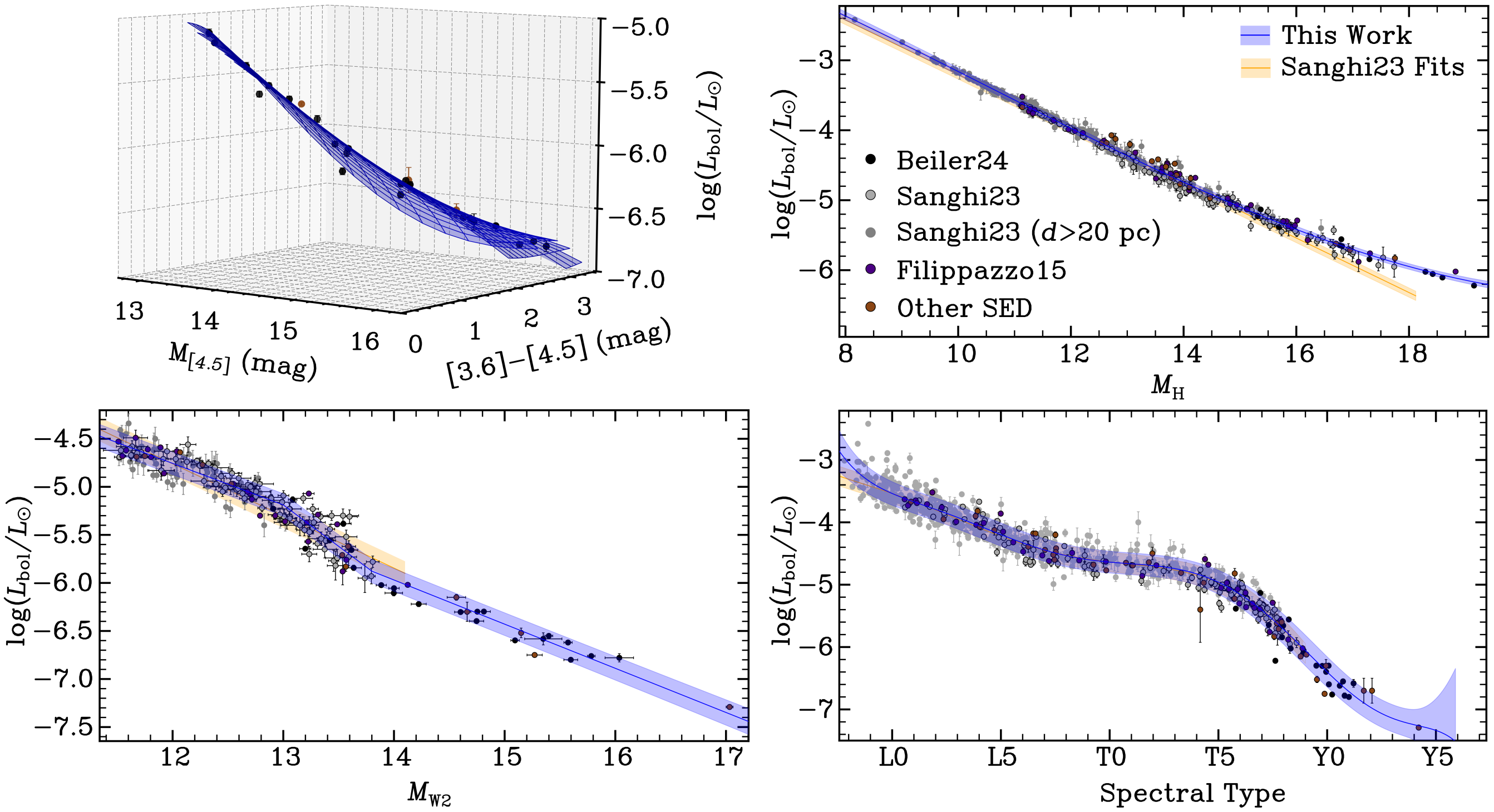}
\centering
\caption{Luminosity relations we fit to estimate luminosities where there are not precise estimates. Blue lines and planes show the fits, with the blue shaded areas showing the uncertainty of the relation using the average independent variable uncertainty. Fits have various bounds and sample selections noted in the text. The fitted sample is color coded by the source of the luminosity: \citet{beiler_precise_2024} (Black), \citet{filippazzo_fundamental_2015} (Purple), \citet{sanghi_hawaii_2023} within 20pc (Grey, black outline), \citet{sanghi_hawaii_2023} outside 20 pc (Grey, no outline). Where applicable we also plot the relations put forth in \citet{sanghi_hawaii_2023} (yellow) with the shaded area showing their reported rms value. \textbf{Top Left:} the 3D 2nd order fit to luminosities as a function of [4.5] absolute magnitude and [3.6]$-$[4.5] color. Due to the difficulties of plotting a 3D fit, we do not plot the average fit uncertainties, though they capture the majority of the data points. There is no fit from \citet{sanghi_hawaii_2023} to compare with. \textbf{Top Right:} The 4th order fit as a function of $M_\mathrm{H}$, with the uncertainty assuming $\sigma_{M_\mathrm{H}}$=0.1 mag. The \citet{sanghi_hawaii_2023} relation is reported as reliable down to $M_\mathrm{H}$=18.1 mag. \textbf{Bottom Left:} a two part 1st order fit to the luminosities as a function of W2 absolute magnitude, with a linear interpolation between the upper and lower fits at 13 and 13.8 mag. The fit uncertainties assume $\sigma_{M_\mathrm{W2}}$=0.17 mag. The \citet{sanghi_hawaii_2023} relation is reported as reliable down to $M_\mathrm{W2}$=14.1. \textbf{Bottom Right:} the 8th order fit to the luminosities as a function of spectral type, with the fit uncertainties assuming a 0.5 spectral type uncertainty. The \citet{sanghi_hawaii_2023} relation is reported as reliable down to T9.} \label{fig:allFits}
\end{figure*}

A polynomial fit was attempted for the $M_\mathrm{W2}$ relation, but these fits either were unable to accurately capture the structure of the data or overfit the data and gave erroneous results in undersampled regions. The main culprit was a previously unnoted feature in this parameter space: a small kink in the relation from 13$-$13.6 mag that is accompanied by an increase in over-luminous objects at $M_\mathrm{W2}$$>$$12.9$ mag that abruptly stops at $M_\mathrm{W2}$$\sim$13.6 mag (see the bottom left panel in Figure \ref{fig:allFits}). This feature was not noted in \citet{filippazzo_fundamental_2015} or \citet{sanghi_hawaii_2023} as the kink occurs at the faintest edge of their samples where their measurement accuracy is expected to drop and they only have a handful of targets past the abrupt end of this feature. Similarly, this was not noted in \citet{beiler_precise_2024} as it is near the bright edge of that sample and not obvious in the smaller sample. It is only by combining these data sets that the kink becomes clear. The overluminous region is primarily dominated by luminosities from \citet{sanghi_hawaii_2023}, but it is populated by all three main data sets. This same feature is also seen in the $M_{[4.5]}$ data, though the overluminous region is less populated as some of the objects that are outliers in W2 space are more in line with the broader population in $M_{[4.5]}$ space. While enough objects have been observed to show that the discontinuity appears to be robust, we are less confident in the robustness of the over-luminous population, given that we are near the edge of the \citet{filippazzo_fundamental_2015} and \citet{sanghi_hawaii_2023} samples. Future works is needed to assess the validity of this population.

The underlying cause of this discontinuity is unclear. These [4.5] and W2 magnitudes correspond to temperatures of $\sim$1000$-$600 K \citep{beiler_precise_2024}, which roughly corresponds with the peak of the blackbody entering the [4.5] and W2 wavelength coverage. Given this, it is somewhat surprising that we are seeing some of the greatest scatter in the luminosity relations at these magnitudes. In this regime, the W2 and [4.5] filters ($\lambda_\mathrm{pivot}=4.60, 4.48~\mu \mathrm{m}$ and $\mathrm{FWHM}=1.11, 1.01~\mu \mathrm{m}$, respectively) cover the entire CO$_2$ (4.1$-$4.4 \mic) and CO (4.4$-$4.9 \mic) features, and the edges of strong H$_2$O and CH$_4$ features. The CO$_2$ and CO abundances do not track monotonically with luminosity for late-T and Y dwarfs, as they have a strong dependence on composition and disequilibrium chemistry \citep{kothari_comprehensive_2026,tu_spherex_2026}. That means enhanced CO and CO$_2$ could result in fainter [4.5] and W2 magnitudes at a constant luminosity, driving the overluminous scatter we see. However this would not explain why it would abruptly stop at $M_\mathrm{W2}\sim13.6$, as the variation in strength of the CO and CO$_2$ features continues past this point. 

While the cause of this feature is unclear, we do not need to understand the feature to fit a function to it. We use the same sample as the spectral type and $M_\mathrm{H}$ relations, but we add an additional cut to remove objects above $M_\mathrm{W2}=11.5$ mag as this improves the fits over the problematic magnitude range and at the brighter W2 magnitudes the $M_\mathrm{H}$ and spectral type relation are better estimators of the luminosity. After testing several functions, the best we found was a pair of first order polynomials, one for $M_\mathrm{W2}>13.8$ mag and another for $M_\mathrm{W2}<13.0$ mag, with a linear interpolation in between, for a total of 4 parameters. 

\begin{deluxetable*}{c|c|ccccccccc|c}
\tabletypesize{\scriptsize}
\caption{Polynomial Luminosity Fit Coefficients for Various Variables\label{tbl:lumotrends}}
\tablehead{
\colhead{$x,y$}&
\colhead{Ranges    }&
\colhead{$c_{0,0}$ }&
\colhead{$c_{0,1}$ }&
\colhead{$c_{1,0}$ }&
\colhead{$c_{1,1}$ }&
\colhead{$c_{0,2}$ }&
\colhead{$c_{2,0}$ }&
\colhead{$c_{1,2}$ }&
\colhead{$c_{2,1}$ }&
\colhead{$c_{2,2}$ }&
\colhead{$\sigma_\mathrm{int}$}
}
\startdata
$M_\mathrm{[4.5]}$, &$M_\mathrm{[4.5]}>12.5$ &-9.852e1&6.992e1&1.467e1&-1.076e1&1.703e0&4.109e-1&-1.103e1&-5.727e-1&-6.555e-2&6.55e-2\\
$\mathrm{[3.6]}$-[4.5] &&&&&&&&&&\\
\hline
\hline
$x$&
Ranges&
$c_0$&
$c_1$&
$c_2$&
$c_3$&
$c_4$&
$c_5$&
$c_6$&
$c_7$&
$c_8$&
$\sigma_\mathrm{int}$\\
\hline
$M_\mathrm{H}$&19.5$>M_\mathrm{H}$& -5.913e-1&2.590e-2&-4.235e-2&1.472e-3&-6.531e-6&$\cdots$&$\cdots$&$\cdots$&$\cdots$&3.20e-2\\
SpT\tablenotemark{a}&&2.494e+1&-9.821e+0&1.298e+0&-7.187e-2&3.918e-5&1.897-4&-9.247e-6&1.848e-7&-1.382e-9&1.72e-1\\
\hline
\hline
$x$&
Ranges&
$c_{0,Bright}$&
$c_{1,Bright}$&
$c_{0,Faint}$&
$c_{1,Faint}$&
&
&
&
&
&
$\sigma_\mathrm{int}$\\
\hline
$M_\mathrm{W2}$&$M_\mathrm{W2}>11.5$ &4.648e-1&-4.596e-1&4.327e-1&-4.324e-1&&&&&&1.13e-1\\
\enddata
\tablenotetext{a}{Spectral type are converted to numerical values such that L0=10 and Y2=32.}
\end{deluxetable*}

\subsubsection{Accurate Uncertainties for Relations}
We determine our own fits rather than using ones from the literature for two reasons: the new luminosity data from JWST and a desire to more accurately handle uncertainties on these relations. Typically, the reported uncertainty for fits has been the rudimentary rms values, but rms values do not account for the covariances and the broad spread in uncertainties for the independent variables. This latter aspect is especially important as the photometric inputs uncertainties vary significantly across the sample of objects. 

Instead, the uncertainties we report for individual luminosities calculated from these fits include three components that are added in quadrature: the independent variable uncertainty, the covariance based uncertainty, and what we call the intrinsic population uncertainty. The independent variable uncertainty is assumed to be independent of the covariance based uncertainties, and is calculated by 
\begin{equation}
    \sigma_\mathrm{ind}^2=\left(\sum_{i=0}^{n}ic_i\sigma_xx^{i-1}\right)^2,
\end{equation}
where $n$ is the order of the polynomial, $x$ is the independent variable, and $\sigma_x$ is the uncertainty on that variable. For the W2 relation with its pair of polynomial fits, both regions are treated independently, with the interior region assuming the higher of the two independent variable uncertainties (this is also true to for the covariance based uncertainties).

The covariance based uncertainty is the uncertainty within the fit parameters themselves, including the correlated uncertainties, and is simply
\begin{equation}
    \sigma_\mathrm{cov}^2=\sum_{i=0}^{n}\sum_{j=0}^n\sigma_{i,j}x^{i}x^j,
\end{equation}
where $\sigma_{i,j}$ is an element of the covariance matrix from the fit. In Appendix \ref{app:Covar} we report the covariance matrices for each relation, which are outputs from \texttt{scipy curve\_fit}.  

The purpose of what we are calling the intrinsic population uncertainty is to account for the fact that the population is not truly represented by a narrow polynomial fit, but instead has some intrinsic scatter due to other variables such as age, composition, and mass. Without this term, the formal uncertainties would be smaller than most of the measured \lbol{} uncertainties. To find this scatter, we assume that our fit is good such that the reduced $\chi^2$ should be 1. Since $\chi^2$ does not equal one, we add the intrinsic error term ($\sigma_\mathrm{int}$) in quadrature with the other uncertainties and solve the equation for $\sigma_\mathrm{int}$ such that 
\begin{equation}
     \chi_\mathrm{red}^2=1=\frac{1}{m-n-1}\sum_{k=1}^m \frac{{(\mathcal{F}_k-f_k})^2}{\sigma_\mathrm{cov}^2+\sigma_\mathrm{ind}^2+\sigma_\mathrm{int}^2}
\end{equation}
is true, where m is the total number of objects being fit, n is the order of the fit, and $\mathcal{F}_k$ and $f_k$ are the best-fit function luminosity and measured luminosity, respectively. We report $\sigma_\mathrm{int}$ for each relation in Table \ref{tbl:lumotrends}. All fits, along with the 1$\sigma$ bounds (assuming median uncertainties in the independent variable), are shown in Figure \ref{fig:allFits}.

\begin{figure*}
\includegraphics[width=\textwidth]{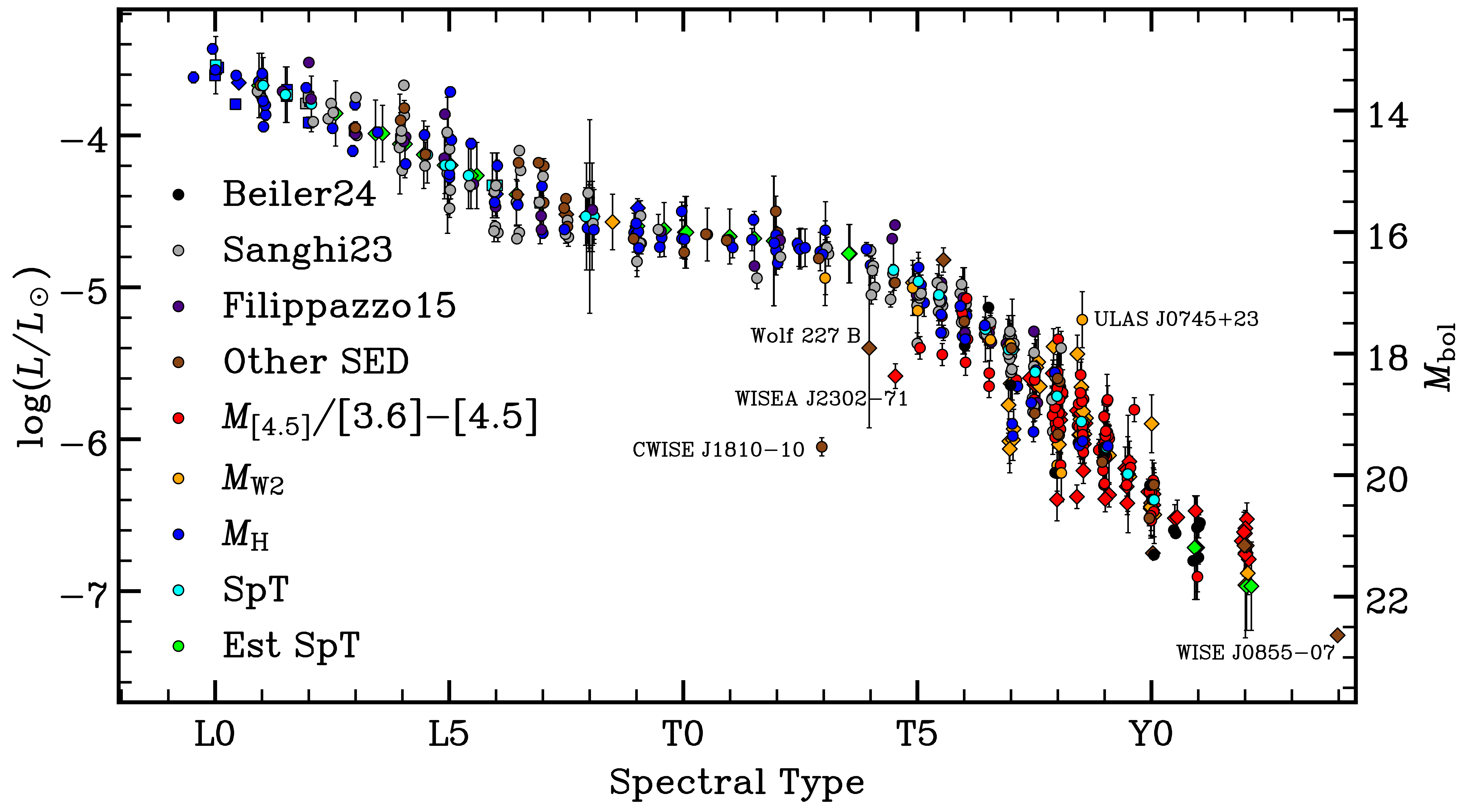}
\centering
\caption{The luminosities of our full 20 pc sample as a function of spectral type, colored by the method used to determine the luminosity. The first four dark colors are the empirically measured luminosities, from \citet{beiler_precise_2024} (black), \citet{sanghi_hawaii_2023} (grey), \citet{filippazzo_fundamental_2015} (purple), and various smaller studies (brown). The brighter colors are all estimated from relations in this paper, including $M_{[4.5]}$ vs [3.6]$-$[4.5] (red), $M_\mathrm{W2}$ (orange), $M_\mathrm{H}$ (blue), and spectral type (teal and green). Objects marked in green are luminosities derived from estimated spectral types. The shape of each data point denotes where the spectral types comes from: squares are optical, circles are near-infrared, and diamonds are estimated. Random scatter (normal distribution: $\mu$=0, $\sigma=0.05$) is added to each spectral type to limit the stacking of data points). The large uncertainty at L8 is Wolf 230 C, due to a large estimated spectral type uncertainty.} \label{fig:LumoSpt}
\end{figure*}

Using these fits, we calculate for each of the remaining 373 objects the luminosities and luminosity errors from each relation. When there are multiple estimates for a single object, we adopt the estimate with the lowest uncertainty. The \textit{Spitzer} color-magnitude and $H$-band relations typically result in the lowest uncertainties for the fainter and brighter objects, respectively. On the other hand, the spectral type relation is consistently used as a last resort, as its coarse sampling results in the largest uncertainties of all the relations. We plot all of the luminosities as a function of spectral type in Figure \ref{fig:LumoSpt}. 

\subsection{Comparison to Best et al. (2024) Luminosities} \label{sec:CompBestLbol}
With this sample of luminosities now calculated, it is worthwhile to compare our results to those from the previous work of \citet{best_volume-limited_2024}, which is the most recent attempt to determine the solar neighborhood substellar luminosity function. While we use empirical luminosities where possible, \citet{best_volume-limited_2024} relies entirely on various relations to determine \lbol. All but 26 of their 504 objects had luminosities determined from either a $M_{K_\mathrm{MKO}}$ relation for the brighter objects or their ``super-magnitude'' method for the fainter objects, with transition happening at $M_{K_\mathrm{MKO}}$=17.8 mag. The super-magnitude method uses Sonora Bobcat atmospheric models \citep{marley_sonora_2021} to determine a relation between luminosity and the summed flux from various combinations of photometric bands, which is an observable quantity. The remaining 26 objects have luminosities determined with a $K_\mathrm{MKO}$ or $J_\mathrm{MKO}$ bolometric correction.

\begin{figure*}
\includegraphics[width=\textwidth]{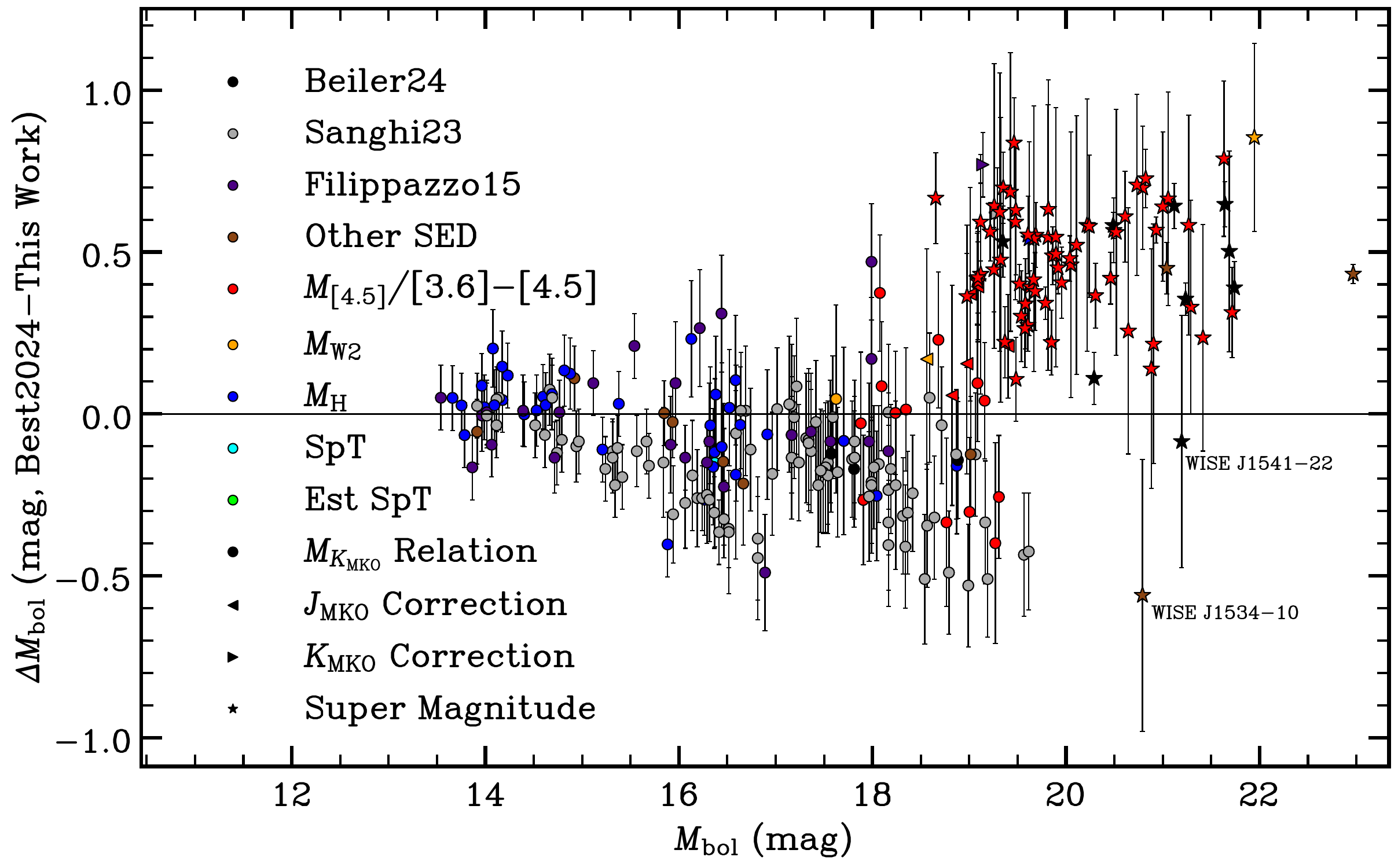}
\centering
\caption{The difference in $M_\mathrm{bol}$ values from this work and \citet{best_volume-limited_2024}, plotted as a function of our measured $M_\mathrm{bol}$ with error bars showing the uncertainties from \citet{best_volume-limited_2024}. Points are colored to show the method of determination (same as Figure \ref{fig:LumoSpt}), and shaped to denote what method was used in \citet{best_volume-limited_2024}.  There are two significant discrepancies between our values: a $\sim$0.5 mag offset for object dimmer than 19th magnitude due to systematic errors in the super-magnitude method, and a increasing offset from 17.5 to 19.5 magnitude that is due to either the  $M_{K_\mathrm{MKO}}$ relation or \citet{sanghi_hawaii_2023} luminosities starting to fail as objects get colder.} \label{fig:BestComp}
\end{figure*}

Figure \ref{fig:BestComp} shows the difference between our and \citet{best_volume-limited_2024}'s \Mbol{} measurements (assuming $M_{\mathrm{bol},\odot}$=4.74) for the objects we have in common. The largest deviation occurs for objects with $M_\mathrm{bol}$$>$19 mag ($<\sim$800 K), where their super-magnitude method estimates are systematically $\sim$0.5 magnitudes dimmer than ours. This is true for both luminosities we directly measured and those derived from relations. There are only 2 super-magnitude objects which we report fainter luminosities: one is due to a new parallax measurement and one is The Accident (WISEA J153429.75-104303.3), a notably metal-poor Y dwarf with a unique spectrum and \textit{Spitzer} photometry \citep{kirkpatrick_enigmatic_2021, faherty_silicate_2025}. In this case, the exceptions prove the rule of this systematic offset.

Given the accuracy of the luminosity measurements from JWST spectral energy distributions and well-constrained parallaxes, the systematic error most likely is due to the super-magnitude estimation, though the precise cause is unclear. It could be an inaccuracy in the chemical equilibrium atmospheric models that the super-magnitude method is based on, as it has been shown that the models have weaker CO and CO$_2$ features than those seen in disequilibrium chemistry models and observations \citep{marley_sonora_2021,wogan_sonora_2025,beiler_precise_2024}. Another possibility is that near-infrared photometry can no longer be used as as a reliable estimator for \Mbol{} at these luminosities. It could even be caused the systematic offset of observed [3.6] photometry versus synthetic photometry \citep{beiler_precise_2024}. Most likely, it is the combination of these three issues or some other unknown systematics.

Regardless of where the systematic error comes from, their reported estimates from the super-magnitude method are off by a median of $\sim$3$\sigma$ (based on \citet{best_volume-limited_2024}'s uncertainties). This means that for these faint objects, the super-magnitude method not only gives inaccurate luminosity values, but as importantly does so with over-estimated precision. Our relation-derived luminosity uncertainties in this regime are on average twice those from \citet{best_volume-limited_2024}. The larger uncertainties are due primarily to us accounting for population-level scatter using our intrinsic error ($\sigma_\mathrm{int}$) term.

On the brighter end, there also appears to be a slight offset between our luminosities and the $M_{K_\mathrm{MKO}}$ derived luminosities, with our luminosity values on average falling approximately 0.1 magnitudes fainter ($\sim$1$\overline{\sigma}$). This divergence is exacerbated in the range of 17.5$<$\Mbol (mag)$<$19.5 ($\sim$T5-T8), where the difference increases with bolometric magnitude. Both features are most clearly seen in the larger sample of \citet{sanghi_hawaii_2023} luminosities, which as noted before are broadly consistent with the luminosities from \citet{filippazzo_fundamental_2015}. The stronger divergence at 17.5$<$\Mbol (mag)$<$19.5 occurs where the fraction of the flux emitted in the near-infrared quickly diminishes, and so it is not surprising that either/both the $M_{K_\mathrm{MKO}}$ relation or \citet{sanghi_hawaii_2023} luminosities begin to deviate here. The general offset is harder to explain, but given that the empirically measured luminosities all show this offset it seems most likely the root cause is in the $M_{K_\mathrm{MKO}}$ relation. 

\section{Generating the Luminosity Function}\label{sec:LumoVmax}
With a full sample of objects selected and assigned luminosities, we can now convert them into spatial densities as a function of luminosity. This will be the observable we compare synthetic populations to when attempting to constrain the underlying mass function. Ideally, this luminosity function would take the form of an empirical cumulative distribution function to remove the potential impacts from the choice of bin location and width. However, while we aim to include all objects out to 20 pc, we are incomplete for the dimmest objects at larger distances due to lack of depth in all-sky surveys, and spatially incomplete in a way that is also variable with luminosity \citep{kirkpatrick_initial_2024,best_volume-limited_2024}. There are methods for treating empirical cumulative distribution functions based on censored data with survival analysis, but we are more easily able to implement corrections to our known biases when we use traditional binning. We will address how we handle the uncertainty that comes from the choice of binning in Section \ref{sec:binnings}, but for this section we will construct the luminosity function with eight one magnitude bins ranging from 14 to 22 mag, with an extra bin below 14 mag. This choice of bounds is somewhat arbitrary, but are not without reason. The 14 mag upper bound was selected to ensure the edge of our luminosity function was not beyond the spectral type and mass cutoffs chosen for this sample, as informed by our calculated relations and evolutionary models \citep{saumon_evolution_2008, davis_sonora_2025}. For the faint end, after testing, 22 mag proved to be a good boundary for ensuring adequate completion in the dimmest bin.

\subsection{Testing and Correcting for the Completeness of the Sample}
To assess and quantify the completeness within a luminosity bin, we use the $V/V_\mathrm{max}$ test devised by \citet{schmidt_space_1968}. For a sample of objects uniformly scattered throughout a sphere, the distribution of the volumes enclosed by the distance to each object should be uniformly distributed between 0 and the maximum volume of the sample $V_\mathrm{max}$. The average of this distribution would be $V_\mathrm{max}/2$, making this a succinct metric of the uniformity of a sample. For ease of notation, the volumes are often all divided by $V_\mathrm{max}$ to result in a distribution of $V/V_\mathrm{max}$ from 0 to 1, with $<V/V_\mathrm{max}>$ of 0.5. If the $<V/V_\mathrm{max}>$ for a sample deviates significantly from 0.5, then the sample is likely not uniformly distributed across the volume.

While $<V/V_\mathrm{max}>$ will approach 0.5 given a large enough sample of uniformly distributed objects, we are generally working with smaller samples that by virtue of random fluctuations could deviate from 0.5. As such we need to determine the uncertainty on $<V/V_\mathrm{max}>$ given a number of objects $n$ to assess when we are close enough to 0.5 to be considered complete. To do so, we follow a similar technique to \citet{kirkpatrick_preliminary_2019} using a binomial-based estimation. Let us assume for simplicity that for a volume containing $n$ objects, objects are evenly mixed such that each object is equally likely to be in either the inner half or the outer half of a volume. The probability of one half of the sky ending up with $a$ of $n$ objects is simply the binomial distribution \begin{equation}
    P(a,n)=\frac{n!}{(n-a)!a!}0.5^a(1-0.5)^{(n-a)}.
\end{equation}
On average, $n/2$ objects would be in each half, and the variance of the number of objects in one half of the sky would be $n(1-0.5)0.5$, giving us a standard deviation of $\sqrt{\frac{n}{4}}$. By dividing by $n$ we can normalize the distribution to find that the 1$\sigma$ fractional deviation from $n/2$ is $\sqrt{\frac{1}{4n}}$. This is analogous to our $<V/V_\mathrm{max}>$ and so for our 1$\sigma$ uncertainty we adopt 
\begin{equation}
    \sigma_{<V/V_\mathrm{max}>}=\sqrt{\frac{1}{4n}}.
\end{equation}
This has the downside of ignoring the quantized nature of objects, as both $n$ and $\sigma_{<V/V_\mathrm{max}>}$ can be non-integer values, but we feel this is a worthwhile compromise as it eliminates an issue where the uncertainty does not monotonically decrease with $n$ when calculating $\sigma_\mathrm{<V/V_\mathrm{max}>}$ as a quantized integration. Our choice differs from the functional form adopted by \citet{best_volume-limited_2020} ($\sigma_{<V/V_\mathrm{max}>}=\sqrt{\frac{<V/V_\mathrm{max}>(1-<V/V_\mathrm{max}>)}{n}}$), but is identical when  $<V/V_\mathrm{max}>$=0.5 and only differs at the percent level within the normal range of $<V/V_\mathrm{max}>$ ($\sim$0.4-0.6).


We calculate $<V/V_\mathrm{max}>$ and $\sigma_\mathrm{<V/V_\mathrm{max}>}$ for each luminosity bin at 0.5 pc distance increments using the number of objects ($n_\mathrm{base}$) enclosed within each distance. The last distance where $<V/V_\mathrm{max}>$ sits above 0.5$-\sigma_\mathrm{<V/V_\mathrm{max}>}$ we consider the distance to which we are complete ($d_\mathrm{base}$). We chose the last distance above the threshold rather than the first distance below because statistical fluctuations in small samples can result in $<V/V_\mathrm{max}>$ values below (or above) 1$\sigma$. 

\begin{figure*}
\includegraphics[width=\textwidth]{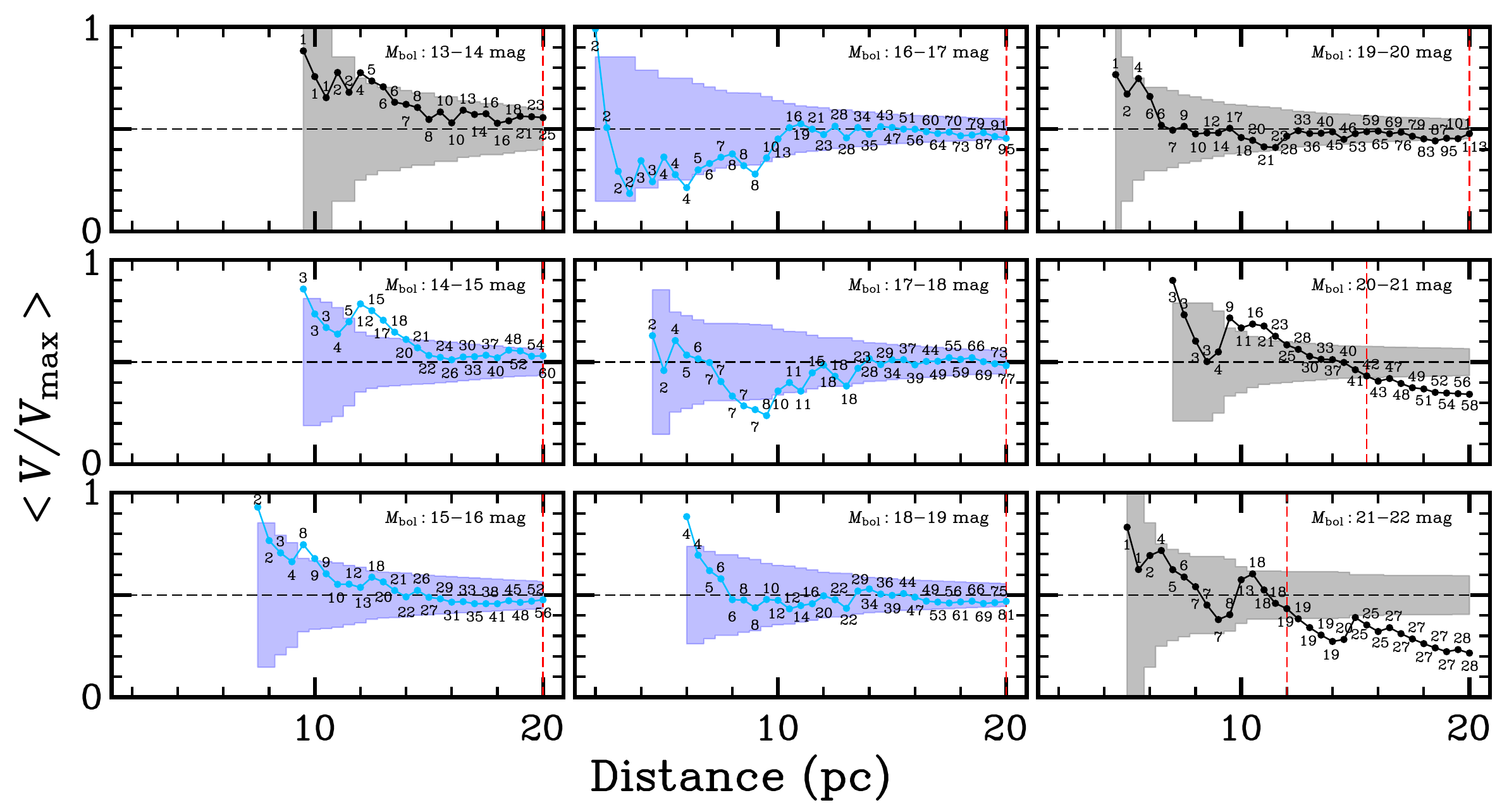}
\centering
\caption{$<V/V_\mathrm{max}>$ (black and light blue) for luminosity bins over our 20 pc sample at 0.5 pc intervals. The number of objects, $n_\mathrm{comp}$ shortward of each distance interval is noted in red above each point. Uncertainties for $<V/V_\mathrm{max}>$ (grey and dark blue area), which are a function of $n$, are plotted centered on 0.5 showing the range that is consistent with a uniform radial distribution of the sample. The vertical red dashed line marks the distance to which each bin is considered complete.} \label{fig:Complete}
\end{figure*}

This choice for $n$ may seem obvious, but one potential issue is that $n_\mathrm{base}$ assumes luminosity measurements have infinite precision. Objects with large luminosity uncertainties could actually belong to a different luminosity bin than the one they initially fall in. To account for this, we run a Monte Carlo simulation where we randomly draw 10,000 luminosities for each object assuming a normal distribution with a mean and standard deviation given by the luminosity and its uncertainty. We then perform these calculations again, using the average number of objects enclosed in each bin per draw ($n_\mathrm{rand}$) as $n$ to determine the completion distance ($d_\mathrm{rand}$). The one downside to this method is that complete bins whose neighbors are incomplete will have fewer objects randomly switch into their boundaries than they ought, causing a systematic depression in the bin's average population. As such, we only adopt $d_\mathrm{rand}$ and $n_\mathrm{rand}$ as the completion distance and count ($d_\mathrm{comp}$ and $n_\mathrm{comp}$) for bins where its neighbors are complete to 19 pc and it is not the first or last bin. Otherwise we adopt $n_\mathrm{base}$ and $d_\mathrm{base}$. We report all of these values in Table \ref{tbl:Density}, and we plot the adopted $<V/V_\mathrm{max}>$ for each bin as a function of distance in Figure \ref{fig:Complete}, with $n_\mathrm{comp}$ (rounded down to the nearest integer for readability) noted in black above each point and $d_\mathrm{rand}$ demarcated as a vertical red dashed line.  

The seven brightest bins all satisfy the $<V/V_\mathrm{max}>$ test at 20 pc, while the two dimmest bins fall below the 1$\sigma$ cutoff at 15.5 and 12 pc. This does not mean that the bins are fully complete to these distances, simply that they are uniformly distributed. For example, we know that the first bin (which is not used for fits) is incomplete, as the M to L dwarf transition occurs in this bin and we are excluding M dwarfs. However, since the M dwarf subsample is itself uniformly distributed, removing them should not impact the $<V/V_\mathrm{max}>$ test. Even when there is no cutoff boundary to account for, the $<V/V_\mathrm{max}>$ test still does not prove completeness, as new objects are often discovered at distances and luminosities this test considered complete in previous surveys \citep{kirkpatrick_field_2021,kirkpatrick_initial_2024,best_volume-limited_2024}. However, for simplicity we will continue to refer to this distance as the completeness distance, and bins that pass the $<V/V_\mathrm{max}>$ test as complete.

The completeness distances determined in this way are biased towards farther distances. As an extreme proof, consider a sample that is perfectly uniform and complete up to some distance ($<V/V_\mathrm{max}>$=0.5), that after which there are no more objects. After this distance, the $<V/V_\mathrm{max}>$ would steadily decline, but crucially does not instantaneously drop below the 1$\sigma$ cutoff, resulting in a ``completion'' distance that is larger than the distance at which there are no more objects. While obviously our sample does not include such drastic cases, the choice to use this cutoff means our $d_\mathrm{comp}$ are systematically too large, and therefore our spatial densities will be systematically small. To counteract this, $<V/V_\mathrm{max}>$ can act as its own correction term, as 2$\times<V/V_\mathrm{max}>$ is an estimate of the fractional completeness. This gives us a correction term of $C_\mathrm{VV}=\frac{1}{2<V/V_\mathrm{max}>}$ that we can apply to $n_\mathrm{comp}$ when we calculate our spatial density.

While the $<V/V_\mathrm{max}>$ test accounts for volumetric uniformity, it does not account for potential lack of uniformity across the celestial sphere, or anisotropy. \citet{kirkpatrick_initial_2024} showed that there indeed was an inhomogeneity in the spatial distribution of the brown dwarf 20 pc population, with a sparseness of objects near the galactic plane due to the difficulties associated with conducting proper motion or photometric surveys among this crowded background of field stars. This inhomogeneity is more pronounced in the later types, requiring the following correction factors: 1.15 for Y dwarfs, 1.05 for T dwarfs, and 1 for L dwarfs. For each bin, we determine the correction factor $C_\mathrm{Aniso}$ by taking the average of these factors weighted by the fraction of each spectral type within the completion distance. With this final correction term, we calculate our spatial density for each bin as 
\begin{equation}
    \rho=\frac{C_\mathrm{VV}C_\mathrm{Aniso}n_\mathrm{comp}}{\frac{4}{3}\pi d_\mathrm{comp}^3},
\end{equation}
where $C_\mathrm{VV}$ is the $<V/V_\mathrm{max}>$ correction term, $C_\mathrm{Aniso}$ is the spectral type inhomogeneity correction term.

\begin{figure}
\includegraphics[width=.45\textwidth]{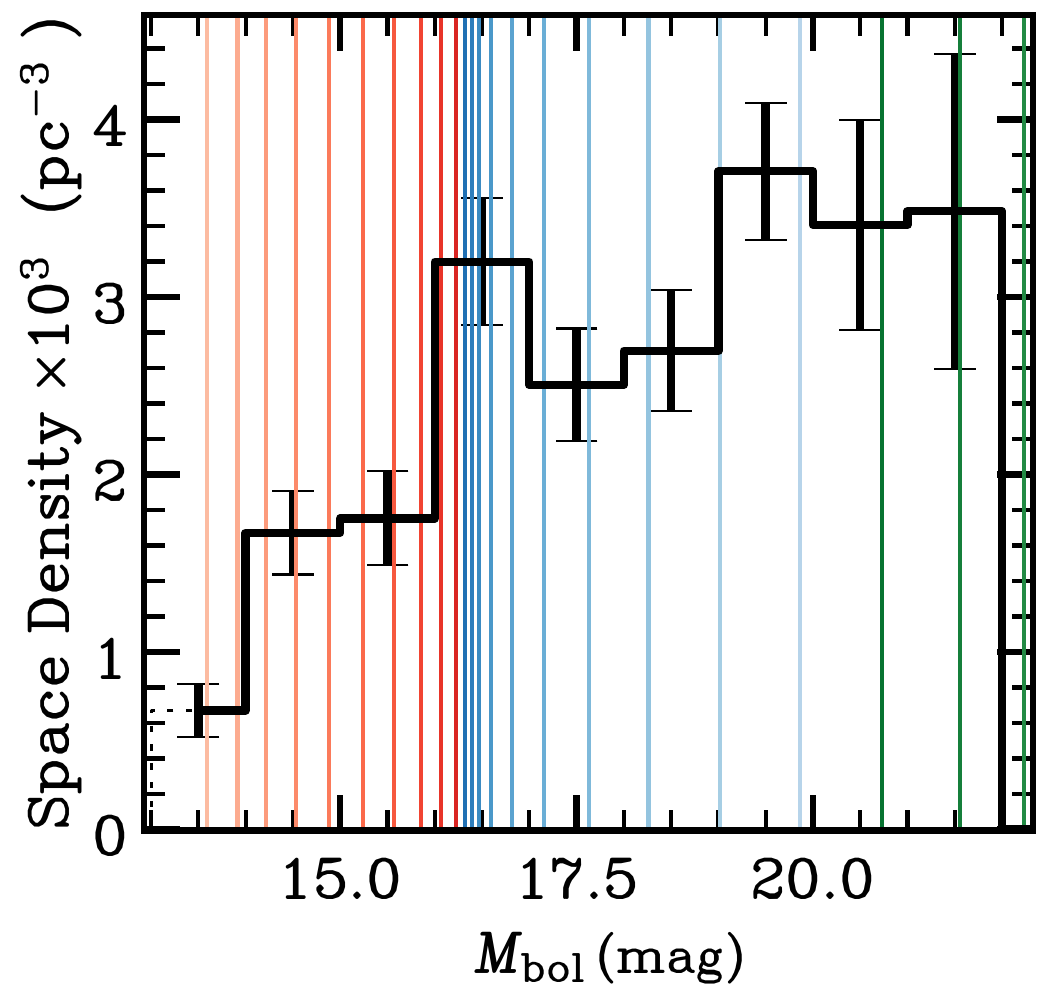}
\centering
\caption{The luminosity function for our volume-limited sample (black). The colored vertical lines mark the spectral types based off our spectral type luminosity fit, with the L, T, and Y dwarfs being orange, blue, and green, respectively. Note that the spectral types pile up at $\sim$16 mag, and we see a higher density at this point as well. The brightest bin is incomplete due to our cutoff at the M/L transition, demarcated as such by the dashed line.} \label{fig:Lfunc}
\end{figure}

To estimate the spatial density uncertainties, we use a Monte Carlo simulation to determine the uncertainty of $n_\mathrm{comp}$. We randomly generate 10,000 samples where each object has a random luminosity drawn from normal distributions described by the mean and 1$\sigma$ measurements. We re-bin each of these samples and find the standard deviation of objects per bin within distance $d_\mathrm{comp}$, which we report as the uncertainties on $n_\mathrm{comp}$ which can be found in Table \ref{tbl:Density}. We add this uncertainty in quadrature with the Poisson uncertainty of $n_\mathrm{comp}$,  $\sqrt{n_\mathrm{comp}}$, arriving at a spatial density uncertainty of
\begin{equation}
\sigma_\rho=\frac{C_\mathrm{VV}C_\mathrm{Aniso}\sqrt{n_\mathrm{comp}+\sigma_{n_\mathrm{comp}}^2}}{\frac{4}{3}\pi d_\mathrm{comp}^3}.
\end{equation}
We report the spatial densities and their uncertainties in Table \ref{tbl:Density}, and plot this luminosity function in Figure \ref{fig:Lfunc}.  

\begin{deluxetable*}{lccccccc}
\tablecaption{Luminosity Function Count and Spatial Density\label{tbl:Density}}
\tablehead{
\colhead{$M_\mathrm{bol}$ Bin}& 
\colhead{Complete}& 
\colhead{Completion}&
\colhead{$\#$ of Objects}&
\colhead{Monte Carlo}& 
\colhead{Anisotropic}& 
\colhead{$<V/V_\mathrm{max}>$}& 
\colhead{Adopted} \\[-0.2cm]
\colhead{}& 
\colhead{Neighbor}& 
\colhead{Distance}&
\colhead{within $d_\mathrm{comp}$}&
\colhead{Avg. $\#$}& 
\colhead{Correction}& 
\colhead{Correction}& 
\colhead{Space Density} \\[-0.2cm]
\colhead{}& 
\colhead{Flag}& 
\colhead{($d_\mathrm{comp}$, pc)}&
\colhead{($n_\mathrm{base}$)}&
\colhead{($n_\mathrm{mc}$) }& 
\colhead{($C_\mathrm{Aniso}$) }& 
\colhead{($C_\mathrm{VV}$) }& 
\colhead{($\rho$ $\times 10^3$, pc$^{-3}$)}
}
\startdata
\hline
\multicolumn{8}{c}{Full Sample}\\
\hline
13$-$14&   & 20.0 &  25&  25.5$\pm$2.2 & 1.00& 0.90 & 0.67$\pm$0.15  \\
14$-$15& X & 20.0 &  57&  59.5$\pm$3.2 & 1.00& 0.94 & 1.67$\pm$0.23  \\
15$-$16& X & 20.0 &  57&  55.8$\pm$4.0 & 1.00& 1.05 & 1.75$\pm$0.27  \\
16$-$17& X & 20.0 &  95&  90.6$\pm$4.1 & 1.03& 1.10 & 3.20$\pm$0.36  \\
17$-$18& X & 20.0 &  73&  77.1$\pm$4.3 & 1.05& 1.04 & 2.50$\pm$0.32  \\
18$-$19& X & 20.0 &  77&  80.8$\pm$4.8 & 1.05& 1.07 & 2.70$\pm$0.34  \\
19$-$20&   & 20.0 & 113& 101.9$\pm$5.0 & 1.05& 1.05 & 3.71$\pm$0.39 \\
20$-$21&   & 15.5 &  42&  42.5$\pm$3.4 & 1.09& 1.16 & 3.41$\pm$0.59  \\
21$-$22&   & 12.0 &  19&  19.0$\pm$2.1 & 1.15& 1.15 & 3.48$\pm$0.89  \\
\hline
\multicolumn{8}{c}{Single Objects Only}\\
\hline
13$-$14&   & 20.0 &  21 & 20.8$\pm$1.7 & 1.00 & 0.80 & 0.50$\pm$0.12 \\
14$-$15& X & 20.0 &  45 & 44.3$\pm$1.9 & 1.00 & 0.91 & 1.21$\pm$0.19 \\
15$-$16& X & 20.0 &  32 & 31.4$\pm$2.2 & 1.00 & 1.09 & 1.02$\pm$0.20 \\
16$-$17& X & 20.0 &  68 & 68.8$\pm$2.9 & 1.03 & 1.09 & 2.29$\pm$0.29 \\
17$-$18& X & 20.0 &  60 & 61.2$\pm$3.4 & 1.05 & 1.04 & 1.99$\pm$0.28 \\
18$-$19& X & 20.0 &  63 & 65.7$\pm$4.3 & 1.05 & 1.03 & 2.11$\pm$0.29 \\
19$-$20&   & 20.0 &  97 & 88.5$\pm$4.7 & 1.05 & 1.02 & 3.12$\pm$0.35 \\
20$-$21&   & 16.5 &  44 & 43.7$\pm$3.3 & 1.10 & 1.15 & 2.95$\pm$0.50 \\
21$-$22&   & 12.0 &  15 & 16.3$\pm$1.8 & 1.15 & 1.27 & 3.02$\pm$0.86 \\
\enddata
\end{deluxetable*}

\subsection{Stability of Space Density To Choice of Distance}
\begin{figure*}
\includegraphics[width=\textwidth]{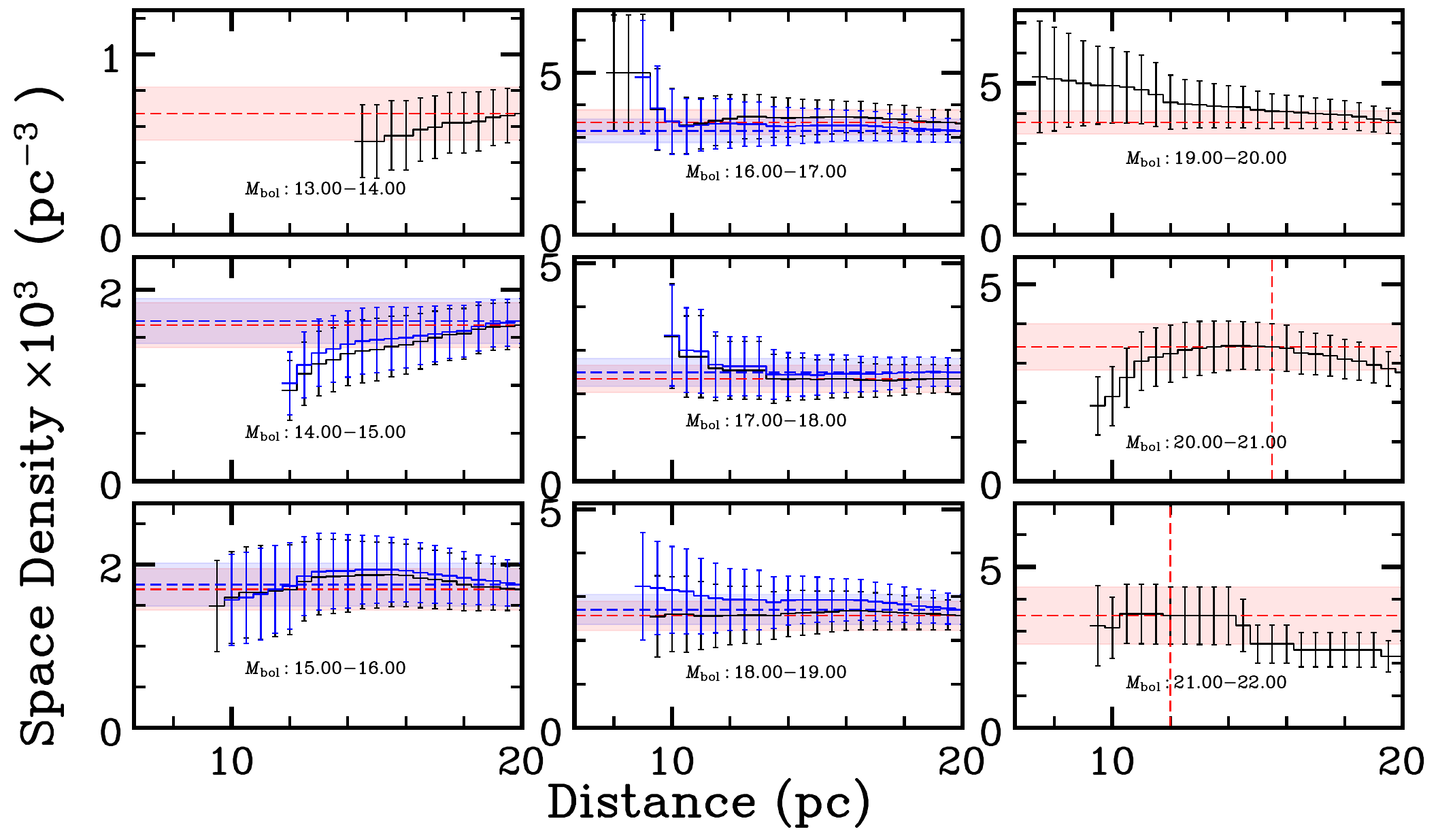}
\centering
\caption{The space density for each bin as a function of selected completion distance ($d_\mathrm{comp}$), plotted for both $n_\mathrm{rand}$ (blue) and $n_\mathrm{base}$ (black) once $n>7$. The space densities are largely consistent within 1$\sigma$ of the adopted value shortward of the completion distance. For bins with incomplete neighboring bins, only the $n_\mathrm{base}$ densities are plotted. Note the first bin, which will not be used in fits, is incomplete due to our choice to cutoff at the M/L transition.} \label{fig:DvD}
\end{figure*}

To test whether the choice of $d_\mathrm{comp}$ and $n_\mathrm{comp}$ impacts the space density, we repeated this process of calculating the space density at each 0.5 pc step for both $n_\mathrm{rand}$ and $n_\mathrm{base}$, including calculating and applying both correction factors. The results can be seen plotted in Figure \ref{fig:DvD}, starting where $n>7$. There is still some scatter in the shorter distances, as a sample of 8 objects is still subject to small number effects, but this was chosen because we wanted a uniform choice of boundary while still seeing a reasonable portion of the last bin's curve below the completion distance. Overall, we find the space density values are stable as a function of distance and choice of selection for $n_\mathrm{comp}$, generally staying within 1$\sigma$ of the adopted space density shortward of $d_\mathrm{comp}$ (marked by the vertical red line). This gives us confidence as we move forward to comparing our luminosity function to previous results and to models.

\subsection{Multiplicity Percentage and Luminosity Source Fraction Within Bins}
\begin{figure*}
\includegraphics[width=.7\textwidth]{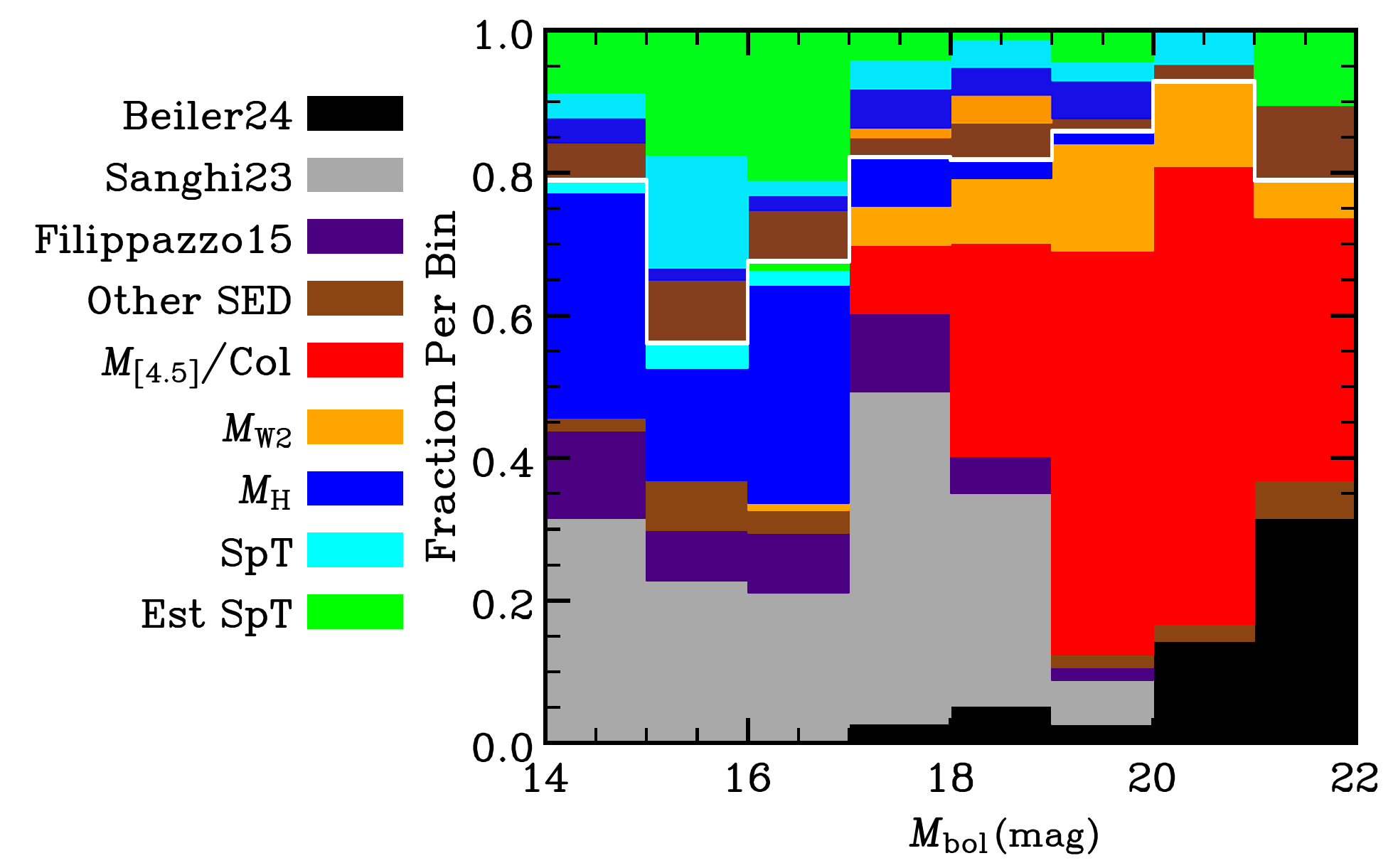}
\centering
\caption{The objects in each bin (within the completion distance) separated by selected method for determining their luminosity, plotted as a fraction of $n_\mathrm{comp}$. A further distinction is made between objects in single and multiple systems, marked by the white dividing line at $\sim$0.7. } \label{fig:LSource}
\end{figure*}

Figure \ref{fig:LSource} shows the objects within each bin (out to the completion distance) separated across two axes: the method by which the luminosity was determined and whether an object is a member of a multiple system. The colors differentiate between the luminosity types, while the solid white line separates the single and multiple system objects. Note that this line is \textbf{not the multiplicity fraction} for each bin, as each brown dwarf member of a multiple system is counted, not just the primary.

We can see clear trends in the distribution of what methods were used to determine luminosities. The brighter single objects rely almost entirely on spectral energy distribution measurements and estimates from the $H$-band relation, while the dimmer objects primarily rely on the \textit{Spitzer} and W2 relations. Given the large uncertainty associated with the spectral type relation, only a handful of single objects rely on spectral typing for a luminosity estimate. Within the multiple system objects, this is the most common way to determine the luminosity, often with the use of an estimated spectral type. It is a testament to the difficulty of characterizing unresolved binaries or faint secondary sources that this is the case. Ironically, given our desire to determine the initial mass function, a number of these objects have mass measurements or constraints from orbital fits but no luminosity measurement. Where possible, spectral follow-up should be prioritized for these objects to improve the accuracy of this local luminosity sample.

Counterintuitively, the dimmest bin has a plurality of objects with empirically measured luminosities, while the next two brighter bins do not. This is because these coldest objects were heavily targeted in the first cycles of JWST (GO 2124, 2302, 2473; J. Faherty, M. Cushing, L. Albert), while the mid- to late-T dwarfs were largely not observed. As such, there is a significant dearth of precise direct luminosity measurements for these T dwarfs, which impacts our understanding of the brown dwarf sequence since these objects bridge the gap between the cold JWST samples and the samples focused on the L/T transition. The lack of these objects is part of why the feature in the W2/luminosity relation discussed in Section \ref{subsec:W2} was not previously noted. More observations in this regime are necessary for a complete understanding of the evolution of brown dwarf fundamental parameters and chemistry.

The focus of JWST studies on cold brown dwarfs also leads to another surprising feature in the fraction of multiple objects within the sample. While the total fraction decreases with luminosity as expected \citep{fontanive_hst_2023}, there is a significant increase in the faintest bin. This can be directly attributed to JWST studies and searches for brown dwarf binaries in the Y dwarf regime, as all the brown dwarf multiples in this bin (aside from the very wide orbiting L 97-3 B) were discovered as binaries or given strong evidence in favor of their binarity by JWST. This, on top of the Malmquist bias favoring binaries over their fainter solivagant brethren, is what results in a larger fraction of multiple objects than in any bin fainter than the L/T transition (17$-$18 mag bin). It is likely that there are a substantial number of T dwarf binaries yet to be discovered within this sample.

\subsection{Comparison to Best et al. (2024) Luminosity Function}
\begin{figure}
\includegraphics[width=.47\textwidth]{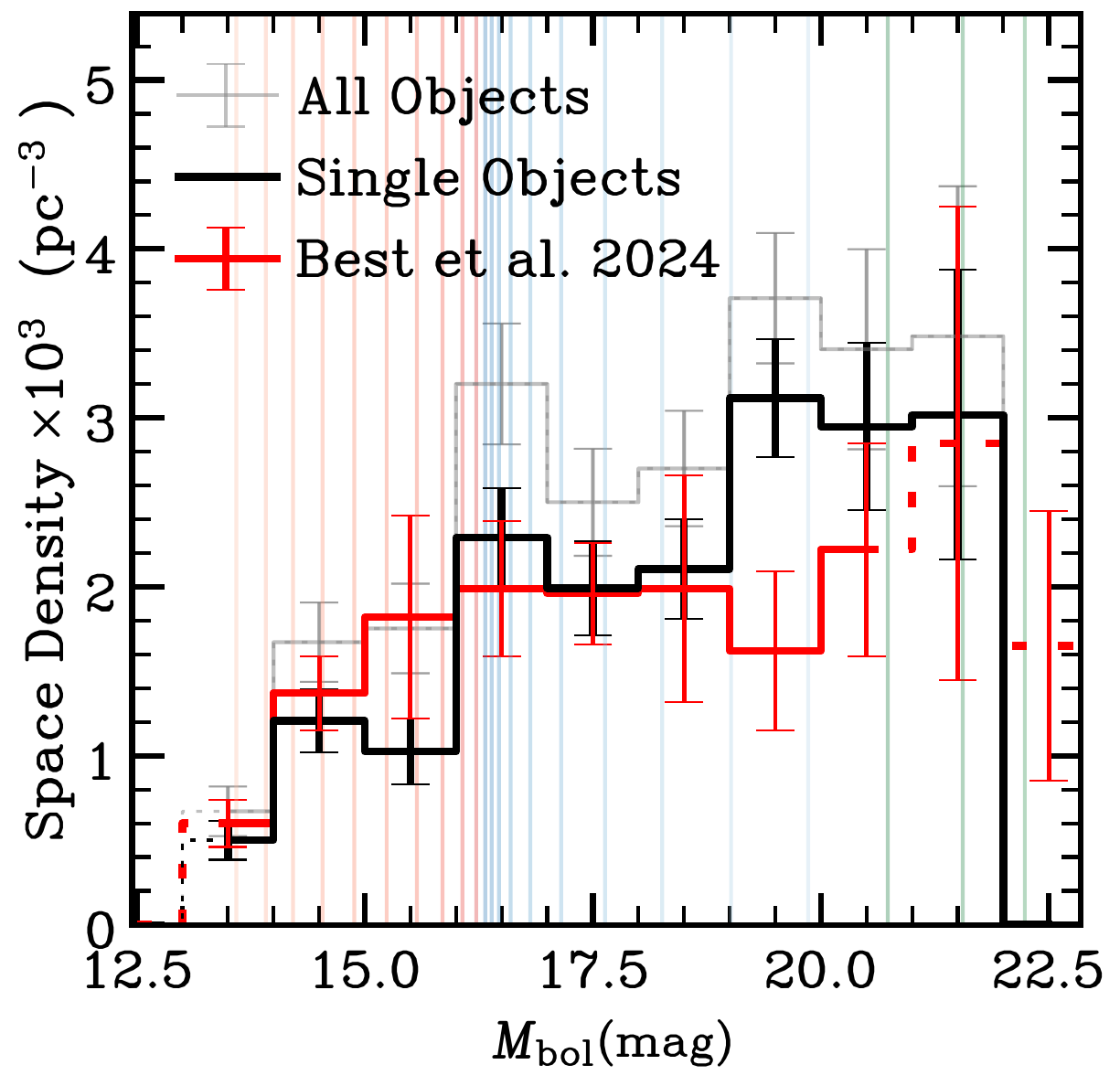}
\centering
\caption{The single-object luminosity function for our volume-limited sample (black) and from \citet{best_volume-limited_2024} (red). The colored vertical lines mark the spectral types based off our spectral type luminosity fit, with the L, T, and Y dwarfs being orange, blue, and green, respectively. The incomplete bins are demarcated by the transition to a dashed line.} \label{fig:MbolBestComp}
\end{figure}

We compare our luminosity function with that of \citet{best_volume-limited_2024}, the most recently published local substellar luminosity function, plotted in Figure \ref{fig:MbolBestComp}. There are several differences in how we chose to build our sample: the volume selected for the sample, the methods for estimating luminosities, and the choice whether or not to include multiple systems. 

The clearest difference between the two functions is that our space density is systematically higher, a result of our inclusion of multiples that \citet{best_volume-limited_2024} excludes. To keep this from muddying the comparison, we re-created our luminosity function with only single objects, following the same process as with the full sample. This can be found in Table \ref{tbl:Density} and is also plotted in Figure \ref{fig:MbolBestComp}, and we see the single-objects function appears similar to a scaled down version of the all-objects function, though the 2nd and 3rd brightest bins (15$<$$M_\mathrm{bol}$$<$17) see the greatest reduction due to these bins having the highest fraction of multiple objects. For the rest of this section, when we refer to our luminosity function we will be talking about our single-objects luminosity function.

As we discussed in Section \ref{sec:CompBestLbol}, there is a $\sim$0.5 magnitude systematic offset between our luminosities and those from the \citet{best_volume-limited_2024} super-magnitude method. This offset impacts bins where \Mbol$\geq$19 mag, as objects get shifted brighter, increasing the density in our last three bins compared to \citet{best_volume-limited_2024}. 

Another differences between our and \citet{best_volume-limited_2024}'s samples is that while we sample the entire sky, \citet{best_volume-limited_2024} only covers a portion of the sky, but extends out to 25 pc to arrive at a larger volume (though in practice due to completion limits the adopted distances for individual bins are at or below 20 pc). The different volumes sampled have a minimal impact on the final luminosity function, as both our groups use corrections to counteract possible sampling biases. The only bin where it causes a difference is the $M_\mathrm{bol}$ = 15$-$16 bin. While we find we are complete out to 20 pc with 32 objects in this limit, \citet{best_volume-limited_2024} has this bin only complete out to 15.3 pc with 19 objects, but with large uncertainties. It is unexpected for this bin to be incomplete at 15 pc, as both their work and ours shows the surrounding bins are complete to farther distances, and the bin is entirely composed of L dwarfs which \citet{best_volume-limited_2024} finds that nearly all of the L dwarf spectral types are complete out past 20 pc (L3 being the lone exception). 

The incompleteness in the 15$-$16 mag bin appears to be a result of small number statistics. It happens to be the case that in this bin nearly all of the objects closer than of 10 pc fall within the 68\% of the sky that \citet{best_volume-limited_2024} surveys, while this is not true past 10 pc. Furthermore, there is a higher density of objects within 10 pc than between 10 and 15 pc. As a result their $<V/V_\mathrm{max}>$ for this bin skew lower and fall below their threshold for completeness at $\sim$15 while still weighted heavily by the higher density of the inner volume. This is partly why the space density uncertainty is so large in this bin for the \citet{best_volume-limited_2024} survey, as the random injection of one or two objects during their Monte Carlo simulation is enough to stabilize $<V/V_\mathrm{max}>$ above the threshold. By using the full-sky sample, we dilute the density within 10 pc, and the additional objects stabilize the $<V/V_\mathrm{max}>$ above our cutoff. 

Overall, between this bin and the difference due to the luminosity offset, our luminosity function increases at fainter magnitudes instead of a staying nearly constant. We also find our uncertainties on almost all bins to be roughly equivalent or smaller. Most importantly, we have reduced the uncertainties on the dimmest bins where we have made the greatest strides in improving the \lbol{} measurements. Given the improvement in the accuracy of individual luminosity measurements from \citet{beiler_precise_2024}, and the resultant ability to more accurately estimate the luminosities of the dimmest objects, it might be surprising that the uncertainties have not fallen more. This is in part because of the incorrect precision attributed to the super-magnitude method (Section \ref{sec:CompBestLbol}), which limits how much objects can shift from bin to bin in Monte Carlo simulations. 

We also see a $\sim$1$\sigma$ enhanced density in the 16$-$17 mag bin that is not seen in \citet{best_volume-limited_2024}. This spike corresponds to the L/T transition, which matches predictions from \citet{saumon_evolution_2008} where brown dwarf atmospheres transition from cloudy to cloudless and their luminosity evolution stalls. However, this feature is not statistically significant in the luminosity function using these one magnitude wide bins.

\section{How Binning Shapes The Luminosity Function}\label{sec:binnings}
While one magnitude wide bins are a convenient choice, it has not been shown to be optimal or unbiased. To help get a sense of how ``correct'' this choice of binning is, we use the leave-one-out cross-validation likelihood described in \citet{hogg_data_2008} on the sample of luminosities. For this sample, the optimal number of bins ended up being 16, though the difference in the leave-one-out likelihood was minimal for 14$-$20 bins. This number of bins is also not necessarily the optimal choice for our luminosity function, only our sample of luminosities. The distinction is that the sample of luminosities is incomplete, which we try to account for with the $<V/V_\mathrm{max}>$ test and various correction terms, but is not accounted for in this leave-one-out method since the method is applied directly to the sample. Theoretically, we could apply corrections during the test, but that would need to happen each time we generate a histogram for the leave-one-out test since the state of the bins determines the corrections. This is computationally prohibitive. As such we treat the above analysis and the result of 16 bins as a useful starting point rather than an optimal choice. 

\begin{figure*}
\includegraphics[width=\textwidth]{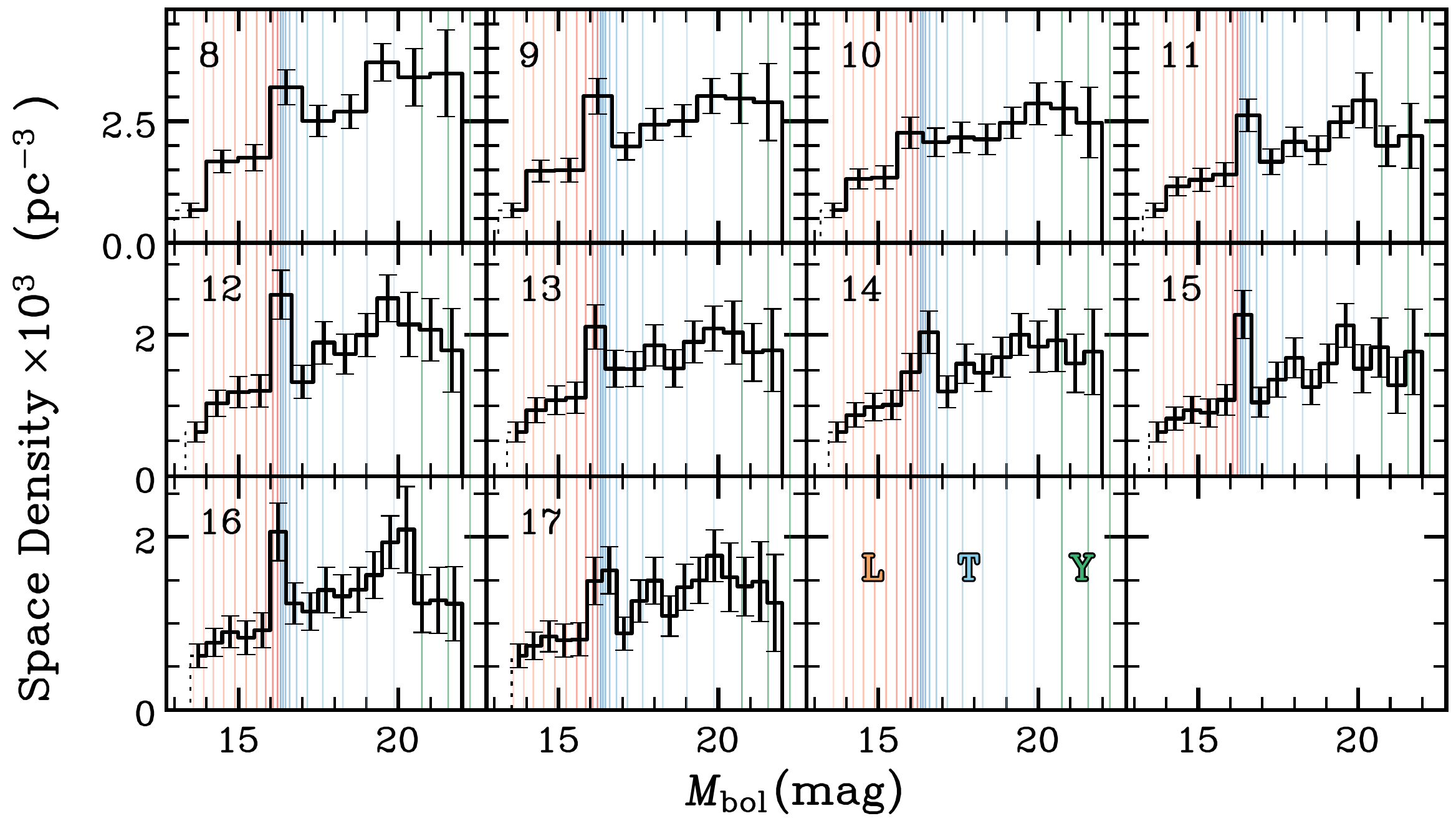}
\centering
\caption{The luminosity function for our volume-limited sample across several (8$-$17 equal width bins from 14 to 22 mag) different binning. The colored vertical lines mark the spectral types based on our spectral type luminosity fit, with the L, T, and Y dwarfs being orange, blue, and green, respectively. The brightest bin is incomplete due to our cutoff at the M/L transition, demarcated as such by the dashed line.} \label{fig:MbolAll}
\end{figure*}

To get a sense of the impact that the choice of bins has on the luminosity function, we follow the procedure in Section \ref{sec:LumoVmax} to generate luminosity functions with 8 to 17 bins from 14$-$22 mag. We report the details of each function in a zenodo repository\footnote{https://zenodo.org/records/23425768}, but plot them all for comparison in Figure \ref{fig:MbolAll}. We will refer to a particular binning by the number of bins in the fitting range (14$-$22 mag), so the function with the fewest and most bins will be Binning 8 and Binning 17, respectively. Given these are space density functions, the height of each bin decreases as bin width decreases, meaning comparisons are entirely about the shape of the distribution. 

Overall, the functions look broadly similar, with the broad features being consistent across the different binnings. We see that the density below 16 mag has a slight positive slope, and is less dense than at magnitudes above 16 mag. Above 17.5 mag the uncertainties increase and this makes it difficult to discern true features from random scatter. However there does appear to be a consistent humped distribution with a local maximum at 20 mag.  

The most obvious and consistent feature is the 16$-$17 mag peak we noted in the previous section. It exists across all the binnings, though it is less clear in some of the coarser binnings, particularly Binning 10. The lack of clarity comes from a combination of large bin size diluting the strength of the peak (as seen in Binning 8), as well as the different edges of the bin causing the peak that exists in the luminosity sample to be divided amongst several bins (as seen in Binnings 10, 14, and 17). From Binnings 15 and 16, we can see that the underlying feature is quite thin ($<$0.5 mag), and from the combination of Binnings 11, 13, 14, and 15 we can estimate that the feature is centered somewhere between the L9 and T0 spectral types ($\sim$16.3 mag). We note that this feature is robust to the removal of objects from multiple systems, though it becomes marginally weaker.

As seen from differences between the L/T transition peak for various binnings, while the broad features are consistent, the binning does impact the luminosity function. For example, if Binnings 10 or 16 were the only binnings tested, they would likely result in dramatically different interpretations despite being based on the same underlying sample. 

\section{Simulating the Local Luminosity Function}\label{sec:LbolSim}
With these luminosity functions now constructed, we can begin to constrain the underlying mass and age function. To do this, we generate synthetic populations by randomly drawing pairs of masses and ages from assumed distributions, and converting them into a population of luminosities using evolutionary models that describe how the luminosity of a brown dwarf with a given mass evolves with time. In this section we will discuss the various choices that go into the creation of the synthetic population.

\subsection{Assumed Mass Distributions}
We follow in the tradition laid down by studies of both the stellar and substellar initial mass function \citep{burgasser_t_2004,kroupa_salpeter_2019,kirkpatrick_initial_2024,best_volume-limited_2024} by adopting a power law mass function such that
\begin{equation}
    \frac{dN}{dM}\propto M^{-\alpha},
\end{equation}
where $M$ is mass and $N$ is the occurrence rate. We must also define some lower and upper mass limit to ensure this is normalizable. As such we include a minimum mass ($M_\mathrm{min}$) as a parameter along with $\alpha$, and adopt a maximum mass of 80 \mjup\ to include the entire substellar mass range. There are other functional form choices we could make, but the power law has been shown to provide sufficient flexibility to fit the data and provides better fits than a log-normal distribution \citep{kirkpatrick_field_2021}. As such we chose only this mass distribution to limit the number of fits we needed to run. 

\subsection{Assumed Age Distribution}
\citet{burgasser_t_2004} and \citet{raghu_simulating_2024} found that the choice in age distribution has a marginal impact on the simulated effective temperature distribution. This is further corroborated by \citet{best_volume-limited_2024}, which used an exponential birthrate/age distribution and found that a wide range of age distributions can replicate their observed luminosity function, though with a strong dependence on $\alpha$. They break this degeneracy using the fraction of L0$-$L7 dwarfs that are young in their sample compared to the synthetic populations, and find that this favors a distribution skewed toward younger ages. 

To retain the ability to test this result, we use an exponential age distribution as one of our chosen age distributions of the form
\begin{equation}
    \frac{dN}{dt}\propto e^{-\beta t},
\end{equation}
where $t$ is the age. Note that we are choosing to define $\beta$ based on the age distribution, rather than the birthrate distribution as done by \citet{best_volume-limited_2024}. Since we are dealing with proportionalities, the birthrate and age distributions are simply reciprocals of each other, meaning that the $\beta=-0.44\pm0.14$ \citet{best_volume-limited_2024} reports would correspond to our $\beta=0.44\pm0.14$. 

One benefit of this exponential function is that when $\beta=0$ the age distribution is constant, matching what was used in \citet{kirkpatrick_initial_2024}. However we want to test whether an extra age parameter is statistically advantageous to the fits. As such we also include fits to a uniform age distribution, as was favored by \citet{kirkpatrick_initial_2024}. We also test an age distribution based on the local stellar age distribution \citep{mazzi_dissecting_2023}, which we detail in Appendix \ref{app:Mazzi}.

For all of our age distributions, we have an upper age cutoff at 10 Gyr, consistent with previous studies \citep[e.g.][]{burgasser_t_2004}. The lower bounds are set by the minimum age for which the evolutionary models have data.

\subsection{Evolutionary Model Options}\label{sec:EvoOptions}
For our choice of evolutionary models, we use the hybrid evolutionary models from \citet[][hereafter SM08]{saumon_evolution_2008} and \citet[][ hereafter Red Diamondback]{davis_sonora_2025}. While other evolutionary models exist, these are the only up-to-date ones that include the transition from cloudy to clear atmospheres at the L/T transition, and this hybrid approach is required to fit the peak that we see in our luminosity function. 

For the hybrid SM08 evolutionary models, this transition is modeled by using cloudy models ($f_\mathrm{sed}$=1) above 1400 K, less cloudy models ($f_\mathrm{sed}$=4) below 1200 K, and linearly interpolating the surface boundary conditions between these two temperatures to fill in the gap. This change in the surface boundary conditions acts to slow the cooling of brown dwarfs as they cross the L/T transition, resulting in the peak we see in our luminosity function. The SM08 models have a lower age bound of 3 Myr, and mass bounds of 0.002 and 0.085 $M_\odot$, which we adopt when using these models.

The Red Diamondback models are updated versions of the Sonora Diamondback models \citep{morley_sonora_2024} that stitch together the Sonora Diamondback atmospheric boundary condition for cooler ($T_\mathrm{eff}$$<$2400 K) objects with higher effective temperature ($T_\mathrm{eff}$) atmospheric boundary conditions from the SPHINX M dwarf grid \citet{iyer_sphinx_2023}. These additional boundary conditions improve the models' accuracy for young, massive brown dwarfs. As such, the lower age bound drops to 1 Myr, and the modeled masses range from 0.0005 to 0.08 $M_\odot$. To match the L/T transition, Sonora Red Diamondback uses the same method as the Diamondback models, with the atmospheric boundary condition being composed of cloudless atmospheric models at $T_\mathrm{eff}$$\leq$1300~K and cloudy atmospheric models ($f_\mathrm{sed}=$ 2) at $T_\mathrm{eff}$$\geq$1400~K. Note that this assumes and L/T transition ``width'' of 100 K, in comparison to the 200 K width (1200-1400~K) of the SM08 hybrid models, so that Red Diamondback has a ``sharper" L/T transition than SM08.

We will show in later sections that, due to the transition at 1300 K, the Red Diamondback models do not accurately reproduce the observed luminosity functions. Since we now have the sensitivity to determine where the transition should occur, we generated new Red Diamondback evolutionary models to test with L/T transitions at 1325, 1350, 1375, 1400 K, with the same L/T transition ``width'' of 100 K. Doing so for an L/T transition temperature of 1400 K is trivial: we simply calculate the atmospheric boundary condition as before, but with cloudless atmospheric models at $T_\mathrm{eff}\leq$ 1400 K and cloudy atmospheric models ($f_\mathrm{sed}=$2) at $T_\mathrm{eff}\geq$ 1500 K. However, there are no such cloudless atmospheric models at 1325, 1350, or 1375 K (and similarly no cloudy models at 1425, 1450, or 1475 K) to directly calculate the boundary condition temperature at 10 bars ($T_{10}$). To set the $T_{10}$ for these intermediate L/T transition temperatures, we linearly interpolate in $T_{10}$ from the closest two atmospheric models. For example, for an L/T transition at 1350 K, the $T_{10}$ for $T_\mathrm{eff}=$ 1350 K is linearly interpolated from the $T_{10}$'s of the cloudless atmosphere grid's $T_\mathrm{eff}=$ 1300 and 1400 K models, and the $T_{10}$ for $T_\mathrm{eff}=$ 1450 K is linearly interpolated from the $T_{10}$s of the cloudy atmosphere grid's $T_\mathrm{eff}=$ 1400 K and 1500 K models. This is a fine approximation assuming that $T_{10}$ does not appreciably change on scales smaller than the 100 K spacing of our $T_\mathrm{eff}$ grid. We provide these new Red Diamondback models at the Zenodo repository\footnote{https://zenodo.org/records/23425768}. We refer to the original models as the Red Diamondback models, while we will refer to the newly generated models as RDBTTTT, where TTTT denotes the transition temperature (e.g. RDB1350).

\subsection{Fitting the Observed Luminosity Function with a Synthetic Population}
To generate a single synthetic population, we draw pairs of ages and masses from the selected age and mass distributions. We linearly interpolate the chosen evolutionary model to determine the luminosities for the entire sample of age-mass pairs, which we bin to match the observed luminosity function. Although we limit our age and mass draws based on the bounds of the evolutionary models, these bounds are not constant throughout the model. For example, although the SM08 models have overall mass bounds of 2 and 85 \mjup, the lower bound at 10 Gyr is only 13 \mjup{} and at 0.003 Gyr the upper bound is only 16 \mjup. The Red Diamondback has no such constriction at the young regime, but at 10 Gyr the lowest possible mass is 6 \mjup. This means the random pairs of ages and masses sometimes fall outside of the interpolation bounds, and need to be replaced with new draws. 

This replacement shifts the output sample's age and mass distributions from their input distributions, as was previously shown in \citet{raghu_simulating_2024}. For example, for input parameters $\alpha$=0.5, $\beta$=0, and $M_\mathrm{min}$=0, the output age distribution is closer to $\beta=0.02$, while the output mass distribution becomes a decreasing function below the lower bound of the evolutionary model. Even with these deviations, the luminosity function is consistent with the luminosity function made without redraws. This is because the two areas not covered by the models are entirely outside of our selected luminosity range: high-mass young objects are too bright, and low-mass old objects are too faint. Since the redraws remove objects outside the luminosity function range and replace them from the same input distributions, this merely has the effect of increasing the sample size of the simulated luminosity function. This means we can consider the simulated luminosity function to be consistent with the selected input distributions and do not need to worry about $\alpha$ and $\beta$ being biased by the bounds of the evolutionary models. We note that if the luminosity function bounds were increased such that the bounds were not entirely enclosed by the evolutionary model, this would shift the underlying age and mass distributions.

Rather than producing a grid of synthetic luminosity functions, we run a MCMC routine to sample the mass and age distribution space. For the natural logarithm of the likelihood function we use 
\begin{equation}
    \mathrm{ln}~\mathcal{L} = -\frac{1}{2}\sum \left(\frac{\rho_\mathrm{obs}-C y_\mathrm{syn}}{\sigma_\mathrm{obs}}\right)^2,
\end{equation}
where $y_\mathrm{syn}$ and $\sigma_\mathrm{obs}$ are the observed space densities and their uncertainties for a single binning, $y_\mathrm{syn}$ is the synthetic space density, and $C$ is the scale factor that maximizes $\mathrm{ln}~\mathcal{L}$, defined as 
\begin{equation}\label{eqn:C}
    C=\frac{\sum \rho_\mathrm{syn}\rho_\mathrm{obs}/\sigma_\mathrm{obs}^2}{\sum{\rho_\mathrm{syn}^2/\sigma_\mathrm{obs}^2}}.
\end{equation}
We use uniform priors of $-2 < \alpha < 2.5$, $2 < M_\mathrm{min} < 25$ \mjup, and $-1 < \beta < 3~\mathrm{Gyr}^{-1}$ (where applicable), and let 16 walkers wander for 10,000 iterations each after a 1000 iteration burn-in step. The 10,000 iterations were sufficient for convergence across all our model fits. Each iteration generates a luminosity function with 10,000 synthetic objects, balancing the need for fast computations with stability of the synthetic luminosity function. This fitting process is repeated for all 10 binnings to arrive at 10 posterior distributions which we use to obtain estimates of the parameters and their covariances. We do not present fits for every combinations of age distribution and evolutionary model, instead including only those important to the analysis.

\begin{figure*}
\includegraphics[width=\textwidth]{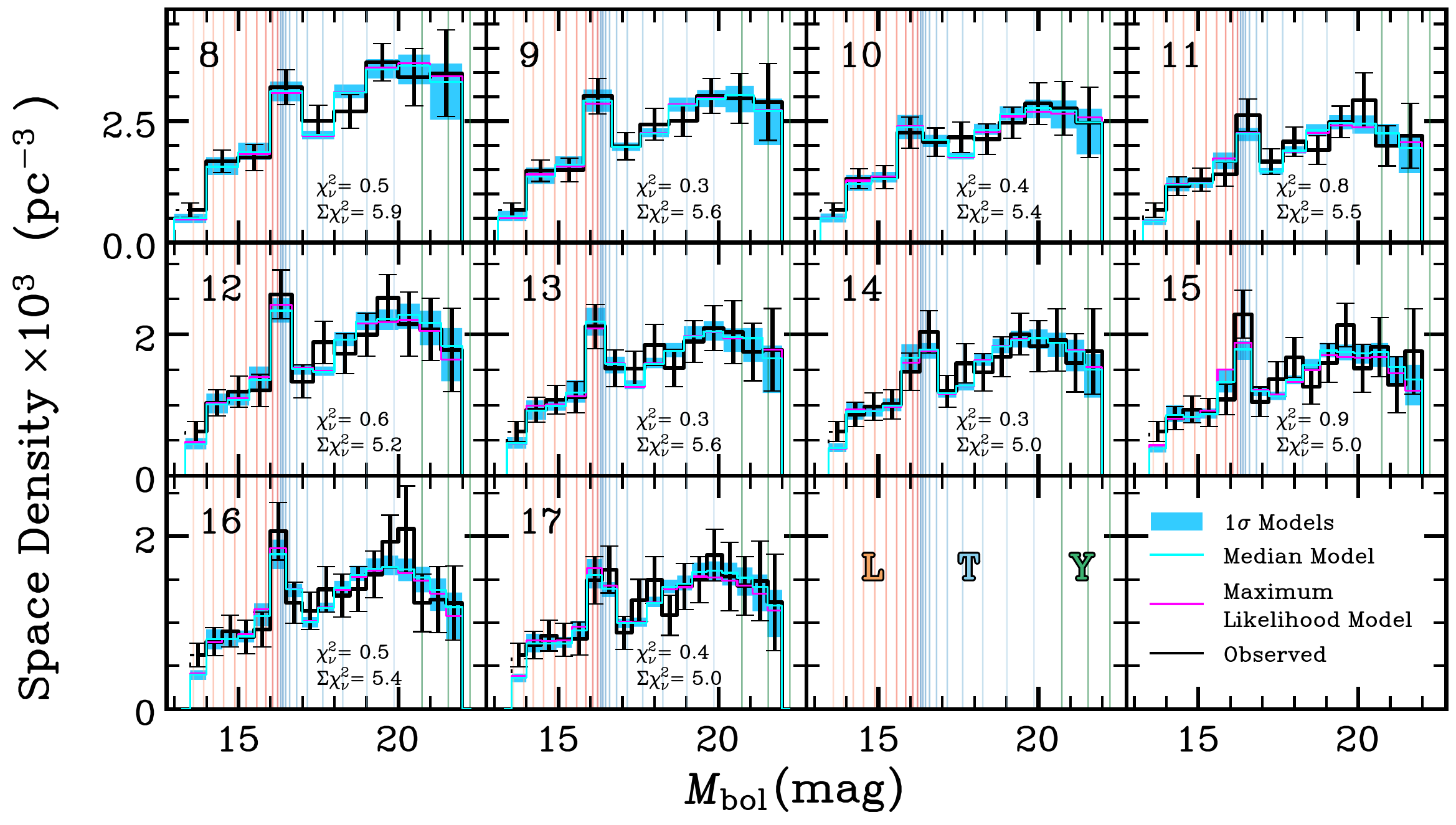}
\centering
\caption{The same as Figure \ref{fig:MbolAll} showing the luminosity function for each binning, but overplotted with the model fits using the SM08 evolutionary models \citep{saumon_evolution_2008}. We plot the maximum likelihood model in green and the median-parameter model in red. We also plot 1$\sigma$ confidence intervals as a red shaded region. The reduced $\chi^2$ of each individual fit to the median-parameter model is reported in each box, along with the sum of the reduced $\chi^2$ ($\Sigma\chi^2_\nu$) for comparisons of that individual median-parameter model to all the binnings (re-binned onto the same x-axis). These models generally result in good fits to both the individual binnings they were fit, and produce consistent comparisons across all binnings. The models do show a tendency to underestimate the density of the L/T transition peak at $\sim$16 mag. We note that the first bin (demarcated by a dashed line) is not fit due to incompleteness from the lack of M dwarfs, for this or any models.}\label{fig:SM08Fit}
\end{figure*}

\begin{figure}
\includegraphics[width=0.45\textwidth]{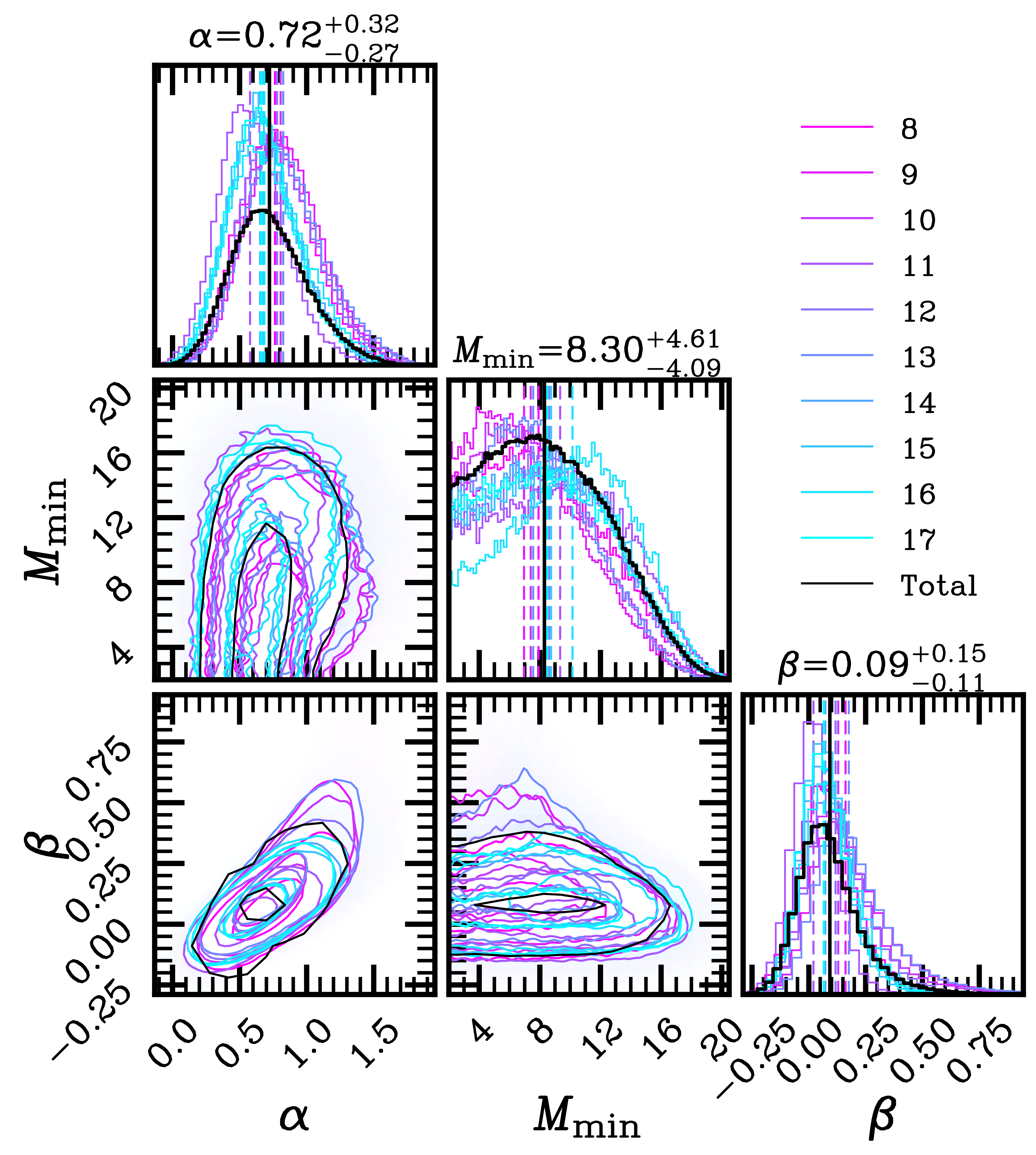}
\centering
\caption{Marginalized posterior probability distributions of $\alpha$ and $M_\mathrm{min}$, which define the mass distribution, and $\beta$, which defines the age distribution, for all binnings (colored by binning). The 2D contours mark the 1 and 2$\sigma$ confidence intervals. The dotted vertical lines mark the median value of each distribution. We also compute the average of all the individual distribution and plot the 1D distributions in black. The reported values correspond with the median and 1 $\sigma$ confidence intervals. We only marginally constrain $M_\mathrm{min}$, but are able to place constraints on $\alpha$ and $\beta$ from only fitting the luminosity function.} \label{fig:SM08Corner}
\end{figure}

\section{Constraints on Mass Distribution, Age Distribution, and Evolutionary Models} \label{sec:MassFunc}
\begin{figure*}
\includegraphics[width=\textwidth]{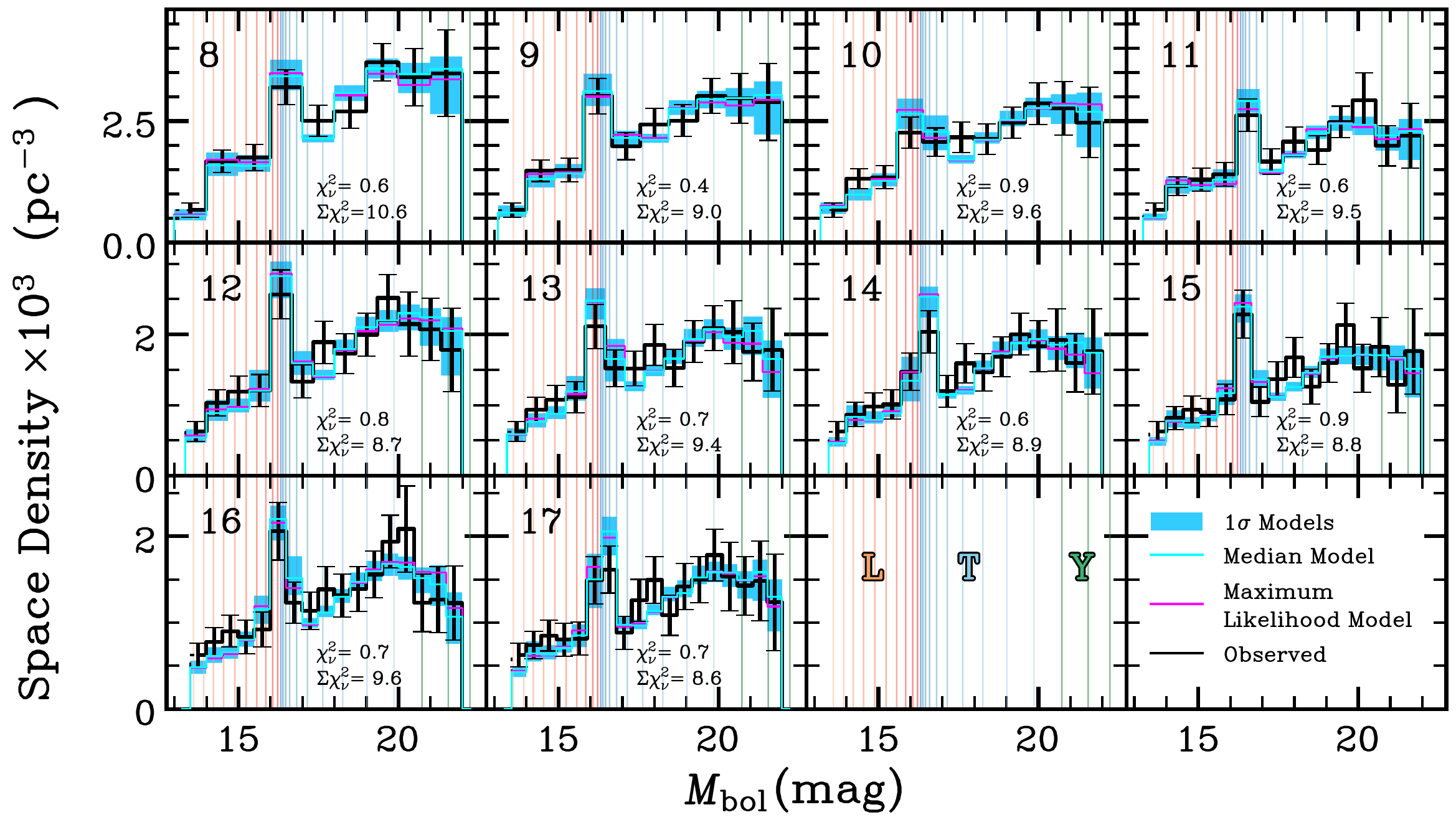}
\centering
\caption{The same as Figure \ref{fig:SM08Fit}, but fit with the Red Diamondback evolutionary model. The individual fits are reasonable, though the L/T transition peak is often offset, especially at higher resolutions. The $\Sigma\chi^2_\nu$ values are also large, showing that fits to one binning does not correspond to good fits to other binnings. } \label{fig:RDB1300Fit}
\end{figure*}

\begin{figure}
\includegraphics[width=0.48\textwidth]{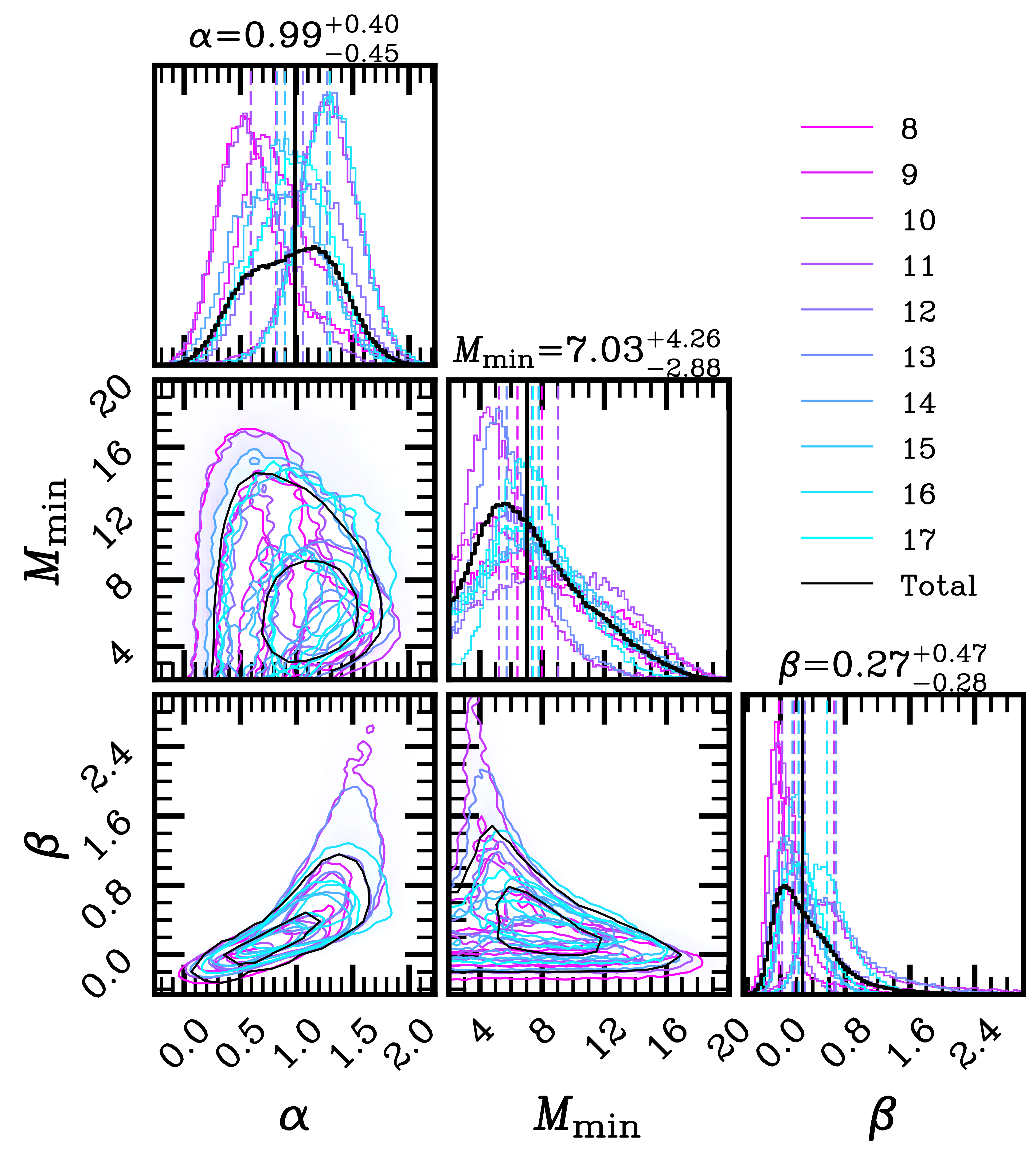}
\centering
\caption{The same as Figure \ref{fig:SM08Corner}, but showing the distributions for the fits to the Red Diamondback model. Unlike the SM08 fits, the individual Red Diamondback model fits are not consistent. Some binnings have values similar to the SM08 models, but the majority have significantly larger $\alpha$ and $\beta$ values with little agreement between models. We also see longer tails on the positive side of the $\alpha$ and $\beta$ distributions. Given the discrepancy between individual binning distributions, the statistics should not be taken as a summary of these fits.} \label{fig:RDB1300Corner}
\end{figure}

We show the corner plots and the model comparisons for the fits to every binning using both evolutionary models and assuming an exponential age distribution in Figures \ref{fig:SM08Fit}$-$\ref{fig:RDB1300Corner}, with the first two figures showing the results of the SM08 fits and the last two showing Red Diamondback fits results. To demonstrate the model comparisons to the luminosity function, we plot the maximum likelihood model, a model generated using the median parameters (which is similar but not identical to the 50th percentile synthetic luminosity function), and shade the 16$-$84th percentile models (1$\sigma$ confidence interval). In the corner plots, we plot the average of the posteriors of all different binning fits along with all the individual posteriors, and report the median and 1$\sigma$ confidence intervals of this distribution. Note that because each MCMC run has the same number of samples, all binnings are equally weighted in the averaged posterior. 

\subsection{Fits using the SM08 Evolutionary Models}
Given that the binned luminosity functions are sampling the same continuous luminosity function, if the fitted model is correct we would expect consistent fits across all choices of binning. This is broadly what we see for the posteriors of the SM08 evolutionary models. All the individual median values are all within 1$\sigma$ of the averaged distribution. The $\alpha$ and $\beta$ distributions are roughly gaussian and symmetric, with a slight tail towards higher values, and have a strong positive correlation. The averaged minimum mass distribution peaks at 8 \mjup, though is much less constrained than $\alpha$ and $\beta$. That said, it is interesting that the fits are not agnostic past 8 \mjup, but that there is a preference away from the lowest possible minimum mass. 

Comparing the median-parameter model and the observed luminosity functions, the fits are reasonable, with individual reduced $\chi^2$ ($\frac{\chi^2}{n_\mathrm{bins}-n_\mathrm{params}}$, where $n_\mathrm{params}=3$ for the exponential age fits, and 2 for the uniform age fits) ranging from 0.3 to 0.9. The model luminosity function underestimates the density at the L/T transition peak for several models, with the largest discrepancy approaching 20\%, with only two cases of overestimation. Meanwhile, the next brightest bin from the peak is consistently 1$\sigma$ over-estimated. 

\begin{figure}
\includegraphics[width=0.48\textwidth]{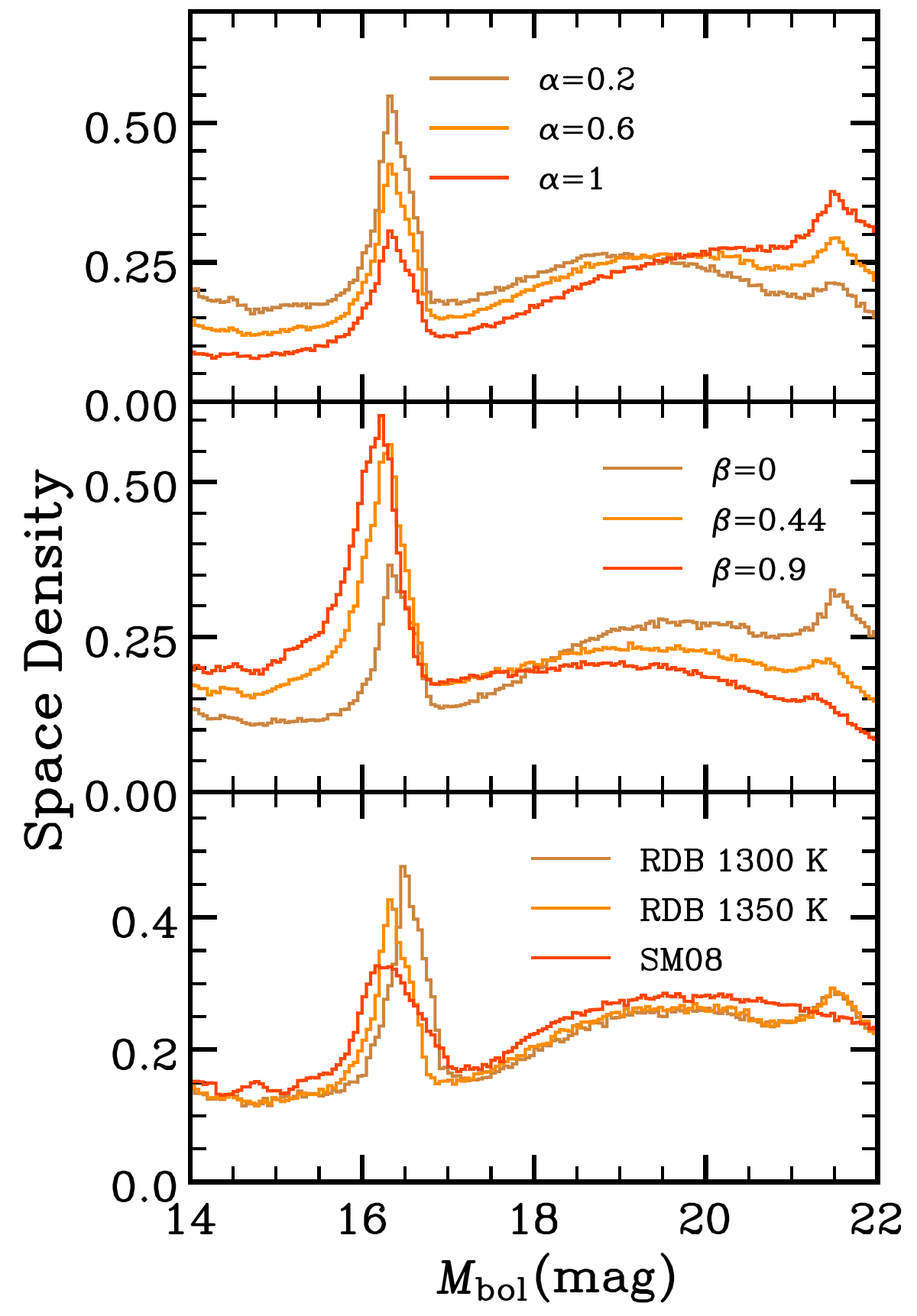}
\centering
\caption{Synthetic luminosity functions over a range of $\alpha$ (top), $\beta$ (middle), and evolutionary models (bottom). An increase in $\alpha$ causes an increase in the slope of the total distribution (and vice versa), pivoting at 19.5 mag. $\beta$ shows the opposite trend (decreasing slope as $\beta$ increases, pivoting at 18 mag), but $\beta$ also shifts the position and height of the L/T transition. The choice of evolutionary model can also impact the position and shape of the L/T transition peak. In particular, increasing the temperature where the model transitions from a cloudy to cloudless boundary condition shift the peak to brighter luminosities.  } \label{fig:RangeOfParams}
\end{figure}

We also see that our observed luminosity function is systematically over-dense for the bins at $\sim$18 mag. While this over-density impacts the quality of the fit, it does not impact the parameterization. The modeled density of the $\sim$17$-$18 mag bins show minimal variation as a function of $\alpha$ and $\beta$ (see Figure \ref{fig:RangeOfParams}), and the little variation that does exist is further suppressed since $\alpha$ and $\beta$ are correlated and produce opposing effects. This is true for all the evolutionary models, not just for the SM08 models, and can be seen clearly by the tight 1$\sigma$ confidence intervals on the model luminosity functions. 

While each binning is fit individually, we are also interested in how well the model for one binning fits the rest of the binnings. Again, each binning should be tracing the same underlying distribution, and so any one binning model should adequately fit the rest of the binnings. As a metric for this, we rebin each model, fit it to every binning, and sum the $\chi^2_\nu$ of all the binnings to get $\Sigma\chi^2_\nu$. From this we see that models with worse $\chi^2_\nu$ fits are not necessarily bad fits as a whole (see Binning 15), and similarly that it is possible to have fits that are good for a particular binning but are worse for the rest of the models (see Binning 8). As a whole, the SM08 evolutionary models generate consistent fits across all the binnings ($\overline{\Sigma\chi^2_\nu}$=5.36), as expected from the overlapping individual posterior distributions. 

We do wish to address what appears at first to be a systematic bias as a function of binning: Binnings 8-10 all fall above the median, while Binnings 15-17 all fall below it. However, this overstates the preference, as Binnings 8 and 17 binnings are actually closer to the median than Binnings 10 and 15. Similarly, Binnings 11 and 13 sit as the minimum and maximum $\alpha$, respectively, and therefore act as counter examples to this trend (and further demonstrating how a fit to a single binning should not be regarded indicative of the whole sample). Lastly, as stated previously, the median parameter of each individual fit falls within the 1$\sigma$ uncertainties of the averaged distribution. As such we conclude that this apparent bias is primarily small sample trends due to random scatter. 

\subsection{Fits using the Red Diamondback Evolutionary Models}

The Red Diamondback model fits do not show the same level of consistency across binnings as the SM08 fits. From the corner plots, we see two main peaks in $\alpha$ and $\beta$ (one roughly in agreement with the SM08 model fits, and one peaking at $\alpha=1.3$ and $\beta=0.6$). The remaining distributions are scattered between these two peaks. While there are two binnings (11 and 15) that produce individual fits comparable or better than the SM08 model fits, the $\Sigma\chi^2_\nu$ values increase by $\sim$4 over the SM08 model fits (and $\overline{\Sigma\chi^2_\nu}$=9.27). This implies that this model can be tweaked to fit individual luminosity functions, but that it is not a good fit to the underlying luminosity function. As such, even though we report summed posterior distributions, they should not be trusted as indicative of the underlying mass and age distributions. The inability to find a consistent model fit is the result of the L/T transition peak, specifically the location in luminosity space. When the peak sits within bins that cover primarily L dwarfs, we see these elevated $\alpha$ and $\beta$ fits. 

Figure \ref{fig:RangeOfParams} shows why this is the case. The bottom panel compares the Red Diamondback (marked as RDB 1300 K) and SM08 evolutionary models ($\alpha$=0.6, $\beta$=0.1), as well as one of our newly generated Red Diamondback models that places the cloudy-to-clear transition at a hotter temperature (marked as RDB1350). We see a clear difference between the models at the L/T transition. The Red Diamondback model peaks $\sim$0.5 mag later than the SM08 models, with a much narrower and taller peak, though both terminate at the same magnitude. The SM08 peak location matches with what we see in the data, while the Red Diamondback fits must use other parameters to correct the location. Specifically, it relies on increasing the $\beta$ parameter.

Increasing $\beta$ pushes the peak to brighter magnitudes (Figure \ref{fig:RangeOfParams}, middle panel), as the larger number of young objects from these distributions result in an L/T transition populated with lower mass objects, and therefore larger radii and higher luminosities\footnote{The reverse trend is also seen, with the peak shifting to fainter magnitudes for increasingly negative values of $\beta$, though this trend is significantly weaker.}. This shift is not linear with $\beta$, slowing as $\beta$ gets further from zero. Increasing $\beta$ also strongly impacts the rest of the luminosity function: the slope greater than 17 mag decreases and the number of objects with magnitudes less than 16.5 increases. 

For most changes to $\beta$, increasing $\alpha$ has the inverse effect. The slope past 17 magnitudes increases, and there are fewer bright objects. This is why there is such a strong correlation between $\alpha$ and $\beta$ in the fits. However $\alpha$ has no impact on the location of the peak at the L/T transition, simply scaling the height of the peak. As such, we see a clear pattern in the fits using the Red Diamondback evolutionary models. If the binning is too low resolution or by chance does not adequately resolve the discrepancy between the modeled and observed peak position, the fit returns parameters similar to the SM08 models. If the binning does resolve the peak position, the $\beta$ parameters must increase to match the peak, while the $\alpha$ also increases to counteract the changes to the rest of the synthetic luminosity function. We note that while $\alpha$ and $\beta$ are strongly correlated around 0, this correlation does break. Eventually (for $\beta \gtrsim 0.8$) increasing $\beta$ causes diminishing changes to the luminosity function, meaning it no longer counteracts increases from $\alpha$, capping $\alpha$ to 1.8 in this case. This is why in Figure \ref{fig:RDB1300Corner} the $\beta$ posterior has a large tail while $\alpha$ does not, as was also seen in \citet{best_volume-limited_2024}. 

It may be questioned how we know the discrepancy is caused by the evolutionary model rather than some other issue. There are three main reasons for this. Firstly, that while several binnings are fit with higher $\beta$ values, they do not converge on a specific $\beta$. Secondly, the other set of binnings does largely converge to $\beta\simeq0.05$ showing that when the L/T transition peak does not dominate the fit that the fit has a preference for $\beta$ values similar to the SM08 models. Lastly, these high $\beta$ values correspond to $\alpha>1$, which is discrepant with non-local studies and other methods of determining the substellar mass function \citep[e.g.][]{gennaro_hst_2020,sumi_free-floating_2023}. Therefore, we propose that the most likely cause for inconsistent fits across binnings is the assumed transition temperature in the published Red Diamondback models.

\subsection{Fits to Modified Red Diamondback Models}
\begin{figure*}
\includegraphics[width=\textwidth]{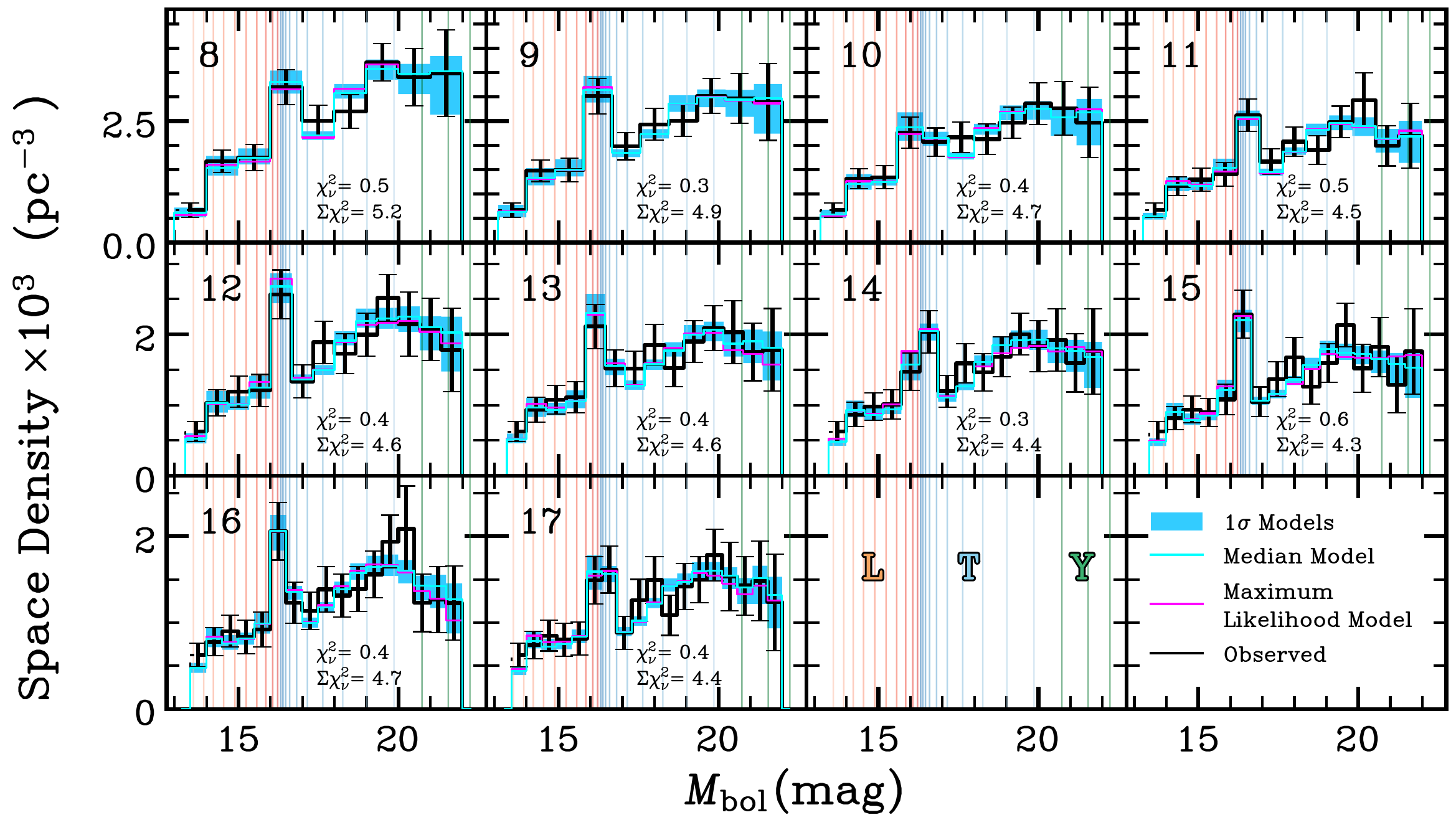}
\centering
\caption{The same as Figure \ref{fig:SM08Fit}, but fit with the RDB1350 evolutionary model. The fits are excellent, especially at the L/T transition. The fit for one binning also fits the other binnings well, showing they are actually fitting the underlying observed luminosity function well. The only bins that are consistently poorly fits are the two bins at 18 mag. All the other models are also unable to fit these two bins. } \label{fig:RDB1350Fit}
\end{figure*}

\begin{figure}
\includegraphics[width=0.48\textwidth]{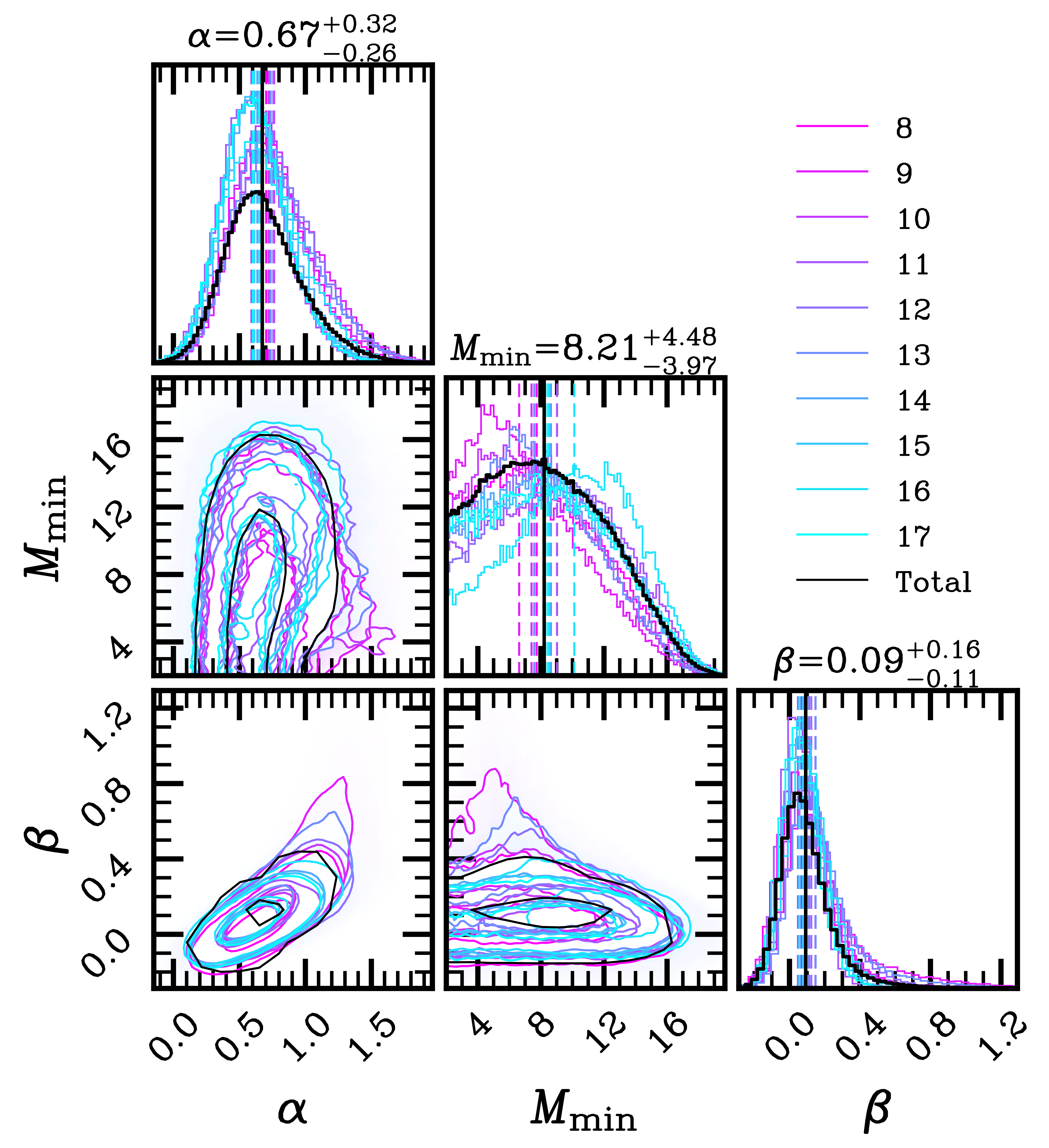}
\centering
\caption{The same as Figure \ref{fig:SM08Corner} but showing the distributions for the fits to the RDB1350 models. The individual distributions are consistent with each other, and the fits give tight constraints on $\alpha$ and $\beta$.} \label{fig:RDB1350Corner}
\end{figure}

As previously stated in Section \ref{sec:EvoOptions}, since the we are now sensitive to the transition temperature of the evolutionary models, we generated new versions of the Red Diamondback models with different transition temperatures at 25 K steps to determine the correct transition temperature. Moving to hotter transition temperatures shifts the L/T transition peak to brighter luminosities, as seen in Figure \ref{fig:RangeOfParams}. We include all the fits to our observed luminosity function and their resultant corner plots at the Zenodo link where the models can also be found\footnote{https://zenodo.org/records/23425768}, but in this paper we will only show the RDB1350 results (Figures \ref{fig:RDB1350Fit}-\ref{fig:RDB1350ConstCorner}). They produce better fits than all the other models, as the peak magnitude of the RDB1325 model is too faint, and the RDB1375 model is too bright. The RDB1350 luminosity model is centered on roughly the same magnitude as the SM08 model, however it retains the narrower and taller peak from the original Red Diamondback model. 

The RDB1350 model generates the best-fit luminosity functions across all our models, both to individual binnings and cumulatively across all binnings. It results in reduced $\chi^2$ values from 0.3$-$0.6 and ${\Sigma\chi^2_\nu}$ from 4.3$-$5.2 (and $\overline{\Sigma\chi^2_\nu}$=4.63). Unsurprisingly, this is primarily due to it ability to correctly simulate the L/T transition pileup, especially compared to the published Red Diamondback models. The RDB1350 models even show improvement over the SM08 models, as the SM08 model consistently generates more objects in the bin just before the peak while the RDB1350 models do not. 

Looking at the fit parameters, we find the individual binning fit parameters are all consistent with each other, with no median value deviating by more than 1$\sigma$ of any of the other distributions, and deviating from the averaged distribution by at most 0.5$\sigma$. Therefore, due to the goodness-of-fit, both individually and collectively, and the consistency of the fit parameters, we consider the RDB1350 models to be the best choice for fitting the local luminosity function, and the following parameterization as the selected exponential model posteriors of this work: $\alpha=0.67^{+0.32}_{-0.26}$, $\beta=0.09^{+0.16}_{-0.11} ~\mathrm{Gyr}^{-1}$, and $M_\mathrm{min}=8.21^{+4.48}_{-3.97}$.

As further proof of the veracity of these parameters, the SM08 and RDB1350 models both give similar mass and age function parameters from their fits, both for individual binnings and cumulatively. The SM08 models give larger values across all parameters, but always well within 1$\sigma$. The fact that the spread between the two evolutionary models in smaller than between different binnings further demonstrates the importance of including binning as a potential source of bias in fit parameters.

\subsubsection{Uniform Age Distribution Fits with the RDB1350 Models}\label{subsec:Uni1350}
\begin{figure*}
\includegraphics[width=\textwidth]{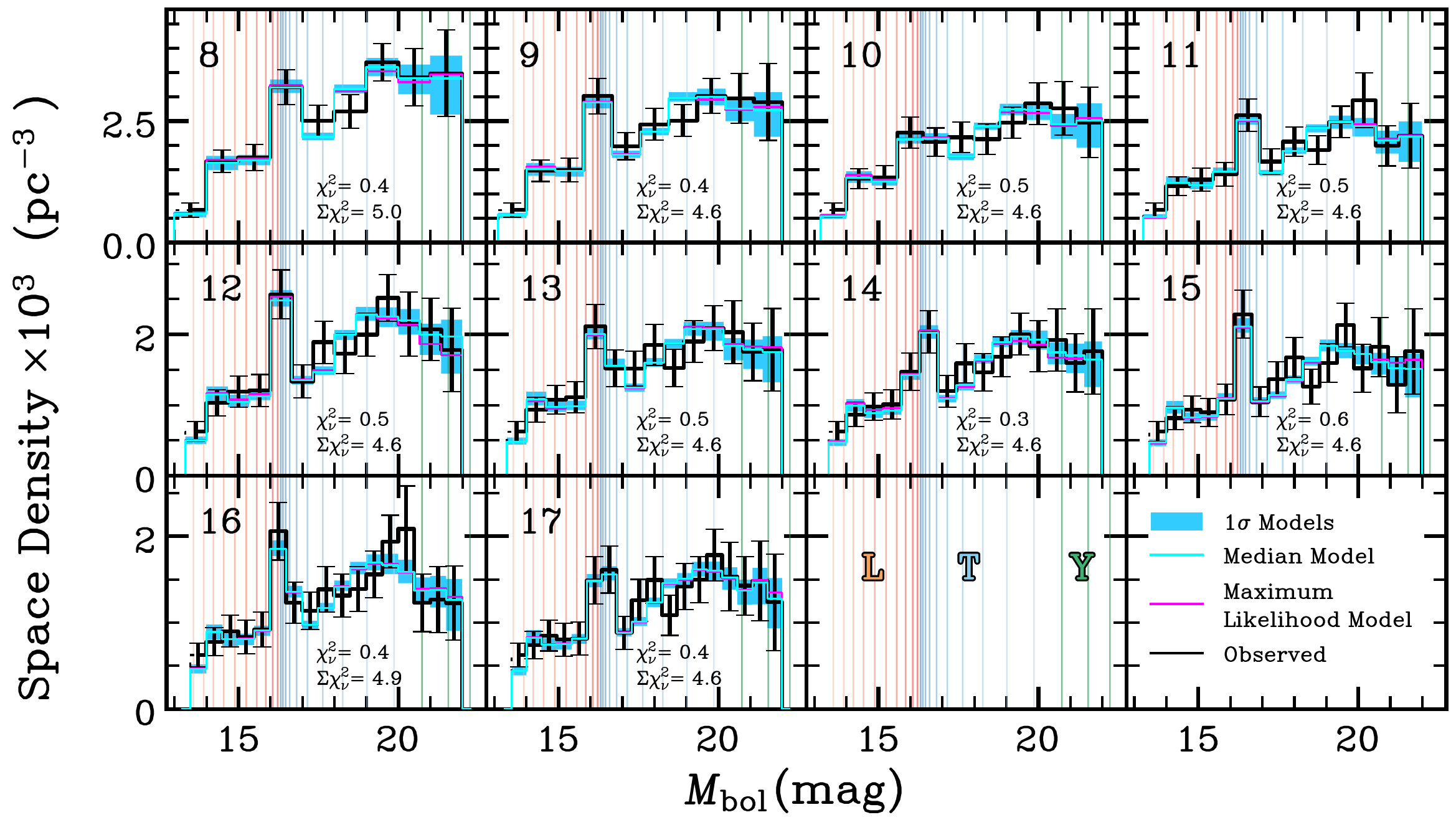}
\centering
\caption{The same as Figure \ref{fig:RDB1350Fit}, but fit with a uniform age distribution. As with the exponential age distribution, the fits are excellent, with almost no difference in the reduced $\chi^2$ and $\Sigma\chi^2_\nu$ between the two models. We do see a tendency for the uniform age distribution to slightly fit better at lower bin numbers, and the exponential distribution at higher bin numbers.} \label{fig:RDB1350ConstFit}
\end{figure*}

\begin{figure}
\includegraphics[width=0.48\textwidth]{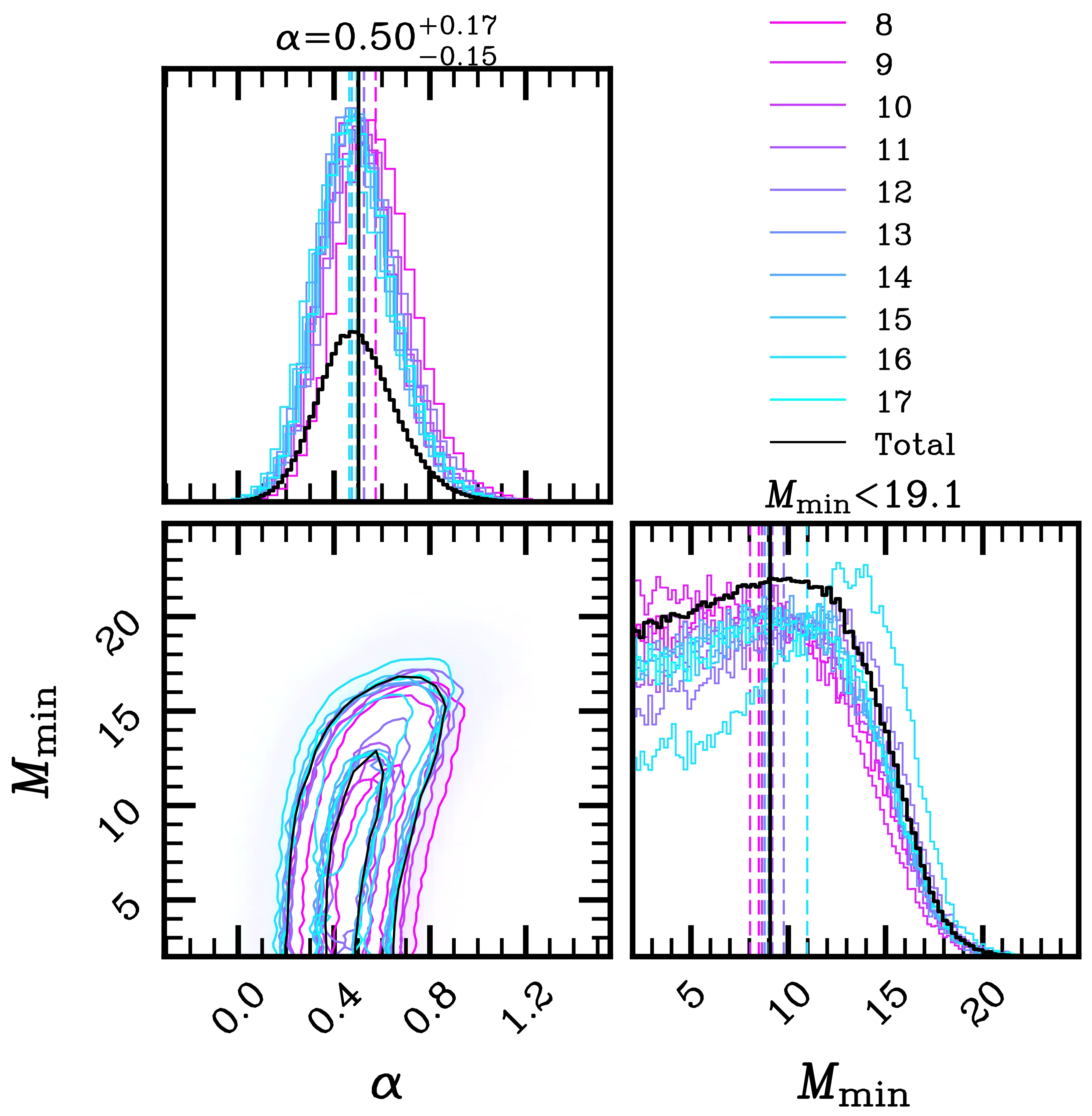}
\centering
\caption{The same as Figure \ref{fig:RDB1350Corner} but fit with a uniform age distribution. The individual distributions are consistent with each other, and the fits give tight constraints on $\alpha$.} \label{fig:RDB1350ConstCorner}
\end{figure}

To test if the additional age parameter $\beta$ improves the fit enough to justify its inclusion, we also run fits using the RDB1350 models with a uniform age distribution, as adopted by \citet{kirkpatrick_initial_2024}. The results are shown in Figures \ref{fig:RDB1350ConstFit} and \ref{fig:RDB1350ConstCorner}.

We find that both the reduced $\chi^2$ and $\Sigma\chi^2_\nu$ are nearly identical between the exponential and uniform age distributions, and that the posteriors show similar levels of consistency across binnings. We also find that the uncertainties on $\alpha$ have been nearly halved without the $\beta$ parameter ($\alpha=0.50^{+0.17}_{-0.15}$), which makes sense as the $\beta$ parameter allows for both higher and lower values of $\alpha$ to provide reasonable fits due to their strong correlation. The median $\alpha$ value is also within $1\sigma$ of the exponential distribution fit, which is expected as the uniform age distribution ($\beta$=0) is within $1\sigma$ of its median $\beta$ parameter. 

Interestingly, the minimum mass is less constrained on the low mass end, showing that younger distributions have a greater need for a minimum mass cutoff above the one set by the evolutionary model bounds. Given the lack of a clear turnover, we chose to report a 3$\sigma$ upper bound for the $M_\mathrm{min}$ ($<=$19.11 \mjup), but note here the median and $\pm1\sigma$ for posterity ($9.07^{+4.66}_{-4.71}$ \mjup). 

As for differences in the fits, we do see that the constant age distribution has slightly lower $\Sigma\chi^2_\nu$ values at lower bin numbers, and worse values for the high bin numbers. This is understandable, as the extra parameter gives greater freedom to fit the larger number of data points. One of the few clear differences between the two model fits is that the uniform age fits tend to under-predict the L/T transition space density, while the exponential distribution fits tend to over-predict it. 

Since both models give such similar fits when accounting for the additional parameter in the reduced $\chi^2$, it is unclear which parameters to adopt as the canonical parameters for this work. The uniform age distribution has 1 fewer parameter and tighter $\alpha$ constraints, but does rely on an extra underlying assumption, while the exponential age distribution adds a parameter that does not significantly improve the fit, but allows for freedom in the age distribution. As such we report both, and leave it up to the reader and community which to use based on their preferred assumptions. For the rest of this paper, to avoid the necessity of duplicating plots and tables for two similar models, we adopt the exponential age distribution fit parameters.

\section{Discussion} \label{sec:Discussion}
\subsection{Notable Discrepancy in Model Fits}
Comparing the modeled and observed luminosity functions, we do find a consistent discrepancy at $\sim$17.75 mag (corresponding to roughly T6.5). The observed luminosity function is over-abundant compared to the models at this magnitude, while the bin immediately following this one is under-abundant. The feature itself stands out more with smaller bin sizes, but has the strongest impact in Binning 8. Given that this is seen in all the binnings across multiple well-populated bins, it is unlikely that these deviations are due to small number statistics. Despite there being a 1$\sigma$ deviation between model and data, we do not expect this deviation to have a systematic effect on the fit parameters. As mentioned earlier in Section 6.1, these bins have some of the least variation with $\alpha$ and $\beta$, and the fact that they are offset in opposite directions limits their impact on the scaling of the synthetic luminosity function. 

The question remains if this is a real feature unaccounted for by the models, or if this is an error in the observed luminosities. It is unlikely that the fault lies on a singular relation, as these bins do not show a preference toward or away from any specific method for determining luminosities and the relations do not produce systematically different luminosities. The pileup does roughly corresponds to the over-luminous objects we see in luminosity-$M_\mathrm{W2}$ space (Section \ref{subsec:W2}, Figure \ref{fig:allFits}). Given that these magnitudes sit at the faint edge of the \citet{filippazzo_fundamental_2015} and \citet{sanghi_hawaii_2023} samples, it is possible that a handful of objects have luminosities that are multiple $\sigma$ off their measured values. For example, ULAS J102940.52+093514.6 would sit in this overluminous region based on the \citet{sanghi_hawaii_2023} (log$(L_\mathrm{bol}/L_\odot)=-5.44\pm0.12$), but the JWST measurement is consistent with the luminosity-$M_\mathrm{W2}$ relation (log$(L_\mathrm{bol}/L_\odot)=-5.657\pm0.023$). If a handful of objects were similarly offset, this would bring the model and observed luminosity function into alignment and eliminate outliers in the luminosity-$M_\mathrm{W2}$ relation.

\subsection{Undiscussed Features of the Best-Fit Luminosity Function}
\begin{figure*}
\includegraphics[width=\textwidth]{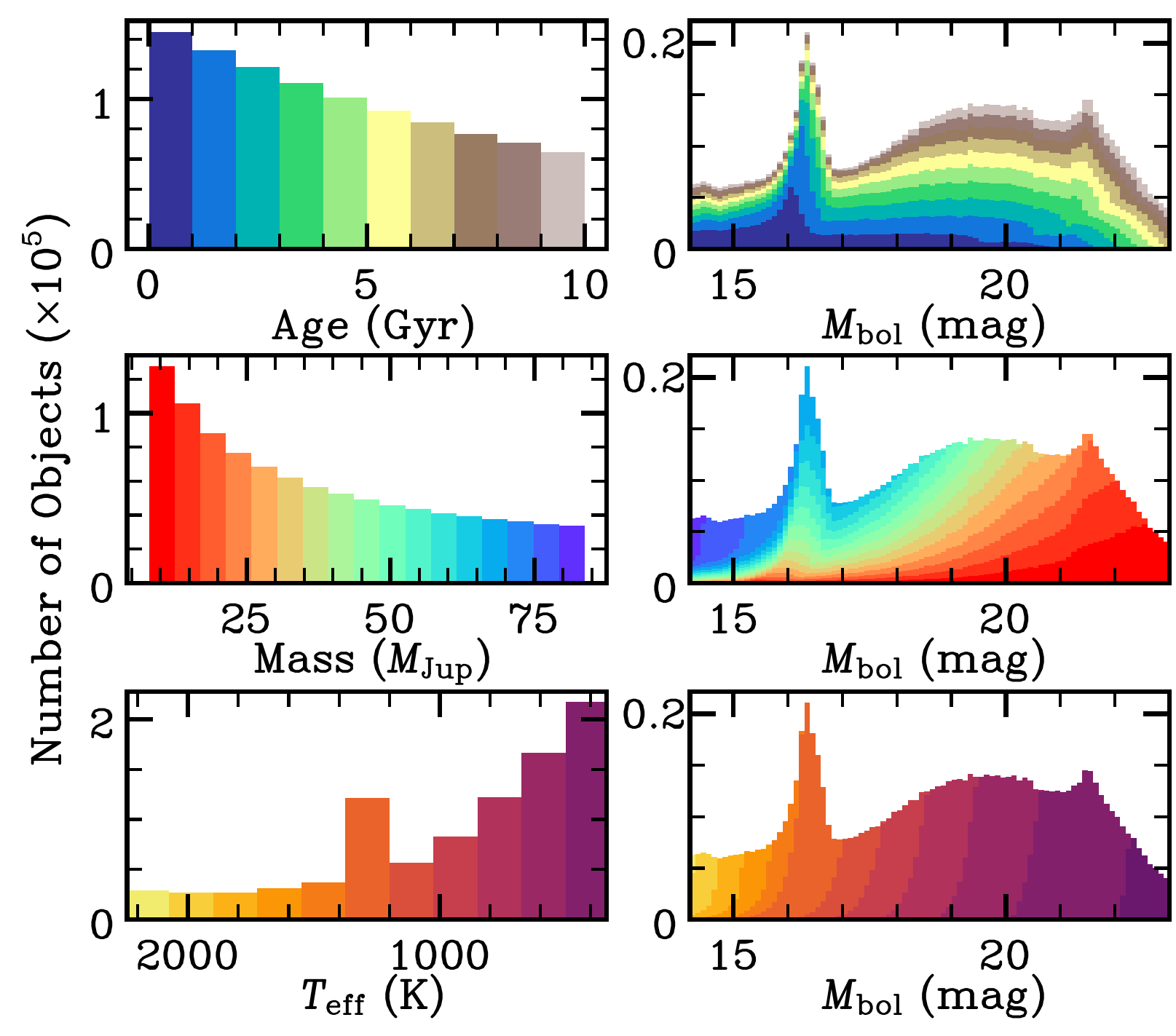}
\centering
\caption{\textbf{Top Left:} our adopted age distribution ($\beta$=0.09) based on the RDB1350 fits in 1 Gyr bins. \textbf{Middle Left:} our adopted power-law mass distribution ($\alpha=0.67$, $M_\mathrm{min}$=8.21) based on the RDB1350 fits in 5.2 \mjup{} bins. The minimum mass is we selected is merely from the middle of the fit distribution since we only have a 3$\sigma$ upper bound. \textbf{Bottom Left:} the temperature distribution generated by the above mass and age distributions in 150 K bins. \textbf{Top Right:} the luminosity function based on the mass and age distributions on the left, binned into 0.1 mag bins and colored based on the age bins on left (blue is younger, tan is older). \textbf{Middle Right:} the same luminosity function as in the top right, colored based on the mass bins on left (blue is more massive, red is less massive). \textbf{Bottom Right:} the same luminosity function as in the top right, colored based on the effective temperature bins on left (yellow is hotter, purple is cooler). } \label{fig:Demograph}
\end{figure*}

Having constrained the underlying age and mass distributions, it is worthwhile to inspect the resultant luminosity function at a higher resolution. We plot the luminosity function for the median parameters of the RDB1350 exponential age distribution fits ($\alpha=0.67$, $\beta=0.09$, $M_\mathrm{min}=8.21$ \mjup) twice in Figure \ref{fig:Demograph}, once color coded by age and the other by mass, along with the input age and mass distributions. 

Two features in these higher resolution luminosity functions that we have not yet discussed are a one-magnitude-wide dip that starts at 20.4 mag, and the peak the follows it at 21.5 mag. As seen in Figure \ref{fig:RangeOfParams}, these features becomes clearer as the distribution gets older and lower mass. The lower mass is adding clarity by adding more objects in this faint regime, but it only marginally increases the depth and height of the features. Meanwhile the move to older distributions significantly strengthens both features. Interestingly, the peak is not seen in the SM08 models, and the dip is significantly diminished.

These features are the result of two sudden slope changes in the evolutionary model isochrones: a transition to a steeper slope at $\sim$20.4 mag and then a shallower slope at $\sim$21.5 mag. The slope of the evolutionary model directly informs the density of objects: steeper slopes indicate rapid evolution and therefore fewer objects, and the opposite is also true for shallower slopes. The steeper slope we see at 20.4 mag starts at 3 Gyr for 18 \mjup{} and 15 Gyr for a 36 \mjup. The slope change becomes more pronounced with age, which is why in Figure \ref{fig:RangeOfParams} the dip is not visible until 6 Gyr, though it is present up to $\sim$2 Gyr. Past 10 Gyr, the slope change occurs at a slightly later luminosity, but at younger ages it is consistent. The transition out of this steep regime happens at 6 Gyr for 17 \mjup{} and 15 Gyr for a 27 \mjup. For the younger objects, the deuterium burning peak happens before it can hit this transition. However the luminosity function peak is also enhanced by the slowing of deuterium burning, as the isochrones at $\sim$4 Gyr no longer see a luminosity burst at 10$-$13 \mjup{} like in the younger isochrones, but they instead plateau, whereas older isochrones continue their rapid luminosity decay. 

When we look at for these features in the binned synthetic mass functions, the peak is not easily seen either because it is the last bin (and therefore not seen as a peak) or it is averaged out since the actual peak is quite narrow. This last bin effect can be seen in the model for Binnings 9, 12, and 13. The dip is more visible more often in the binned luminosity function, being most prominent in the model for Binnings 12, 13, and 17. It is unclear if we see this feature in our data, and our precision is certainly not good enough to claim a detection of this feature. That said, we do often see a dip in the predicted bin, especially at higher resolutions, which points to the potential reality of the model predictions. Detecting this peak and dip would help with the constraint on the various parameters, as the feature is sensitive to all three parameters, and would act as further test of evolutionary models.

As for what mechanism within the evolutionary model is causing this, we are unsure. Both features appear when using the Sonora Bobcat and Diamondback models \citep{marley_sonora_2021,morley_sonora_2024}, though the dip is much tighter in the Diamondback models, and the peak weaker in the Bobcat models. Interestingly, the peak is not seen in the SM08 models, and the dip is significantly diminished in this model. There is no obvious single through-line between these four models that would lead to changes at these older ages and non-extreme masses.

\subsection{Counter-Intuitive Age Distributions as a Function of Spectral Type}
From Figure \ref{fig:Demograph} we can also see the age and mass distributions as a function of magnitude.  This gives another way of seeing why increasing $\beta$ shifts the L/T transition peak to brighter magnitudes, as each age bin shifts the peak. It also shows how different the L, T, and Y age and mass distributions are. To give a better sense of the trends, we determined the median, 16th, and 84th percentile masses and ages for the luminosity ranges of each spectral type (defined by the luminosity-spectral type relation for the spectral type$\pm$0.5). Since the minimum mass changes these values (particularly for the Y dwarfs), we report the values for both 2 and 8 \mjup\ in Table \ref{tbl:SpecRange}. We note that while the L0 and L1 values are reported for completeness, they should not be used. The mass cutoff of the RDB1350 models eliminates nearly all the old stars that dominate this luminosity range, leaving only the quickly evolving young low mass objects. As such we ignore these two spectral types when discussing age and mass trends.

\begin{deluxetable}{cc|cc|cc}
\tablecaption{Age and Mass Distribution within Spectral Types Based on Best-Fit Luminosity Function \label{tbl:SpecRange}}
\tablehead{
\colhead{Spectral}& 
\colhead{$M_\mathrm{bol}$}&
\multicolumn{2}{c}{$M_\mathrm{min}=$2 \mjup}&
\multicolumn{2}{c}{$M_\mathrm{min}=$8 \mjup}\\[-0.2cm]
\colhead{Type}& 
\colhead{Range}&
\colhead{Age (Gyr)}&
\colhead{Mass (\mjup)}&
\colhead{Age (Gyr)}&
\colhead{Mass (\mjup)}
}
\startdata
L0\tablenotemark{*} &13.38$-$13.76 &$ 0.4_{- 0.3}^{+ 0.3}$ &$  70_{-  25}^{+  12}$ &$ 0.4_{- 0.3}^{+ 0.3}$ &$  71_{-  25}^{+  11}$\\
L1\tablenotemark{*} &13.76$-$14.07 &$ 2.7_{- 2.2}^{+ 4.4}$ &$  82_{-  12}^{+   1}$ &$ 2.6_{- 2.1}^{+ 4.4}$ &$  82_{-  13}^{+   1}$\\
L2 &14.07$-$14.38 &$ 2.9_{- 2.4}^{+ 4.3}$ &$  80_{-  16}^{+   1}$ &$ 2.9_{- 2.4}^{+ 4.2}$ &$  80_{-  16}^{+   1}$\\
L3 &14.38$-$14.71 &$ 2.6_{- 2.1}^{+ 4.5}$ &$  78_{-  18}^{+   1}$ &$ 2.6_{- 2.1}^{+ 4.4}$ &$  78_{-  18}^{+   1}$\\
L4 &14.71$-$15.06 &$ 2.4_{- 2.0}^{+ 4.5}$ &$  76_{-  23}^{+   1}$ &$ 2.4_{- 1.9}^{+ 4.6}$ &$  76_{-  22}^{+   1}$\\
L5 &15.06$-$15.40 &$ 1.9_{- 1.5}^{+ 4.5}$ &$  73_{-  26}^{+   2}$ &$ 2.0_{- 1.5}^{+ 4.5}$ &$  73_{-  26}^{+   2}$\\
L6 &15.40$-$15.71 &$ 1.6_{- 1.3}^{+ 4.4}$ &$  68_{-  34}^{+   5}$ &$ 1.6_{- 1.3}^{+ 4.3}$ &$  68_{-  33}^{+   5}$\\
L7 &15.71$-$15.97 &$ 1.2_{- 0.9}^{+ 4.0}$ &$  61_{-  32}^{+  11}$ &$ 1.2_{- 0.9}^{+ 4.0}$ &$  61_{-  31}^{+  11}$\\
L8 &15.97$-$16.16 &$ 1.0_{- 0.5}^{+ 2.9}$ &$  50_{-  17}^{+  20}$ &$ 1.0_{- 0.5}^{+ 2.9}$ &$  50_{-  17}^{+  20}$\\
L9 &16.16$-$16.29 &$ 1.5_{- 0.7}^{+ 2.2}$ &$  55_{-  17}^{+  13}$ &$ 1.5_{- 0.6}^{+ 2.2}$ &$  55_{-  17}^{+  13}$\\
T0 &16.29$-$16.37 &$ 2.1_{- 1.0}^{+ 2.4}$ &$  60_{-  18}^{+   9}$ &$ 2.1_{- 1.0}^{+ 2.4}$ &$  59_{-  18}^{+   9}$\\
T1 &16.37$-$16.44 &$ 2.4_{- 1.0}^{+ 2.5}$ &$  58_{-  16}^{+   9}$ &$ 2.4_{- 1.0}^{+ 2.4}$ &$  58_{-  15}^{+   9}$\\
T2 &16.44$-$16.53 &$ 2.7_{- 1.2}^{+ 2.4}$ &$  58_{-  15}^{+   9}$ &$ 2.8_{- 1.2}^{+ 2.5}$ &$  58_{-  15}^{+   8}$\\
T3 &16.53$-$16.69 &$ 3.3_{- 1.7}^{+ 2.5}$ &$  58_{-  16}^{+   8}$ &$ 3.2_{- 1.7}^{+ 2.5}$ &$  57_{-  16}^{+   8}$\\
T4 &16.69$-$16.96 &$ 3.1_{- 2.2}^{+ 3.0}$ &$  53_{-  20}^{+  11}$ &$ 3.1_{- 2.1}^{+ 3.0}$ &$  53_{-  20}^{+  11}$\\
T5 &16.96$-$17.37 &$ 2.9_{- 2.1}^{+ 3.1}$ &$  48_{-  20}^{+  14}$ &$ 3.0_{- 2.0}^{+ 3.1}$ &$  48_{-  19}^{+  13}$\\
T6 &17.37$-$17.93 &$ 3.3_{- 2.3}^{+ 3.2}$ &$  45_{-  19}^{+  13}$ &$ 3.3_{- 2.2}^{+ 3.1}$ &$  45_{-  18}^{+  13}$\\
T7 &17.93$-$18.63 &$ 3.7_{- 2.6}^{+ 3.5}$ &$  41_{-  17}^{+  13}$ &$ 3.8_{- 2.6}^{+ 3.4}$ &$  41_{-  17}^{+  13}$\\
T8 &18.63$-$19.45 &$ 4.1_{- 2.9}^{+ 3.6}$ &$  34_{-  15}^{+  12}$ &$ 4.2_{- 2.8}^{+ 3.6}$ &$  35_{-  14}^{+  11}$\\
T9 &19.45$-$20.31 &$ 4.2_{- 2.7}^{+ 3.6}$ &$  26_{-  12}^{+   9}$ &$ 4.4_{- 2.7}^{+ 3.5}$ &$  27_{-  11}^{+   9}$\\
Y0 &20.31$-$21.15 &$ 4.2_{- 2.7}^{+ 3.6}$ &$  19_{-   9}^{+   7}$ &$ 4.6_{- 2.4}^{+ 3.4}$ &$  20_{-   7}^{+   7}$\\
Y1 &21.15$-$21.86 &$ 4.7_{- 3.2}^{+ 3.3}$ &$  14_{-   6}^{+   5}$ &$ 5.4_{- 2.5}^{+ 2.9}$ &$  15_{-   5}^{+   5}$\\
Y2\tablenotemark{a} &21.86$-$22.40 &$ 4.6_{- 3.0}^{+ 3.6}$ &$  10_{-   5}^{+   4}$ &$ 6.4_{- 2.6}^{+ 2.3}$ &$  12_{-   3}^{+   3}$\\
\hline
L &13.38$-$16.29 &$ 1.6_{- 1.2}^{+ 4.5}$ &$  70_{-  29}^{+   9}$ &$ 1.6_{- 1.2}^{+ 4.5}$ &$  70_{-  29}^{+   9}$\\
T &16.29$-$20.31 &$ 3.5_{- 2.3}^{+ 3.6}$ &$  37_{-  17}^{+  19}$ &$ 3.6_{- 2.3}^{+ 3.6}$ &$  38_{-  16}^{+  19}$\\
Y\tablenotemark{a} &20.31$-$22.40 &$ 4.5_{- 3.0}^{+ 3.5}$ &$  14_{-   7}^{+   8}$ &$ 5.3_{- 2.6}^{+ 3.0}$ &$  16_{-   5}^{+   7}$\\
\enddata
\tablenotetext{*}{The luminosity for the maximum mass in the RDB1350 models (0.08 $M_\odot$) at 1 and 10 Gyr is 13.62325 and 13.8235, respectively. Above these luminosities there is a paucity of old objects, which is why these two bins have systematically low ages and should be considered unreliable.}
\tablenotetext{a}{We include objects from the model with magnitudes fainter than our observed sample's luminosity cut.}
\end{deluxetable}

As expected, the median mass generally decreases and the median age generally increases with spectral type. However, the L/T transition deviates from this trend. Most notably the median age of L7$-$L9 dwarfs is half that age of the L3 dwarfs, and the T3 dwarfs skew marginally older than the T4 and T5 dwarfs. For mass, we see a rapid decrease in the median mass down to L8 before reversing to a local maximum at T0, after which it continues to decrease through to the Y dwarfs. Given the spectral types are typically thought of as a sequence that brown dwarfs evolve through, it is unexpected that these trends should be anything other than monotonic with spectral type. This is not the result of a systematic offset between young and field brown dwarfs of the same spectral type, as below L0 young and field brown dwarfs have been shown to follow the same luminosity relation \citep{filippazzo_fundamental_2015,sanghi_hawaii_2023}. 

The primary cause is the previously discussed age dependence of the luminosity, where the L/T pileup happens. Young, low-mass objects have brighter luminosities at the L/T transition compared to their older, high-mass counterparts, creating this age gradient across the L/T transition, as seen in Figure \ref{fig:Demograph}. This means that the bright edge of the transition favors young objects, which evolve quickly through the early Ls before being slowed in the later Ls by the formation of silicate clouds in their atmosphere. In fact, at 16 mag (the bright end of the transition), over half of the objects are 1 Gyr or younger, compared to only $\sim$30\% of the early L dwarfs. This means for clusters and associations with ages $<$1 Gyr (and obviously old enough for objects to have evolved to the L/T transition), we should expect a peak in the spectral type distribution in the late Ls, especially in comparison to the early Ts. 

One other factor leading to this is the fact that more massive objects simply evolve through the L dwarfs more slowly. At the extreme end, there are even stars hiding in the early L dwarfs, where the will stay for billions of years burning hydrogen. This naturally biases the L4 and earlier types towards older ages.

The inverse trend causes the early T dwarfs to be slightly older than their mid-T counterparts. A pile-up of older objects occurs at the faint end of the L/T transition, such that at 16.7 mag half of the objects are older than 3.2 Gyr. This does not differ as dramatically from the mid-T dwarfs as the L dwarf age inversion did, as the mid-T dwarfs median age is only 0.4 Gyr younger, but even the extended plateau from T2-T6 is counter-intuitive given the expected trend of population evolving through the sequence. 

We also calculate these ranges for the L, T, and Y spectral classes as a whole, and these follow the expected trends of increasing age and decreasing mass with later types. All three of these trends hold for any distribution with a reasonable amount of young and old objects, as long as the model includes a cloudy to clear transition. We caution that these are general trends, and that the scatter within spectral types is quite large. As such, luminosity measurements alone should not be expected to give strong constraints on the age or mass of an object.

\subsection{Comparison to Best et al. 2024, and the Refutation of the Significantly Young Age Distribution}
As with the luminosity function, we compare our constraints on the mass and age function with those from \citet{best_volume-limited_2024}. We previously discussed the differences between our two luminosity samples, but will briefly reiterate them here:
\begin{itemize}
    \item Our sample extend to 20 pc across the whole sky, \citet{best_volume-limited_2024} extends to 25 pc across 68\% of the sky ($-30^{\circ} \leq \delta \leq 60^{\circ}$)\footnote{In practice due to completion limits the adopted distances for all but one individual bin are below 20.2 pc.}
    \item Our sample includes objects in multiple systems, \citet{best_volume-limited_2024} excludes these from their luminosity function
    \item The methods for determining luminosities of the objects in our samples as described in Section \ref{sec:CompBestLbol}.
\end{itemize}
There are also three other major differences that relate to our determination of the mass and age functions. First, we include the minimum formation mass as an explicit parameter, while they assume a constant minimum mass of 0.002 $M_{\odot}$ based on the minimum mass of the SM08 models. Second, we adopt the Red Diamondback family of models, which were not available at the time for \citet{best_volume-limited_2024}, while they adopt the SM08 models. However, as we can see from our fits, there is a minimal difference in the median parameter values derived from the SM08 and RDB1350 models, so the difference in evolutionary models can be largely ignored. Lastly, we rely entirely on the luminosity function to constrain our parameters, while they apply a second constraint based on the fraction of young objects between L0-L7. 

\citet{best_volume-limited_2024} do not report median and 1$\sigma$ uncertainty values for their $\alpha$ and $\beta$ distributions from fitting only the luminosity function, presumably due to the distributions non-gaussian nature and broad ranges, but they do report rough constraints of $-1 \leq \alpha \leq 1$ and $-0.5 <\beta<5$\footnote{\citet{best_volume-limited_2024} uses $\beta$ as the exponential that defines the birthrate function, rather than age function as we do. This only changes the sign of $\beta$, so for clarity we invert the sign of their $\beta$ values to match ours.}.  Our values are consistent with these constraints, both for the SM08 and RDB1350 models, however our median values fall outside their contour plot's 1$\sigma$ confidence intervals.  When we compare our covariance distributions of $\alpha$ and $\beta$, we see that our entire distribution is shifted to lower $\beta$ and higher $\alpha$. We do both find a similar correlation between $\alpha$ and $\beta$, however we only see hints of their long, unconstrained tail of the $\beta$ distribution. 

The shift in best-fit parameters are due to the difference in our luminosity functions that we noted earlier. In particular, our improvement in the measurement of luminosities has increased the slope of the luminosity function, which results in an increased $\alpha$ and decreased $\beta$ (as seen in Figure \ref{fig:RangeOfParams}). As for our ability to actually constrain the age distribution, that is primarily due to the peak at the L/T transition that we clearly resolve in our observed luminosity function that \citet{best_volume-limited_2024} did not find. This feature is predicted by the evolutionary models that both our works use to determine the reported parameters, and \citet{best_volume-limited_2024} noted that it was surprising that their luminosity function did not contain this feature and was better fit by the cloudless AMES-COND model \citep{baraffe_evolutionary_2003}. 

We believe there are three mechanisms that cause this peak to be absent in \citet{best_volume-limited_2024}'s luminosity function. The first, and we believe primary reason, is the choice of binning. When we use the same binning as shown in Figure \ref{fig:MbolBestComp}, the peak is less clear than at smaller bin sizes or shifted bounds. An unlucky choice in binning might be smoothing out a feature that is in the data. This would be exacerbated by their choice to remove multiple objects from the sample, which weakens (but does not remove) this feature since the binary fraction decreases with spectral type \citep{fontanive_constraining_2018}. We also discussed in detail (Section \ref{sec:CompBestLbol}) how and why their 15$-$16 mag bin that precedes the peak is denser than ours. This over-density would make it harder to see the peak in their sample. All of this combined could result in the feature existing within the \citet{best_volume-limited_2024} sample, but being unseen in their reported luminosity function. There is also the possibility that a luminosity systematic is at fault either in our work or theirs, but directly measured luminosities and methods of estimation are robust within this luminosity range, so we see this as unlikely.

Since they lack the age constraint provided by resolving the L/T transition peak, they apply a young L dwarf fraction constraint, giving them their reported values of $\alpha=0.58^{+0.16}_{-0.20}$ and $\beta=0.44\pm0.14$. While our $\alpha$ values are consistent, our $\beta$ values are discrepant by $2.2\sigma$. However, given that $\alpha$ and $\beta$ are so strongly dependent on one another, the $\alpha$ agreement is a facade. Adopting a $\beta$ value consist with their fits would result in an $\alpha$ of 1.2 for the RDB1350 model, which would be in disagreement with nearly every previous study of the local Solar neighborhood (see Table 5 in \citet{best_volume-limited_2024} and references therein). 

It seems obvious to compare their determined fraction of young L dwarfs to the fraction from a synthetic population based on our adopted mass and age parameters. \citet{best_volume-limited_2024} calculated their observed fraction for L0-L7 objects, identifying which object in their synthetic population fall in this spectral type range based on effective temperature bounds. The bounds are determined by inverting the \teff-spectral type relation from \citet{stephens_08-145_2009} to find temperature estimates for M9.75 and L7.25 typed objects. 

We follow their strategy, but instead use our updated luminosity-spectral type relation rather than effective temperature. The spectral type bounds of M9.75 and L7.25 correspond to $M_\mathrm{bol}$ bounds of 13.49 and 15.91 mag. However we adopt 13.8235 as our upper bound instead of 13.49, as above this brightness there is a paucity of older objects due to the arbitrary maximum mass chosen when creating the RDB1350 evolutionary models. We generate a synthetic population with 10,000,000 objects using the RDB1350 model and exponential age fit parameters ($\alpha=0.67$, $\beta=0.09$, and $M_\mathrm{min}=8.21 $\mjup), using a large number of draws due to the subsets of populations we will be dealing with. We use the same age bounds (0.001 and 10 Gyr) as our synthetic luminosity functions, as well as the same upper bound on the mass of 0.08 $M_\odot$. Within the above luminosity bound, we find 7.6\% of objects are younger than 200 Myr. Given the poor constraints on minimum mass, we also tested several cutoffs given the poorer constraint, and found for 2-12 \mjup{} the value only shifted by 0.9 \%pt across that range. We completed the same fits with the RDB1350 uniform age distribution mass function ($\alpha=0.5$), and find a markedly lower fraction of young L dwarfs at 4.7\%.

The exponential and uniform age distributions fall 0.6 and 1.7$\sigma$, respectively, from the observed fraction of $9.2^{+3.0}_{-2.6}\%$ reported by \citet{best_volume-limited_2024}. This constraint would seem to favor the slightly young distribution of the exponential fit over the uniform age distribution. \citet{best_volume-limited_2024} does note that two of their young objects identified via low-gravity spectral signatures have kinematics that suggest much older ages \citep{gonzales_reanalysis_2019}. Removing these two objects would lower their observed fraction to 7.8\%, which would place our uniform age fraction within $\sim$1$\sigma$ and give even better agreement with the exponential fraction. If these objects are old as suggested by their kinematics, it also brings into question how well we can date objects based on low-gravity signatures, potentially lowering this percentage even further. 

It ought to surprise the reader that we are arriving at such high percentages of young L dwarfs in our synthetic populations, given that the significantly younger distribution reported by \citet{best_volume-limited_2024} ($\alpha=0.58^{+0.16}_{-0.20}$ and $\beta=0.44\pm0.14$, assuming $M_\mathrm{min}=0.002 M_\odot$) resulted in a fraction of $8.3\%$ (Will Best, priv comm). We have been unable to replicate this fraction, as when we generate a synthetic population with these parameters we find a young L dwarf fraction of 14.8\%.

To ensure there are no confounding factors, we seek to fully duplicate their result by adopting the SM08 evolutionary models, their effective temperature bounds derived from \citet{stephens_08-145_2009} (1439$-$2295 K), and their age and mass bounds (0.003$-$10 Gyr and 0.002$-$0.085 $M_\odot$). We note that the SM08 models have sufficient temperature coverage to ensure all ages are possible at all temperatures, so there is no bias towards young or old objects. We find a young L dwarf fraction of 12.9\%. Each change accounts for some portion of the decrease in young objects: changing only the mass upper bound accounts for lowering the fraction by 0.5\%pt, the minimum mass by 0.06\%pt, the evolutionary model by 0.01\%pt, moving to effective temperature bounds by 0.9\%pt, and the rest of the difference comes from compounding these changes. In the end, we do not replicate the $8.3\%$ fraction found for the mass and age function parameters reported by \citet{best_volume-limited_2024}.

\begin{figure}
\includegraphics[width=0.47\textwidth]{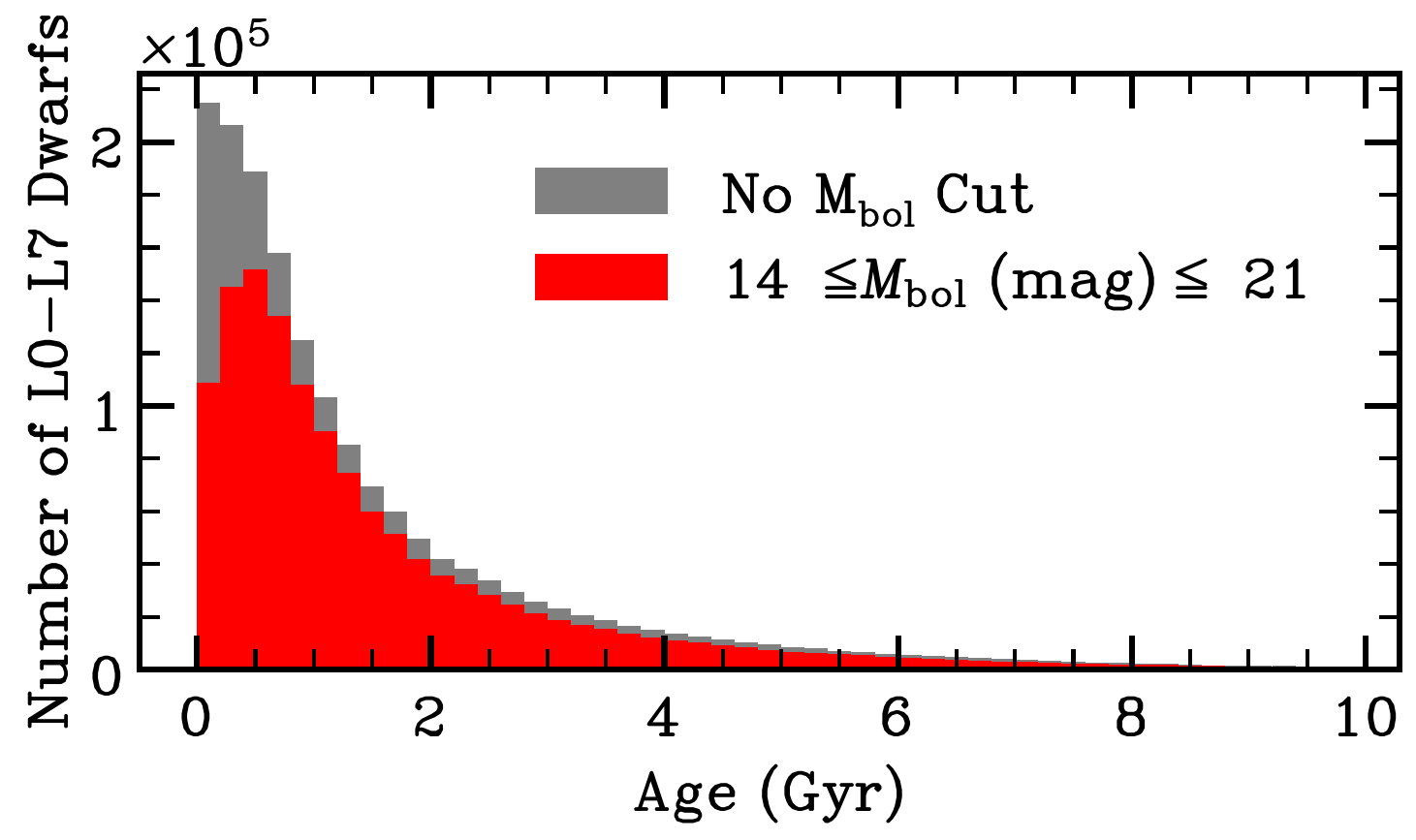}
\centering
\caption{The age distributions in 0.2 Gyr bins of two synthetic populations of M9.75-L7.25 \citep[determined using][, 1439-2295 K]{stephens_08-145_2009}, assuming the reported best-fit distribution from \citet{best_volume-limited_2024} ($\alpha=0.58^{+0.16}_{-0.20}$ and $\beta=0.44\pm0.14$, $M_\mathrm{min}=0.002 M_\odot$). In red is the distribution used by \citet{best_volume-limited_2024} which is biased away from young objects by including a luminosity cutoff matching their $M_\mathrm{bol}$ fit range (14 $\leq$ $M_\mathrm{bol}$ $\leq$ 21), compared to the population without this cutoff in grey. As such, their reported best-fit parameters do not actually reproduce the observed young L dwarf fraction as they claim.}\label{fig:Lfrac}
\end{figure}

Through discussion with the lead author (Will Best, priv comm), we have found the source of the discrepancy. When we are calculating the fraction of young L dwarfs, we are generating a fully new synthetic population, while \citet{best_volume-limited_2024} uses the populations generated to fit their luminosity functions. In doing so, they implicitly include only luminosities within their fit bound (14 $\leq$ $M_\mathrm{bol}$ $\leq$ 21). This should not create a strong impact when we apply this cut and use luminosity-based spectral type bounds, since all this does is shift the spectral type upper bound from M9.5 to $\sim$L1, and indeed we find a youth 14.0\% fraction. However, when we use the temperature-based spectral type bound there is a significant difference, and we replicate their 8.4\% fraction of young L dwarfs. This is because there are objects within the M9.5$-$L7.25 temperature range that are brighter than 14 magnitudes, and these are preferentially the young objects with large radii (since $L_\mathrm{bol}= 4\pi\sigma R^2 T_\mathrm{eff}^4$). As such, adding the luminosity bounds systematically removes young objects, reducing the simulated fraction of young L dwarfs. The strength of this effect can be seen in Figure \ref{fig:Lfrac}. As \citet{best_volume-limited_2024} does not apply this bound when determining the young L0-L7 fraction from their observed sample, the proper method is to not include the 14 $\leq$ $M_\mathrm{bol}$ (mag) $\leq$ 21 cut, meaning the mass and age function parameters reported by \citet{best_volume-limited_2024} do not accurately recreate the fraction of young L dwarfs.

Given that the young L dwarf fraction was the key constraint that caused \citet{best_volume-limited_2024} to arrive an extremely young age distribution, this reanalysis refutes the extremely young local sample. Instead, our redone simulations show the slightly young distribution of $\beta=0.09$ that we derive solely from the fits to our luminosity function is consistent with their observed youth fraction. The redone simulations also mean that a uniform age distribution is reconcilable with the observed fraction within only a $1.7\sigma$ discrepancy with the observed age fraction instead of $>3\sigma$.

\subsection{Comparison to Kirkpatrick et al. 2024 and the Impact of Improved Faint Luminosities}
We also compare our results with \citet{kirkpatrick_initial_2024}, the other recent local solar neighborhood mass function investigation. As mentioned earlier, our sample is based off theirs, but we perform our analysis in luminosity space instead of effective temperature space to eliminate the age bias that underlies the effective temperatures measurements/estimates. We have also improved the parameter estimates of the coldest/faintest objects, tightening the uncertainties of the bins which place the tightest constraints on $\alpha$ and the minimum mass. As noted in \citet{beiler_precise_2024}, these JWST-based effective temperatures tend to be hotter than estimated by \citet{kirkpatrick_initial_2024}.

To determine the underlying mass and age distributions, \citet{kirkpatrick_initial_2024} fit to a grid of synthetic temperature functions, parameterized by $\alpha$ and $M_\mathrm{min}$, along with different age distributions. Rather than the exponential $\beta$ parameterization, they use three age distributions: a constant age, a inside-out distribution that favors old ages, and a late-burst distribution which is the inside-out distribution with a late burst of formation. They find they cannot meaningfully constrain $M_\mathrm{min}$, but favor the constant age distribution with $\alpha=0.6$. No uncertainty is reported on this $\alpha$ value, but $0.4\leq\alpha\leq 0.8$ all show reasonably good fits to the data. Further constraints can be applied to the minimum mass by calculating the density of one extra fainter/colder bin and treating it as a lower bound, which \citet{kirkpatrick_initial_2024} does, and they arrive at the conclusion from this lower bound that the minimum mass is below $\sim$10 \mjup.

To get a better sense of how our distributions and fits differ, we re-fit their effective temperature function with our MCMC fit routine, swapping out luminosity for effective temperature as the interpolated model variable. We follow their selection of a uniform 0-10 Gyr age distribution and use of the SM08 models, and find $\alpha=0.64^{+0.23}_{-0.20}$. Unlike with the exponential age fits, the minimum mass distribution is flat out to 12 \mjup, so we only report a 3$\sigma$ upper bound of 24.6 \mjup. Since the upper bound of the fit is 25 \mjup, the minimum mass is effectively unconstrained from the fit. To allow for a direct comparison we also fit our sample with the SM08 model and the uniform age distribution, and find $\alpha=0.54^{+0.17}_{-0.15}$ and a 3$\sigma$ upper bound of 19.6 \mjup{} on the minimum mass. 

The median $\alpha$ of their re-fit model is well within the 1$\sigma$ uncertainties for both the RDB1350 fits, as well as the SM08 uniform fit. With our uniform fits, we are able to get a $25\%$ tighter $\alpha$ constraint compared to the MCMC fit to the \citet{kirkpatrick_initial_2024} distribution. We also find an improvement in the minimum mass constraint \textit{when only considering the fits themselves}, though our constraint is still limited. We attribute this improvement to the increased precision and accuracy in the luminosity measurements of the coldest brown dwarfs. 

As discussed in \ref{subsec:Uni1350}, we do not find the fits have a strong preference between the uniform and exponential age distribution. We do find that a uniform age distribution is favored over age distributions that skew towards older ages, affirming that result from \citet{kirkpatrick_initial_2024}. However the exponential distribution shows better agreement with the observed young L dwarf fraction reported by \citet{best_volume-limited_2024}. In the end, we cannot affirm or rule out that the local age distribution is uniform, so we simply note that it is a viable model alongside the slightly young exponential distribution.

\subsection{Comparison to Other Mass Function Surveys}
Other attempts to measure the substellar mass function have looked beyond the local solar neighborhood to young clusters and star forming regions. The two primary benefits of targeting these populations is that they have a known (with uncertainty) age and are inherently brighter due to their youth. Targeting these clusters and regions comes at the cost of dealing with extinction, difficulties confirming membership, small-number samples, and typically relying on photometric relations to determine masses. \citet{best_volume-limited_2024} compiled a list of previous surveys and samples, and as they did we find general agreement with the $\alpha$'s of previous studies. 

With its unprecedented sensitivity to the infrared, JWST has already been used to target several young clusters to probe the stellar and substellar mass function. \citet{luhman_initial_2025} reports the initial mass functions for four regions: Upper Sco, Taurus, IC 348, and Chamaeleon I. While these mass functions are relatively well constrained within the stellar regime, this is not the case for the substellar regime. In the substellar masses, choice of binning, systematics in the spectral type to mass conversion, and small number statistics can all have significant effects and as such \citet{luhman_initial_2025} does not quote $\alpha$ values. In a focused study on IC 348, due to its youth \citet{luhman_new_2025} is able to detect objects whose luminosities predict masses down to $\sim$2 \mjup, implying a minimum mass lower than we can detect in this work.

Similarly, \citet{furio_identification_2025} probes the substellar mass function in NGC 2024 using the populations distribution in JWST color-magnitude space. They attempted two fits using the ATMO2020 evolutionary models: a single power-law with a range of 0.062$-$0.005 $M_\odot$ ($\alpha$ = $0.31^{+0.34}_{-0.32}$), and a two-part power law with the same range ($\alpha_1$ = $0.29^{+1.16}_{-1.56}$, then transitioning at $11.39^{+10.52}_{-1.30}$ \mjup{} to $\alpha_2$ = $-1.04^{+1.12}_{-1.79}$). The $\alpha$ values from both fits are roughly 1.5$\sigma$ below both the RDB1350 fit values, with the transition mass falling at the edge where we would be sensitive. While they found the model with a mass function turnover to be favored by the Bayesian evidence, \citet{luhman_jwst_2026} has questioned these results due to potential complication from extinction, completeness, and small number statistics. 

\subsection{Constraining the Minimum Star Formation Mass and The Future of Local IMF Studies}
One of the hopes of this study was that the new data from JWST would be a significant boon in determining the minimum mass of the star formation process. This is because the faintest bins place the tightest constrains on that minimum mass. This did not come to fruition. We were able to improve the accuracy and precision of the luminosity estimates for the sample, with objects fainter than 20 mag having a mean uncertainty of 0.3 mag. However further increases in luminosity precision is not a silver bullet towards determining a minimum mass constraint, as our uncertainties are dominated by the Poisson uncertainty of the total number of objects in each bin. As proof of this, when we ran the process of our luminosity function assuming a luminosity uncertainty of 0.0001, the uncertainty in the faintest bin of Binning 8 only went from 0.89 to 0.8.

The limiting factor to determining the minimum mass is the depth and completeness of our sample. Even at the most coarse binning, the last bin only has 19 objects within the completion distance (12 pc), and this distance only covers 22\% of our total sample volume. Unfortunately, increasing the completeness of our sample is difficult to accomplish with current observations and instrumentation. Even simply looking at the improvement in the local sample in the two years since \citet{kirkpatrick_initial_2024}, we were only able to add 5 newly discovered objects, only one of which occupies the faintest bin. These discoveries (along with spectroscopic and parallax follow-up) are foundational to understanding the nature of these coldest objects, but we will not improve the minimum mass constraint in the local solar neighborhood at this pace. 

Survey missions like Euclid, LSST, and Roman are on-going or soon to start, and are expected to enable the discovery of thousands of L dwarfs. However since these are optical and near-infrared missions, their ability to discover the coldest and faintest brown dwarfs is limited \citep{tamburo_predicting_2023,kiwy_search_2026,honaker_searching_2026}\footnote{While this section is focused on the minimum mass constraint, it should be noted that these survey missions will still be very useful in building a sample to further constrain $\alpha$ and $\beta$}. On the opposite end, JWST is an amazing instrument for studying the coldest brown dwarfs, but is not designed for surveying large swaths of the sky. Its new brown dwarf discoveries have primarily come within star forming regions and clusters, or at large distances as contaminants in deep high-redshift galaxy surveys, neither of which are useful for censusing the local population. 

The instrument that has done the most for identifying objects in this work has been the WISE mission. This infrared surveyor is responsible for an incredible number of brown dwarf discoveries, and a complete volume-limited census would not be possible without it. Even with its mission complete, its data archives are still the source of new discoveries, including the 5 new objects mentioned earlier in this section. Yet it is obvious from the decline in the rate of discoveries that we are reaching the limits of what is possible with WISE. If we wish to understand the low-mass end of the stellar mass function and how it intersects with the high-mass end of the ejected planet mass function in the solar neighborhood, a new mid-infrared all-sky survey such as NEO Surveyor \citep{mainzer_near-earth_2023} or a Gaia-style mission focused on the near-infrared \citep{hog_gaianir_2024} will be required to discover the coldest brown dwarfs that lay between 10 and 20 pc, as well as properly determine their parallaxes.

\section{Conclusions}
We have presented the tightest constraints on the substellar mass and age functions of the local solar neighborhood, determined by performing MCMC model fits to the local 14$-$22 $M_\mathrm{bol}$ luminosity function. The luminosity function was derived from the 20 pc volume-limited sample centered on the Sun, containing 593 individual objects (both single objects and objects within multiple systems). Of these objects, 220 had luminosities measured via integration of their spectral energy distributions, with the remaining luminosities estimated from various relations based on these SED determined luminosities. 

We briefly summarize the primary conclusions of this work as follows:
\begin{enumerate}[labelindent=10pt,label=(\arabic*)]
    \item We report power-law mass functions ($\frac{dN}{dM}\propto M^{-\alpha}$) of the local substellar population under two age assumptions: 1) an exponential distribution ($\frac{dN}{dt}\propto e^{-\beta t}$) where $\beta$ is a free parameter and 2) a uniform distribution where $\beta=0$. The uniform age distribution results in a best-fit mass distribution where $\alpha=0.50^{+0.17}_{-0.15}$, while the free exponential distribution results in $\alpha=0.67^{+0.32}_{-0.26}$ and a slightly young distribution ($\beta=0.09^{+0.16}_{-0.11}$). We do not find statistical evidence to chose between either of these two models, and leave it to the community which assumptions they prefer to make.
    
    \item These fits rely on newly generated evolutionary models, which are updated versions of the Sonora Red Diamondback evolutionary models (available at Zenodo\footnote{https://zenodo.org/records/23425768}) that vary the temperature where the model assumes the cloudy to cloudless L/T transition occurs. Cloudy/cloudless hybrid models like the Red Diamondback models predict a peak in the luminosity function at the L/T transition, which we resolve. The luminosity of the peak varies with the choice of transition temperature, and therefore we can constrain this transition temperature. We find that using models with a transition at 1350 K (which we refer to as RDB1350) fits the luminosity function better than the published Red Diamondback models that transition at 1300 K, and recommend these be adopted by the community.  

    \item Our exponential age distribution is significantly discrepant with the extremely young distribution ($\beta$=0.44 and $\alpha$=0.6) reported by \citet{best_volume-limited_2024}, the last local mass function study. We find agreement with the constraints that come directly from their luminosity function fit, but not those that come from comparing the synthetic fraction of young L dwarfs to the observed fraction ($9.2^{+3.0}_{-2.6}\%$). Through communication with the authors have found an error in how they were determining the young fraction of their synthetic population, which lead to a systematic underestimation of young L dwarfs (8.3\% instead of 14.8\% for their reported parameters), which lead to an overestimation of the youth of the local population. As such our reanalysis refutes their extremely young age distribution. 
    
    \item When using a corrected method of determining the synthetic fraction, we find our reported exponential age fit is in agreement with the observed fraction from \citet{best_volume-limited_2024} at 0.6$\sigma$, while the uniform age fit fraction is discrepant by 1.7$\sigma$.

    \item We find our reported mass functions are in agreement with previous studies of both the local substellar population and those of young clusters and star forming regions, including \citet{kirkpatrick_initial_2024}.

    \item We are unable to place strong constraints on the minimum mass of star formation, finding a 3$\sigma$ minimum mass cutoff of $<$19.1 \mjup{} for the uniform age distribution, and a cutoff of $8.21^{+4.48}_{-3.97}$ \mjup{} for the exponential age distribution. Younger distributions required lower mass cutoffs, hence the stronger constraint for the younger exponential. 

    \item We test the impact of using different binning choices on the luminosity function and resultant fit parameters by generating and fitting models to 10 different binnings of the same underlying sample of 593 luminosities. If the model does not accurately represent the underlying sample, the best-fit parameters for one binning will not produce good fits to the other binnings. Even when a model does represent the underlying sample, parameters from different binnings can differ by $\sim$0.75$\sigma$. By looking at the fits to several binnings, we can limit bias in the model fit parameters.

    \item Comparing our new luminosities with those from \citet{best_volume-limited_2024}, we find the super-magnitude method they employ to estimate luminosities for the faintest objects are systematically too faint (0.5 mag, or a median offset of $\sim$3$\sigma$). This has a significant impact on the resultant luminosity function.

    \item We present higher resolution versions of the luminosity function simulated from the best-fit parameters and calculate age and mass demographics as a function of spectral type. We find that the median age of late L dwarfs are significantly younger than early L dwarfs, and T3 dwarfs have an older median age than T4 and T5 dwarfs, due to how objects of different masses evolve through the L/T transition. We also find features in the faintest regions of the luminosity function that we do not have the precision to confirm, but which could in the future provide stronger constraints on $\alpha$, $\beta$, and $M_\mathrm{min}$.

    \item Our faintest bins are still incomplete past $\sim$12 pc. To obtain tighter constraints on the fainter luminosity bins in future studies, and therefore the mass function and minimum mass cutoff of star formation, we require the addition of more cold ($<$600 K) objects to the sample, either through discovery or new accurate distance measurements for objects that lack them. Dedicated JWST parallax programs and new mid-infrared survey missions are required to achieve this goal.
\end{enumerate}

\begin{acknowledgments}
The authors would like to thank Will Best for sharing additional information and diagnostics as we attempted to replicate the young L dwarf fraction published in Best et al. 2024. Without his efforts and insight we would not have been able to determine the source of the discrepancy. We would also like to thank Trent Dupuy and Will Best for conversations that enhanced this work. This manuscript was also enhanced by comments from the referee's careful and thorough reading, and we graciously thank them for their time and effort.

This work is based [in part] on observations made with the NASA/ESA/CSA James Webb Space Telescope. Support for program \#2302 was provided by NASA through a grant from the Space Telescope Science Institute, which is operated by the Association of Universities for Research in Astronomy, Inc., under NASA contract NAS 5-03127.

This project has received funding from the European Research Council (ERC) project Exo-PEA (Grant agreement No. [101164652]). Views and opinions expressed are however those of the author(s) only and do not necessarily reflect those of the European Union or the European Research Council Executive Agency. Neither the European Union nor the granting authority can be held responsible for them.
\end{acknowledgments}

\begin{contribution}

SAB updated the sample, built the luminosity function, ran the fits, performed the analysis, wrote and submitted the manuscript. They were also Co-I on the JWST proposal that culminates in this work.

MCC was key in refining the analysis and played a significant role in the editing and figure making of this manuscript. They were also PI on the JWST proposal that culminates in this work.

CED generated the updated Red Diamondback evolution models, wrote the section describing them, and provided expertise on the evolutionary models. 

JDK laid the foundation for this paper in their previous work on the topic, especially in building the sample, and provided insight into potential pitfalls of the analysis. They were also Co-I on the JWST proposal that culminates in this work.

ACS helped to update the sample, calculated new distance estimates, offered significant feedback on the analysis, and provided comments on the manuscript. They were also Co-I on the JWST proposal that culminates in this work.

JMV refined figures, supported the analysis of the mass function modeling, and offered comments on the manuscript.

JM, CVM and SM provided expertise on the Sonora family of evolutionary models and offered comments on the manuscript.


\end{contribution}

\appendix
\section{Additional Fits to the Luminosity Function} \label{app:Mazzi}
\begin{figure*}
\includegraphics[width=0.78\textwidth]{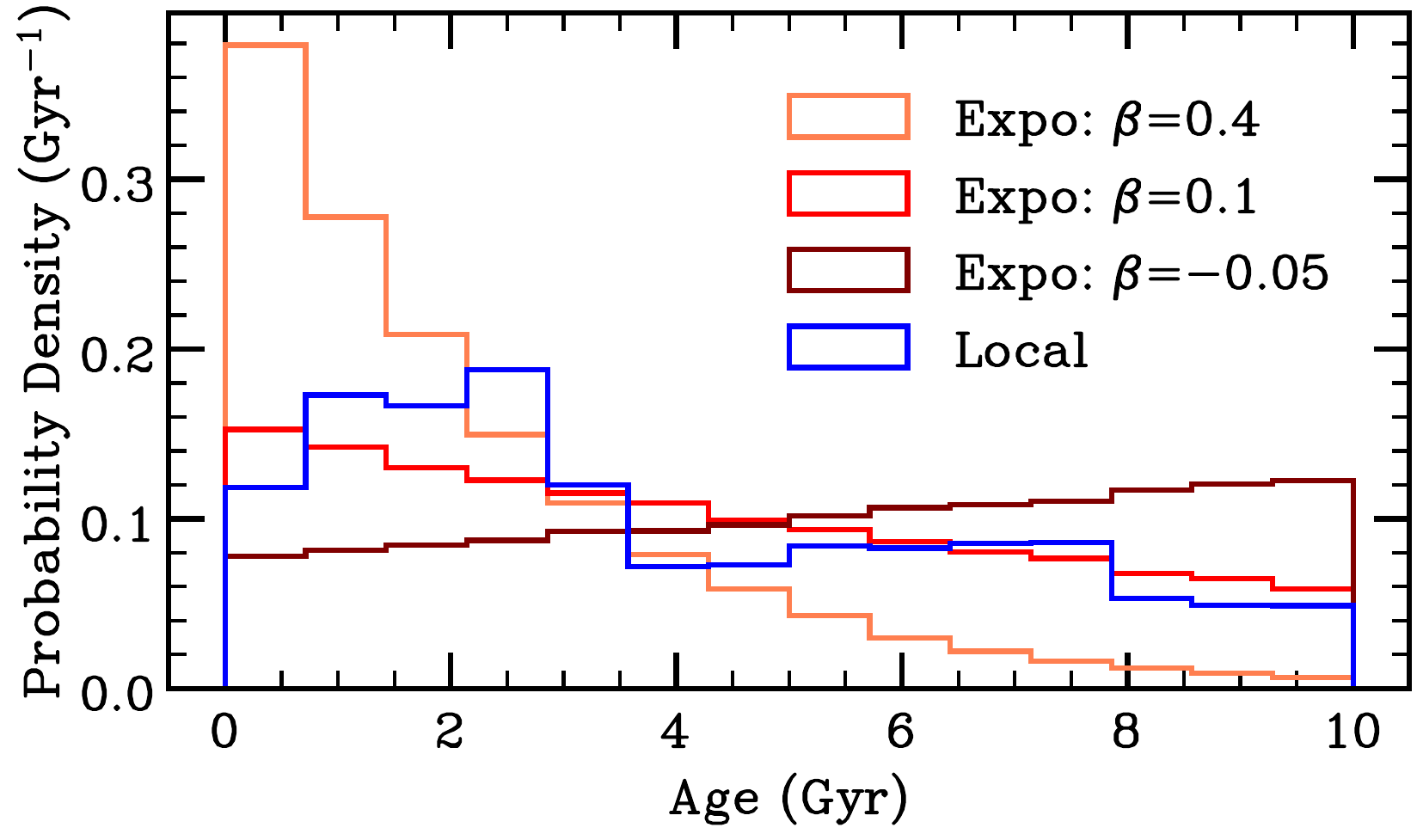}
\centering
\caption{Examples of the age distributions used in this work: two exponential distributions ($\beta=0.4, 0,1, -0.05$ [orange, red, maroon]), and the local stellar age distribution form \citet{mazzi_dissecting_2023} (blue).}\label{fig:AgeDist}
\end{figure*}

Another commonly used age distribution incorporates a late-burst of formation, modeled as elevated probability over some age range, and we offer a fit to such a distribution here. A late burst models requires at least 3 parameters: the minimum and maximum age of the burst, and the level of enhancement of the burst over baseline levels. Rather than arbitrarily choosing values for these parameters or more than doubling our number of parameters, we instead use a distribution based upon the late burst seen within the local stellar population. \citet{mazzi_dissecting_2023} uses \textit{Gaia} DR3 to determine the star formation histories of 200 pc radius cylinders centered on the Sun with various heights extending above and below the Sun (with the circular cross section being aligned with the plane of the Galaxy). The smallest height they use is 52.63 pc, so we average the star formation history of the 52.63 and $-$52.63 pc cylinder to arrive at an approximation of the local star age distribution. For comparison, we plot this age distribution alongside three different exponential distributions in Figure \ref{fig:AgeDist}. This local age distribution is most similar to a $\beta\sim0.1$ exponential distribution. For the lower bound cutoff, the local distribution stops at 0.005 Gyr.

We find the fits to generally be poor compared to the exponential age distribution. While this age distribution is able to fit the L/T transition peak location, it consistently results in a dramatic over-density of object at the peak. There are too many objects around 1$-$3 Gyr, which are more likely to be evolving through the L/T transition. We do note that despite the poor fits, we see similar values for $\alpha$ and $M_\mathrm{min}$ compared to the other RDB1350 models' best fit parameters. 

\begin{figure*}
\includegraphics[width=\textwidth]{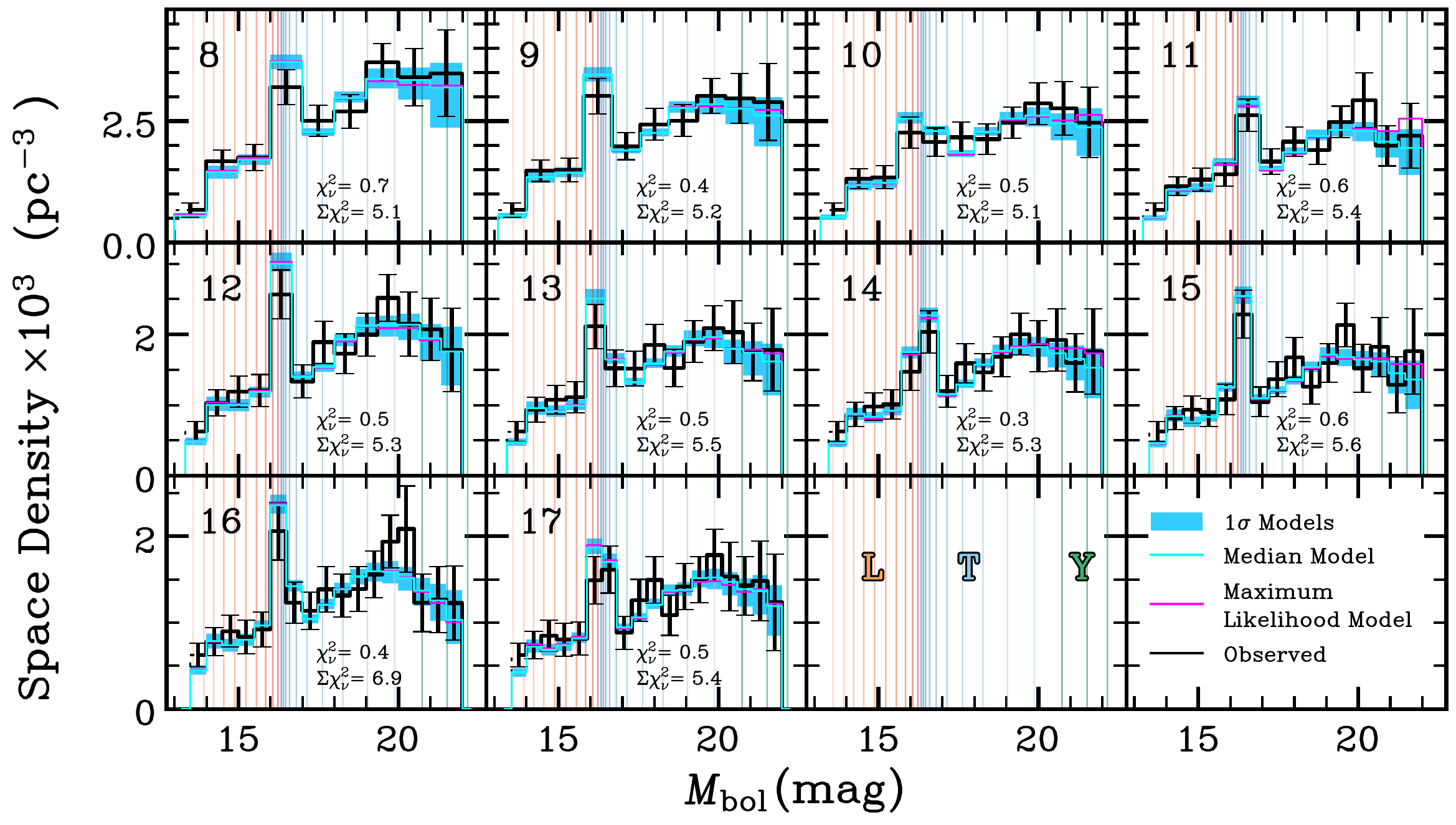}
\centering
\caption{The same as Figure \ref{fig:RDB1350Fit}, but fit using the local stellar age distribution from \citet{mazzi_dissecting_2023}. The fits are generally poor compared to the exponential age distribution, particularly at the L/T transition peak.} \label{fig:RDB1350LocalFit}
\end{figure*}

\begin{figure}
\includegraphics[width=0.38\textwidth]{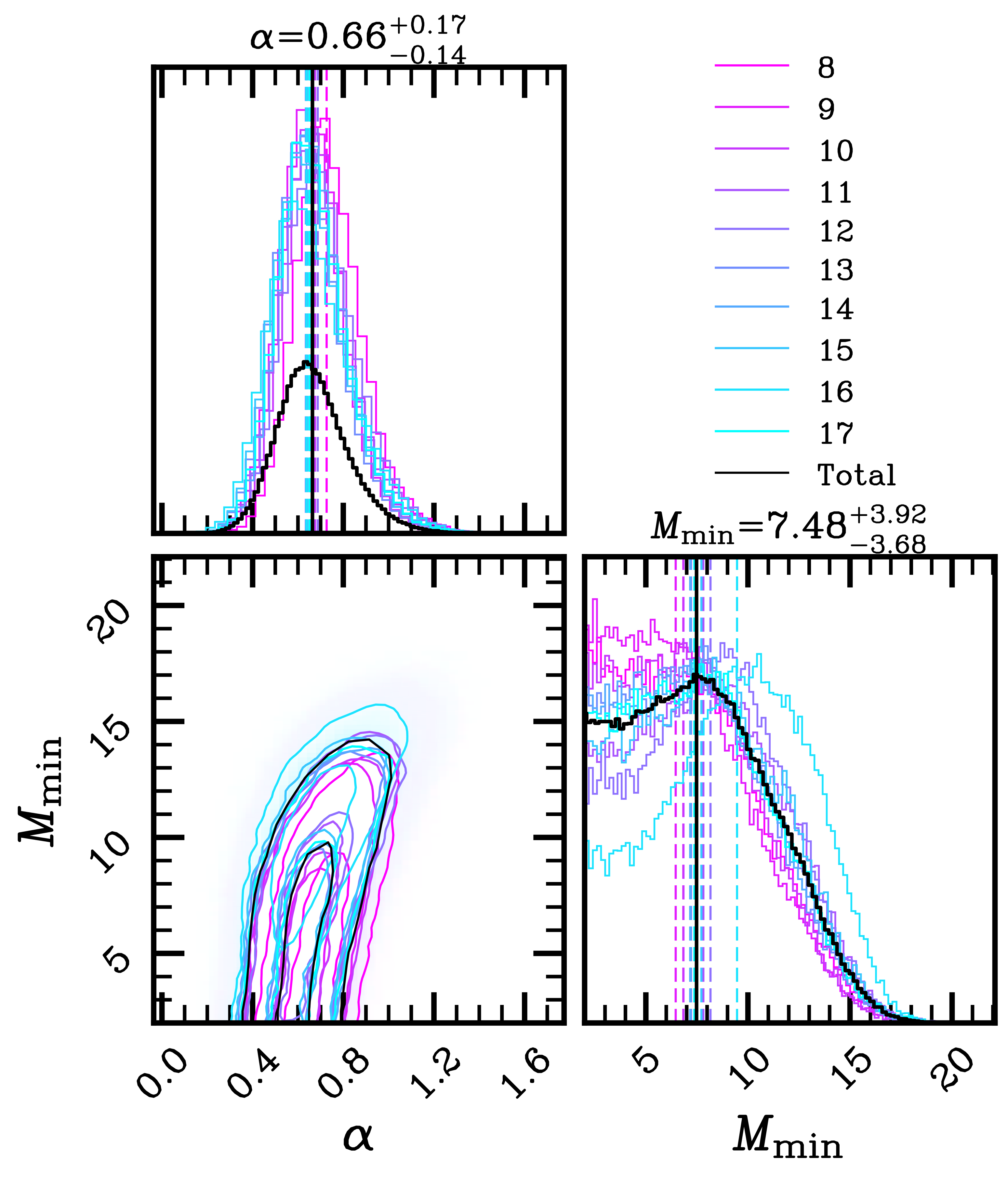}
\centering
\caption{The same as Figure \ref{fig:RDB1350Corner}, but fit using the local stellar age distribution from \citet{mazzi_dissecting_2023}. Despite for fits, find the $\alpha$ and $M_\mathrm{min}$ distributions are similar to the RDB1350 exponential fits.} \label{fig:RDB1350LocalCorner}
\end{figure}

\section{Covariance Matricies for Luminosity Relations}\label{app:Covar}
We report here the covariance matrices for the four luminosity fits we discuss in Section \ref{sec:LumoSample}, with all rows and columns indexing as reported in Table \ref{tbl:lumotrends}. The spectral type covariance matrix is:
\begin{equation}

\end{equation}
The $M_\mathrm{H}$ relation covariance matrix is:
\begin{equation}
%
\end{equation}
The W2 relation covariance matrix is:

\begin{equation}
%
\end{equation}

The \textit{Spitzer} $M_{[4.5]}$ vs [3.6]$-$[4.5] covariance matrix is:

\begin{equation}
%
\end{equation}

\section{The Full Sample Table}
The names, parameters, and luminosities of our whole sample. This table is also available in a machine-readable format. 
\startlongtable
\begin{longrotatetable}
\begin{deluxetable*}{l|ccc|c|c|c|cc|cc|r}
\tabletypesize{\footnotesize}
\digitalasset
\tablecaption{Our volume-limited 20 pc Sample of Substellar Objects\label{tbl:TotalSamp}}
\setlength{\tabcolsep}{0.015in}
\tablewidth{0pt}
\tablehead{
\colhead{Name}&
\colhead{SpT}&
\colhead{SpT}&
\colhead{SpT}&
\colhead{$\varpi_\mathrm{abs}$\tablenotemark{a}} &
\colhead{$H$} &
\colhead{W2} &
\colhead{IRAC [3.6]} &
\colhead{IRAC [4.5]} & 
\colhead{$M_\mathrm{bol}$} &
\colhead{Lumo.} &
\colhead{References} \\[-0.2cm]
\colhead{}&
\colhead{}&
\colhead{(L0=10)}&
\colhead{Flag}&
\colhead{(mas)} &
\colhead{(mag)} &
\colhead{(mag)} &
\colhead{(mag)} &
\colhead{(mag)} & 
\colhead{(mag)} &
\colhead{Flag\tablenotemark{b}} &
\colhead{}
}
\startdata
SDSS J000013.54+255418.6        & T4.5           &   24.5$\pm$   0.5 & NIR&   75.5$\pm$    1.1 & 14.817 $\pm$  0.005& 12.155 $\pm$  0.010& 13.720 $\pm$  0.010& 13.070 $\pm$  0.020& 16.440$\pm$  0.050& 2& B6  ;V26 ;V26 ;c;L07;-    \\ 
WISE J000517.48+373720.5        & T9             &   29.0$\pm$   0.5 & NIR&  126.9$\pm$    2.1 &            -       & 13.267 $\pm$  0.031& 15.431 $\pm$  0.024& 13.282 $\pm$  0.018& 19.627$\pm$  0.173& 4& M13 ;K21 ; -  ;W;K19;-    \\ 
2MASS J00145575-4844171         & L2.5:          &   12.5$\pm$   1.0 & NIR&   50.8$\pm$    0.2 & 13.260 $\pm$  0.010& 12.019 $\pm$  0.009&            -       &            -       & 14.465$\pm$  0.050& 1& M13 ;GE3 ;VHS ;C; - ;-    \\ 
WISE J001505.87-461517.6        & T8             &   28.0$\pm$   0.5 & NIR&   75.2$\pm$    2.4 & 17.910 $\pm$  0.070& 14.262 $\pm$  0.016& 16.096 $\pm$  0.031& 14.228 $\pm$  0.019& 19.146$\pm$  0.185& 4& K12 ;K21 ;VHS ;C;K19;-    \\ 
2MASSW J0015447+351603          & L1.0           &   11.0$\pm$   0.5 & NIR&   58.7$\pm$    0.3 & 12.890 $\pm$  0.040& 11.550 $\pm$  0.009&            -       &            -       & 14.401$\pm$  0.090& 6& BG14;GE3 ;K11 ;C; - ;-    \\ 
CWISE J002727.44-012101.7       & T9             &   29.0$\pm$   0.5 & NIR&   54.2$\pm$    7.9 &            -       & 15.215 $\pm$  0.036& 17.348 $\pm$  0.065& 15.233 $\pm$  0.020& 19.694$\pm$  0.356& 4& K21 ;K21 ; -  ;C;K21;-    \\ 
WISE J003231.09-494651.4        & T8.5           &   28.5$\pm$   0.5 & NIR&   60.8$\pm$    2.5 & 18.870 $\pm$  0.140& 15.049 $\pm$  0.025& 16.932 $\pm$  0.049& 14.929 $\pm$  0.021& 19.531$\pm$  0.196& 4& K12 ;K21 ;VHS ;C;K19;-    \\ 
ULAS J003402.77-005206.7        & T8.5           &   28.5$\pm$   0.5 & NIR&   68.7$\pm$    1.4 & 18.490 $\pm$  0.040& 14.579 $\pm$  0.022& 16.233 $\pm$  0.034& 14.495 $\pm$  0.020& 19.085$\pm$  0.178& 4& C11 ;D12 ;F12 ;C;K19;-    \\
\enddata
\end{deluxetable*}
\end{longrotatetable}

\bibliography{references}{}
\bibliographystyle{aasjournalv7}



\end{document}